\documentclass[a4paper,11pt]{article}
\pdfoutput=1 

\usepackage{jcappub} 
\usepackage[table]{xcolor} 
\usepackage{arydshln}
\usepackage{amsmath}
\usepackage{amssymb}
\usepackage{cleveref}
\usepackage{verbatim}
\usepackage{tablefootnote}
\usepackage{bm}
\usepackage{cleveref}
\usepackage[T1]{fontenc}

\newcommand{\rmd}{\ensuremath{{\rm d}}}
\newcommand{\Neff}{\ensuremath{N_{\rm eff}}}
\newcommand{\Neffa}{\ensuremath{N^{(3\nu)}_{\rm eff}}}
\newcommand{\Neffs}{\ensuremath{N^{(s)}_{\rm eff}}}
\newcommand{\Trh}{\ensuremath{T_{\rm RH}}}
\newcommand{\dm}[1]{\ensuremath{\Delta m^2_{#1}}}
\newcommand{\Uai}[1]{\ensuremath{|U_{#1}|^2}}
\newcommand{\Inunu}{\ensuremath{\mathcal{I}_{\nu\nu}}}

\title{\boldmath Bounds on 3+1 active-sterile neutrino oscillations in very low reheating scenarios}

\author[a]{Nicola Barbieri,}
\emailAdd{barbieri@ific.uv.es}

\author[b]{Thejs Brinckmann,}
\emailAdd{thejs.brinckmann@gmail.com}

\author[c]{Mario Fern\'andez Navarro,}
\emailAdd{mario.fernandeznavarro@physik.uzh.ch}

\author[a,d]{Stefano Gariazzo,}
\emailAdd{stefano.gariazzo@unito.it}

\author[e]{Massimiliano Lattanzi,}
\emailAdd{lattanzi@fe.infn.it}

\author[a]{Sergio Pastor}
\emailAdd{pastor@ific.uv.es}

\author[f,g]{and Ofelia Pisanti}
\emailAdd{pisanti@na.infn.it}

\affiliation[a]{Instituto de Física Corpuscular (IFIC), CSIC‐Universitat de València, Parc Científic UV, c/ Catedrático José Beltrán, 2, E-46980 Paterna (València), Spain}
\affiliation[b]{CP3-Origins, University of Southern Denmark, 5230 Odense M, Denmark}
\affiliation[c]{Physik-Institut, Universit\"{a}t Z\"{u}rich, 8057 Z\"{u}rich, Switzerland}
\affiliation[d]{University of Turin, Physics department and INFN, Sezione di Torino, Via P. Giuria 1, I–10125 Torino, Italy}
\affiliation[e]{Istituto Nazionale di Fisica Nucleare (INFN), Sezione di Ferrara, Via G.\ Saragat 1, I-44122 Ferrara, Italy}
\affiliation[f]{Dipartimento di Fisica ``Ettore Pancini'', Università degli studi di Napoli ``Federico II'', Complesso Univ. Monte S. Angelo, I-80126 Napoli, Italy}
\affiliation[g]{INFN - Sezione di Napoli, Complesso Univ. Monte S. Angelo, I-80126 Napoli, Italy}

\abstract{
We investigate the cosmological viability of a light sterile neutrino mixed with the active states in scenarios with a very low reheating temperature. Using {\tt FortEPiaNO}, {\tt PArthENoPE} and {\tt CLASS}, we track the momentum-dependent thermalisation of the 3+1 neutrino ensemble in a low reheating scenario and derive constraints from Big Bang Nucleosynthesis (BBN), cosmic microwave background (CMB) and baryon acoustic oscillation (BAO) observations. We find that low reheating suppresses sterile-neutrino production, substantially relaxing the conventional cosmological bounds on extra radiation. At very low reheating temperatures, sizeable sterile mixing can compensate the deficit of active neutrino radiation to reconcile CMB observations. However, including measurements of the primordial abundances of light elements breaks the degeneracy and disfavors this possibility, because the depletion of electron neutrinos modifies the neutron–proton conversion rates and increases the primordial helium abundance. Therefore, recovering the standard value of $N_{\rm eff}$ is not enough to reconcile the 3+1 scenario with cosmology. We also present forecasts for future CMB observatories and update the bound over the reheating temperature in the standard three-neutrino scenario to $T_{\rm RH}>5.13\,\mathrm{MeV}$ at 95\% CL.
}

\begin{document}
\maketitle
\flushbottom

\section{Introduction} \label{sec:intro}
    Flavour neutrino oscillations are nowadays a well-established phenomenon that implies that these elusive particles possess non-zero masses, a fact that is not explained within the framework of the  Standard Model (SM) of particle physics. While most of the data from neutrino oscillation experiments nicely fit into a three-neutrino scenario (see e.g.\ the global fits in \cite{Beccaria:2026uzw,Esteban:2026few,Capozzi:2025wyn,deSalas:2020pgw}), there remain a few experimental results that this simplest scheme can not describe. These so-called anomalies have been reported in several experiments, including short-baseline neutrino experiments such as LSND in the 1990s \cite{Athanassopoulos:1997pv} and later tested by the MiniBooNE collaboration in both the neutrino and anti-neutrino modes \cite{Aguilar-Arevalo:2018gpe}. Other anomalies were found in other types of neutrino detection, such as reactor experiments like Neutrino-4~\cite{Serebrov:2018vdw,Serebrov:2020kmd}, DANSS~\cite{Alekseev:2018efk,Danilov:2021oop} and NEOS \cite{Ko:2016owz}, or Gallium experiments such as SAGE \cite{Abdurashitov:1998ne}, GALLEX \cite{Hampel:1997fc} and more recently BEST~\cite{Barinov:2021asz,Barinov:2022wfh}. The 8~yr data release from IceCube also points towards a mild preference for the existence of a light sterile neutrino~\cite{IceCube:2020phf}%
    , confirmed with lower significance by the 10.7~yr analysis~\cite{IceCubeCollaboration:2024nle}, see also \cite{IceCube:2024dlz}.

    In recent years, however, most of these hints have been severely challenged. Using data from two neutrino beams, MicroBooNE has excluded the single light sterile neutrino interpretation of the LSND and MiniBooNE excesses at 95\% CL~\cite{MicroBooNE:2022sdp,MicroBooNE:2025nll}, although the origin of these excesses remains unexplained. The reactor antineutrino anomaly has been substantially reduced by improved reactor flux predictions~\cite{Giunti:2021kab}, and spectral-ratio measurements by STEREO~\cite{STEREO:2022nzk}, PROSPECT~\cite{PROSPECT:2024gps} and DANSS~\cite{Danilov:2022bss,Alekseev:2025cib} found no significant evidence of oscillations, in tension with the Neutrino-4 claim. Tritium $\beta$-decay data from KATRIN exclude the best fit of the gallium anomaly and a large part of its preferred region~\cite{KATRIN:2025lph}, while the deficit observed by BEST persists and its origin, possibly related to the neutrino-gallium cross section, is still debated~\cite{Elliott:2023cvh}.

    The existence of a fourth neutrino state, a gauge singlet insensitive to SM interactions but with non-zero mixing with the active neutrinos, is a particularly minimal and predictive framework to interpret these anomalies (see e.g.\ \cite{Giunti:2019aiy,Diaz:2019fwt,Boser:2019rta,Archidiacono:2022ich}). It consists of a new neutrino mass state at the eV scale and a small mixing of the sterile state with the three active neutrinos, the so-called 3+1 scheme, although this framework is not an optimal solution due to the tension between the anomalies in the appearance sector and disappearance measurements, as shown by global analyses of short-baseline data \cite{Gariazzo:2017fdh,Dentler:2018sju,Berryman:2020agd,Archidiacono:2022ich}.

    While we expect that new data from both running and forthcoming neutrino experiments will provide a definitive solution to these anomalies, it is interesting to analyse the consequences of this kind of active-sterile oscillations in astrophysical and cosmological scenarios. Furthermore, extended sterile neutrino scenarios proposed to avoid the laboratory constraints on the minimal 3+1 benchmark have been suggested to retain a similar neutrino-sterile conversion in the early Universe \cite{Banks:2023qgd}. In particular, it is well known that, if these conversions are effective in the early Universe before neutrino decoupling, the new sterile state could be populated while the active neutrinos keep an equilibrium energy distribution. This thermalisation of the sterile neutrinos is complete for the range of mixing parameters that could explain the anomalies \cite{Hannestad:2012ky,Saviano:2013ktj,Hannestad:2015tea,Gariazzo:2019gyi}, thus in strong tension \cite{Mirizzi:2013kva,Bridle:2016isd,Knee:2018rvj,Berryman:2019nvr,Adams:2020nue,Hagstotz:2020ukm} with the available cosmological data, in particular on the anisotropies of the cosmic microwave background radiation (CMB) from the Planck satellite \cite{Aghanim:2018eyx}. The production of sterile states through oscillations before neutrino decoupling would also modify the outcome of Big Bang Nucleosynthesis (BBN).
 
    One way to alleviate the tension of the 3+1 neutrino mixing scheme with cosmological observations would be to suppress or delay the thermalisation of the sterile states. This can be achieved by introducing either new neutrino interactions \cite{Hannestad:2013pha,Dasgupta:2013zpn,Archidiacono:2020yey,Corona:2021qxl} (although subsequent sterile production and effects on cosmological perturbations can limit their viability, see e.g. \cite{Saviano:2014esa,Mirizzi:2014ama,Forastieri:2017oma,Chu:2018gxk}), large primordial lepton asymmetries \cite{Hannestad:2012ky,Mirizzi:2012we,Saviano:2013ktj} or non-standard cosmological scenarios. Among the latter, here we consider the so-called very low reheating Universe, originally proposed in refs.~\cite{PhysRevLett.82.4168, Kawasaki:2000en,Giudice:2000ex}, in which the start of the radiation-dominated era that arises from the decay products of a massive particle is significantly delayed with respect to the standard case, down to cosmic temperatures $\sim{\cal O}(1)$ MeV. Since weak processes involving neutrinos are only effective at cosmological temperatures above 1 MeV, in a very low reheating scenario the thermalisation of the neutrino background could be incomplete due to the lack of interactions. The energy spectra of active neutrinos are thus depleted, modifying their contribution to the cosmological energy density of radiation (parameterised by the effective number of neutrino species, $N_{\rm eff}$) and their influence on BBN, see e.g.\ \cite{PhysRevLett.82.4168,Kawasaki:2000en,Giudice:2000ex,Hannestad:2004px,Ichikawa:2005vw,Ichikawa:2006vm,deSalas:2015glj,Hasegawa:2019jsa,Barbieri:2025moq,Akita:2026sqe}. The production of sterile states in the 3+1 case would be also reduced for MeV reheating temperatures, relaxing the cosmological bounds as originally shown in \cite{Gelmini:2004ah} and later in \cite{Yaguna:2007wi,Gelmini:2008fq,Abazajian:2017tcc,Gelmini:2019wfp,Hasegawa:2020ctq,Abazajian:2023reo,Akita:2026sqe}. Such very low reheating temperatures can arise from the late decay of long-lived scalar fields, such as string moduli, although the associated entropy production can dilute a pre-existing baryon asymmetry and dark matter relic abundance, requiring a consistent treatment of their cosmological history \cite{Acharya:2009zt,Allahverdi:2010im,Kane:2015jia,Kane:2019nes}.

    In order to calculate the evolution of the active-sterile neutrino ensemble for low reheating temperatures, one needs to solve the corresponding momentum-dependent quantum kinetic equations (QKE) in an expanding Universe, including the effects of both neutrino oscillations in matter and interactions. This is a difficult task that was considered in previous works under several approximations \cite{Gelmini:2004ah,Yaguna:2007wi,Gelmini:2008fq,Abazajian:2017tcc,Gelmini:2019wfp}. The analysis presented in \cite{Hasegawa:2020ctq} relaxes most of the assumptions, solving the QKE in the 1+1 case with the {\tt LASAGNA} code \cite{Hannestad:2012ky,Hannestad:2013pha} and obtaining the corresponding bounds in a low reheating Universe, where the parent particle decays into electromagnetic particles (radiative decay) or into hadrons (hadronic decay). More recently, late reheating has been studied with the neutrino direct simulation Monte Carlo ($\nu$DSMC) method~\cite{Ovchynnikov:2024rfu,Ovchynnikov:2024xyd,Ihnatenko:2025kew,Akita:2026xwu}, showing that decays into both electromagnetic particles and neutrinos can be compatible with BBN and CMB data down to $\Trh\simeq0.4$~MeV~\cite{Akita:2026sqe}. The same work estimated, at leading order in the active-sterile mixing, the suppression of the production of a sterile neutrino with a mass of tens of eV mixed with $\nu_\mu$..

    In this paper, we revisit the problem of sterile neutrino thermalisation for MeV reheating temperatures with the full oscillation  paradigm of the 3+1 scheme, extending the analysis that some of us published in \cite{deSalas:2015glj} in the absence of sterile neutrinos.  For the first time, we consider the effect of all mixing angles, fixing those exclusive of active neutrinos to the values obtained in global-fit analyses but leaving the three active-sterile angles as free parameters. The evolution of neutrinos is obtained with the \texttt{FortEPiaNO} code~\cite{Gariazzo:2019gyi,Bennett:2020zkv}\footnote{\url{https://bitbucket.org/ahep_cosmo/fortepiano_public/src}.} and the bounds on active-sterile parameters and the reheating temperature are computed using the latest available cosmological data, including a BBN analysis using \texttt{PArthENoPE} code \cite{Consiglio:2017pot} and a CMB analysis using \texttt{CLASS} code~\cite{Lesgourgues:2011re,Blas:2011rf}.
    
    The paper is organised as follows. In \cref{sec:nuanus} we introduce the 3+1 framework and the kinetic equations that describe the evolution of the neutrino density matrix around the MeV temperature, discussing how the collision terms are modified by the presence of a sterile state. In \cref{sec:lowreh} we describe our implementation of very low reheating scenarios and study the resulting neutrino populations, first in the three-neutrino case and then in the 3+1 scheme, as a function of the reheating temperature and of the active-sterile mixing parameters. In \cref{sec:bounds} we discuss the impact of these scenarios on BBN, on CMB and on BAO observables. \Cref{sec:results} contains our results: after describing the datasets and the forecast setup, we update the bounds on the reheating temperature in the three-neutrino case, and we derive constraints on the active-sterile mixing parameters as a function of \Trh, both from current data and for the combination of LiteBIRD and the Simons Observatory. Finally, we draw our conclusions in \cref{sec:conc}.

%
%
\section{Active-sterile neutrino oscillations in the early Universe} \label{sec:nuanus}

    \subsection{The 3+1 neutrino framework} \label{subsec:3+1}

        Over the past three decades, several anomalies in short-baseline neutrino experiments have been interpreted as hints of an additional, sterile neutrino state mixed with the active ones \cite{Giunti:2019aiy,Diaz:2019fwt,Boser:2019rta,Acero:2022wqg}. While recent measurements severely constrain the interpretation of these anomalies in terms of a single eV-scale sterile neutrino as the common explanation \cite{STEREO:2022nzk,PROSPECT:2024gps,KATRIN:2025lph,MicroBooNE:2025nll}, the gallium anomaly and the MiniBooNE excess remain unexplained, and extended scenarios are still viable.
        In this context, the 3+1 framework, in which a single sterile state is added to the three active neutrinos, remains a well-motivated benchmark: it is the minimal extension of the neutrino sector involving sterile states, and it provides a simple and predictive setting in which to study their phenomenological consequences.
        
\begin{figure}
            \centering
            \includegraphics[scale=0.4]{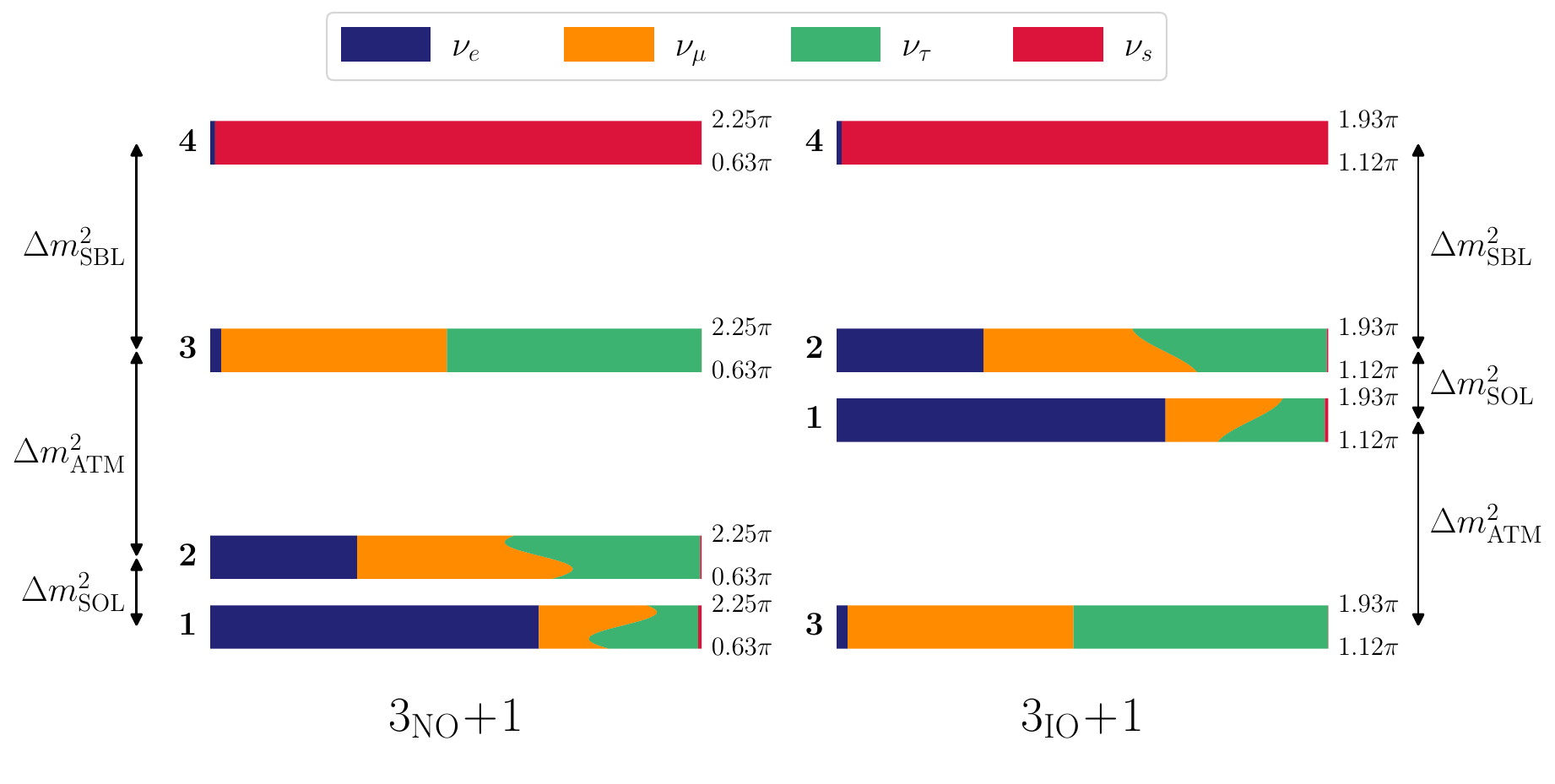}
            \caption{Flavour composition of the four neutrino mass eigenstates in the $3+1$ scheme, for normal (left) and inverted (right) ordering of the three light states. Within each bar the vertical direction spans the Dirac CP phase, $\delta_{\mathrm{CP}}$, over its currently allowed $3\sigma$ range. The three-flavour mixing angles are fixed to the best-fit values obtained in global fit in \cite{deSalas:2020pgw}, and the active--sterile angles to our benchmark, $\Uai{e4}=0.01$, $\Uai{\mu4}=\Uai{\tau4}=0$, with the additional CP phases set to zero. The vertical positions reproduce the ordering of the mass spectrum, not to scale, and the arrows indicate the solar, atmospheric and short-baseline mass splittings, $\Delta m^2_{\mathrm{SOL}}\equiv\dm{21}$, $\Delta m^2_{\mathrm{ATM}}\simeq|\dm{31}|$ and $\Delta m^2_{\mathrm{SBL}}\simeq\dm{41}$.}
            \label{fig:sterile_hierarchy}
        \end{figure}

        This extended scheme includes four neutrino states with masses $m_i ~(i=1,2,3,4)$ that lead to three different squared-mass differences. Two of them, $\Delta m_{21}^{2}$ and $\Delta m_{31}^{2}$, are the usual mass parameters of the three-neutrino case, while $\Delta m_{41}^{2}$ is an additional mass splitting, characteristic of the presence of one sterile state. This 3+1 framework also requires a $4\times4$ mixing matrix, that is described by six mixing angles and up to ten complex phases. Among these, we have the standard mixing angles $\theta_{12}$, $\theta_{13}$ and $\theta_{23}$, plus three new mixing angles $\theta_{14}$, $\theta_{24}$ and $\theta_{34}$. 
        Among the ten complex phases, seven are unphysical. The remaining three are the CP-violating phase from the standard three-neutrino case, and two extra CP-violating phases. The phases are normally associated to the mixing angles $\theta_{13}$, $\theta_{14}$ and $\theta_{34}$. The $4\times4$ mixing matrix of the 3+1 scenario involves three new rotation (unitary) matrices, namely $W_{14}$, $W_{24}$ and $W_{34}$, that mix the three standard mass eigenstates with the new one. The unitary $4\times4$ matrix $W_{ab} (\theta_{ab}, \eta_{ab})$ represents a complex rotation in the plane of the mass eigenstates $a$ and $b$ ($1\leq a<b\leq4$) by an angle $\theta_{ab}$ and a phase $\eta_{ab}$. Its components are 
        \begin{align}
            &\left[W_{ab} \left(\theta_{ab}, \eta_{ab}\right) \right]_{rs} = \notag \\
            & \quad\, = \delta_{rs} + \left(\cos{\theta_{ab}}-1\right) \left(\delta_{ra} \delta_{sa} + \delta_{rb} \delta_{sb} \right) + \sin{\theta_{ab}} \left( e^{i \eta_{ab}} \delta_{ra} \delta_{sb} - e^{-i\eta_{ab}} \delta_{rb} \delta_{sa} \right) \; .
        \end{align}For simplicity, we will fix all CP violating phases to zero (with $W_{ab} \left( \theta_{ab}, 0 \right) = R_{ab} \left( \theta_{ab} \right)$ being an orthogonal matrix describing a real rotation of angle $\theta_{ab}$), so that the standard parameterisation in the 3+1 scheme is the following\footnote{The order of the product of the matrices $R_{ab}$ in \cref{eq:mixing_matrix} can be chosen in an arbitrary way. Different choices of order give different parameterizations. Here we use $\left[ \left(3,4\right), \left(2,4\right), \left(1,4\right), \left(2,3\right), \left(1,3\right), \left(1,2\right) \right]$.},
        \begin{equation} \label{eq:mixing_matrix}
            U = \prod_{a < b}^4 R_{ab} (\theta_{ab}) = 
            \begin{pmatrix}
                U_{e1} & U_{e2} & U_{e3} & U_{e4}\\
                U_{\mu1} & U_{\mu2} & U_{\mu3} & U_{\mu4}\\
                U_{\tau1} & U_{\tau2} & U_{\tau3} & U_{\tau4}\\
                U_{s1} & U_{s2} & U_{s3} & U_{s4}
            \end{pmatrix} \; .
        \end{equation}
        In this parameterisation, the active-sterile mixing entries of the fourth column of this matrix can be expressed as functions of the active-sterile mixing angles $\theta_{14}$, $\theta_{24}$ and $\theta_{34}$,
        \begin{align}
            \left|U_{e4}\right|^{2}&=\sin^{2}\theta_{14} \label{eq:Ue4}\,,\\
            \left|U_{\mu4}\right|^{2}&=\cos^{2}\theta_{14}\sin^{2}\theta_{24} \label{eq:Umu4}\,,\\
            \left|U_{\tau4}\right|^{2}&=\cos^{2}\theta_{14}\cos^{2}\theta_{24}\sin^{2}\theta_{34} \label{eq:Utau4}\,,\\
            \left|U_{s4}\right|^{2}&=\cos^{2}\theta_{14}\cos^{2}\theta_{24}\cos^{2}\theta_{34} \label{eq:Us4}\,.
        \end{align}
        For $\sin^2\theta_{12}$, $\sin^2\theta_{13}$, $\sin^2\theta_{23}$, $\Delta m_{21}^{2}$ and $\Delta m_{31}^{2}$ (either positive or negative for normal or inverted mass ordering, respectively) we use the best-fit values obtained in the global fit \cite{deSalas:2020pgw} and fix the CP-violating phase of the active sector to zero, as in~\cite{Mangano:2001iu,deSalas:2016ztq,Gariazzo:2019gyi,Froustey:2020mcq,Bennett:2020zkv}\footnote{The effect of the CP phase is discussed in \cite{Froustey:2020mcq,Froustey:2021azz}.}. Notice that their impact is very small anyways~\cite{Froustey:2020mcq,Bennett:2020zkv}. Instead, the mass splitting $\Delta m_{41}^2>0$ and the three mixing angles in equations \eqref{eq:Ue4} to \eqref{eq:Us4} are, a priori, free parameters. In the following, for simplicity we will always consider only one free mixing angle at each time. 
        A more refined treatment would consider either three varying angles, or an effective mixing matrix element, as in \cite{Hagstotz:2020ukm}. We also assume that the active-sterile mixings are small enough that the three-neutrino parameters obtained in global fits~\cite{deSalas:2020pgw} remain valid in the 3+1 case. Indeed, in the parameterisation of \cref{eq:mixing_matrix}, the elements $U_{\alpha i}$ with $\alpha=e,\mu,\tau$ and $i=1,2,3$ differ from their three-neutrino values only by corrections of order $\Uai{\alpha4}$. As illustrated in \cref{fig:sterile_hierarchy} for our benchmark, the sterile flavour is then almost entirely contained in the fourth mass eigenstate, while the flavour composition of the three light states is practically the same as in the three-neutrino case. As our benchmark 3+1 case, we fix these parameters to $\dm{41}=1.29\,\mathrm{eV}^{2}$, $\Uai{e4}=0.01$, $\Uai{\mu4}=\Uai{\tau4}=0$, motivated by a fit of previous DANSS \cite{Alekseev:2018efk} and NEOS \cite{Ko:2016owz} results (see e.g.~\cite{Gariazzo:2018mwd,Dentler:2018sju}).

    \subsection{Neutrino evolution at the MeV epoch} \label{subsec:nuevol}

        The process of neutrino decoupling is not completely instantaneous. This implies that some deviations from equilibrium appear in the neutrino distribution functions, $f_{\nu_{\alpha}}$~\cite{Mangano:2001iu,Froustey:2020mcq,Bennett:2020zkv,Akita:2020szl}. Moreover, it has been shown in previous works that neutrino oscillations become effective at temperatures of $\mathcal{O}\left(\mathrm{MeV}\right)$, exactly when the process of neutrino decoupling takes place. Therefore, in order to properly study neutrino decoupling, we need to consider the evolution of the neutrino density matrix \cite{Gariazzo:2019gyi},
        \begin{equation} \label{eq:density matrix}
            \varrho(p,t)=
            \begin{pmatrix}
            \varrho_{ee} & \varrho_{e\mu} & \varrho_{e\tau} & \varrho_{es} \\
            \varrho_{\mu e} & \varrho_{\mu\mu} & \varrho_{\mu\tau} & \varrho_{\mu s} \\
            \varrho_{\tau e} & \varrho_{\tau\mu} & \varrho_{\tau\tau} & \varrho_{\tau s} \\
            \varrho_{se} & \varrho_{s\mu} & \varrho_{s\tau} & \varrho_{ss}
            \end{pmatrix}\,,
        \end{equation}
        where we have already considered that we are working within a 3+1 framework, and the arguments on the right-hand side have been omitted for clarity. The diagonal terms $\varrho_{\alpha\alpha} (p, t) \equiv f_{\nu_{\alpha}} (p, t)$ are the distribution functions of flavour neutrinos with momentum $p$, and the complex-valued off-diagonal terms encode the phase coherence between flavor components, i.e. the degree to which neutrinos are in coherent flavor superpositions. These are generated by mixing once the flavor distributions differ and drive flavor oscillations. Since we are neglecting any potential neutrino asymmetry, neutrinos and antineutrinos share the same density matrix.

        Before proceeding, we note that it is more convenient to write the evolution equations for the neutrino density matrix as a function of the comoving variables $x=m_e a$, $y=p a$ and $z=T_\gamma a$, where $a$ is the scale factor, normalised so that $z=1$ at early times ($T_\gamma\gg m_\mu$) in the standard case (see \cref{sec:lowreh} for the low-reheating case), and $m_e$ is taken as an arbitrary reference mass scale. Here $p$ is the physical momentum of the particle at a given time. Just by following the background dynamics of the Universe, we get that physical momenta redshifts as $p \propto 1/a$. However, when solving a Boltzmann equation, one usually does not want to track this trivial redshift but to isolate the effect of genuine physical interactions like collisions and flavour oscillations. 
        The evolution of the neutrino density matrix is thus obtained by solving the set of Boltzmann equations \cite{Mirizzi:2012we,deSalas:2016ztq,Saviano:2013ktj,Mangano:2001iu}
        \begin{equation}             \label{eq:drho_dx}
            \frac{d\varrho(y,x)}{dx}
            =
            \sqrt{\frac{3 m^2_{\rm Pl}}{8\pi\rho}}
            \left\{
                -i \frac{x^2}{m_e^3}
                \left[
                    \frac{\mathbb{M}_{\rm F}}{2y}
                    -
                    \frac{2\sqrt{2}G_{\rm F} y m_e^6}{x^6}
                    \left(
                        \frac{\mathbb{E}_\ell+\mathbb{P}_\ell}{m_W^2}
                        +
                        \frac{4}{3}\,\frac{\mathbb{E}_\nu}{m_Z^2}
                    \right),
                \varrho
                \right]
                +\frac{m_e^3}{x^4}\mathcal{I(\varrho)}
            \right\} \, .
        \end{equation}
        The first term in the commutator, proportional to the neutrino mass-squared matrix in the flavor basis, 
        \begin{equation}
            \mathbb{M}_{\mathrm{F}} = U\left(
                \begin{array}{cccc}
                    0 & 0 & 0 & 0\\
                    0 & \Delta m_{21}^{2} & 0 & 0\\
                    0 & 0 & \Delta m_{31}^{2} & 0\\
                    0 & 0 & 0 & \Delta m_{41}^{2}
                \end{array}
                \right)U^{\dagger} \, ,
        \end{equation}
        accounts for the effect of vacuum oscillations. The second term in the commutator, proportional to $G_{\mathrm{F}}$, accounts for matter effects in neutrino oscillations, arising from coherent forward scattering on the background particles, which leaves neutrino momenta unchanged but adds an effective potential to the Hamiltonian. In particular, the terms $\mathbb{E}_{\ell}$ and $\mathbb{P}_{\ell}$ are related to the energy densities and pressure of charged leptons and represent charged-current interactions. For the range of temperatures we are interested in, the contribution of taus is completely negligible, since it is suppressed by $\exp\left(-m_\tau/T\right)$. So, we can safely assume 
        \begin{equation}
            \mathbb{E}_{\ell}=\mathrm{diag}\left(\rho_{e},\rho_{\mu},0,0\right) \,
            \qquad\text{and}\qquad
            \mathbb{P}_{\ell}=\mathrm{diag}\left(P_{e},P_{\mu},0,0\right) \, ,
        \end{equation}
        where $\rho_{\ell}=\rho_{\ell^{-}}+\rho_{\ell^{+}}$ and $\ell=e,\mu$. The contribution of muons is relevant only if one considers active-sterile neutrino oscillations with a large $\Delta m_{41}^{2}$, which shifts the onset of active-sterile oscillations to earlier stages, while it is almost negligible when considering the standard case. Moreover, in our study we consider reheating temperatures much smaller than the muon mass, hence the population of muons after reheating is always suppressed. For this reasons, we ignore the contribution of muons alltogether. 
        The only channel affected by this approximation is the $\Uai{\mu4}$ one, whose effect on \Neff\ can nevertheless be bounded by the results we obtain for $\Uai{\tau4}$ and $\Uai{e4}$. Without muons in the plasma, $\nu_\mu$ interacts only through neutral currents, exactly as $\nu_\tau$, and the $\Uai{\mu4}$ case reduces to the $\Uai{\tau4}$ one. With a fully abundant population of relativistic muons, $\nu_\mu$ would instead also feel a charged-current interaction, as $\nu_e$ does with electrons, and the $\Uai{\mu4}$ case would reproduce the $\Uai{e4}$ one. The true $\Uai{\mu4}$ case therefore lies between these two limits. On the other hand, the term $\mathbb{E}_{\nu}$ is related to the energy densitiy of neutrinos and represents standard neutrino self-interactions
        \begin{equation} \label{eq:enu}
            \mathbb{E}_{\nu} = G_s\frac{1}{\pi^{2}}\left(\int\mathrm{d}yy^{3}\varrho\right)G_s \quad\text{with}\quad G_s=\text{diag}(1,1,1,0) \, .
        \end{equation}
        Finally, the last term $\mathcal{I}\left[\varrho(p,t)\right]$ in \cref{eq:drho_dx}, also known as the \textit{collision term}, accounts for neutrino non-forward interactions. We will comment more on these terms in the following section.

        The integro-differential set of Boltzmann equations for the neutrino density matrices, \cref{eq:drho_dx}, must be solved simultaneously with the continuity equation for the total energy density of radiation, $\rho_{R}$, and total pressure, $P_{R}$, of the relativistic plasma, that includes the electromagnetic components $\gamma$, $e^{\pm}$, $\mu^{\pm}$ (in equilibrium, with a common temperature $T_{\gamma}$) and the considered neutrino states. The equation emerges from the conservation of the stress-energy tensor and, in terms of physical (non-comoving) quantities, reads
        \begin{equation} \label{eq:drhodt}
            \frac{d\rho_R}{dt} = -3H(\rho_R+P_R) \, .
        \end{equation}
        It is more convenient to rewrite it as an equation for the evolution of the comoving photon temperature, using the comoving variables introduced above and the comoving energy density $\rho^{(\rm com)}\equiv(x/m_e)^4\rho^\text{(phys)}$, which we adopt from now on unless otherwise specified:
        \begin{equation} \label{eq:dzodx}
            \frac{dz}{dx} = 
            \frac{ {\displaystyle \sum_{\ell=e,\mu}} \left[ \dfrac{r_\ell^2}{r} J(r_\ell) \right] + G_1(r) - \dfrac{1}{2z^3} {\displaystyle \sum_{\alpha=e}^{s}\frac{d \rho_{\nu_\alpha}}{d x}}
            }{
            {\displaystyle \sum_{\ell=e,\mu}} \left[ r^2_\ell J(r_\ell) + Y(r_\ell) \right] + G_2(r) + \cfrac{2\pi^2}{15} } \, ,
        \end{equation}
        where $r=x/z$, $r_\ell=m_\ell/m_e r$, while the functions $J(r)$ and $Y(r)$ (related to the non-relativistic transition of leptons) and $G_{1,2}(r)$ (related to finite-temperature QED corrections) are defined in eqs.~(B.6), (B.7), (B.9) and (B.10) of~\cite{Gariazzo:2019gyi} (see also eqs.~(18)--(22) of~\cite{Mangano:2001iu}). Moreover, let us notice that the final term in the numerator, the derivative of the neutrino energy density $\rho_{\nu_\alpha}$, can be obtained as an integral of the $d\varrho(y,x)/dx$ from \cref{eq:drho_dx}.
        Solving these differential equations simultaneously accounts for the energy exchange between neutrinos and the electromagnetic plasma. Once $e^\pm$ have annihilated, photons are the only relativistic species left besides neutrinos, and the final energy density of neutrinos can be directly compared with that of photons. It is convenient to express the amount of radiation associated to neutrinos in terms of the well known effective number of relativistic species, which measures the number of neutrino-equivalent species as
        \begin{equation}
            \Neff \equiv \frac{8}{7}\left(\frac{11}{4}\right)^{4/3}\frac{1}{\rho_\gamma} \sum_{\alpha=e}^s \rho_{\nu_\alpha}
            \qquad\text{(after $e^\pm$ annihilation)} \, .
        \end{equation}
        In the standard case, the recommended value is $N_{\mathrm{eff}}=3.044$~\cite{Froustey:2020mcq,Bennett:2020zkv,Akita:2020szl} (slightly enhanced from 3 because of the small entropy transfer from $e^{\pm}$ annihilation to neutrinos in the non-instantaneous decoupling). In the 3+1 framework, the final value of $N_{\mathrm{eff}}$ depends on the mixing parameters with the sterile neutrino, as can be seen in \cite{Gariazzo:2019gyi}, and it can be as large as $N_{\mathrm{eff}}\approx4$ if the oscillations are efficient enough to guarantee a full thermalisation of the new neutrino. This value, however, is in tension with the bounds set from cosmological observations (see e.g.~\cite{Hagstotz:2020ukm,Aghanim:2018eyx}). Although throughout all this section we have developed the formalism in the 3+1 framework, the equations in the standard three-neutrino scenario are recovered by just setting $\Uai{i4}=0$.

    \subsection{Collision terms} \label{subsec:collterms}
        The most complicated term in \cref{eq:drho_dx} is the collision term, $\mathcal{I}\left[\varrho\right]$. Such a term encodes electron-neutrino and neutrino-neutrino interactions and they are normally written as double integrals of some function of the neutrino density matrix and electron distribution functions. A full treatment of the collision terms is beyond the scope of this work, as they have been thoroughly discussed elsewhere \cite{Sigl:1992fn,Froustey:2020mcq,Bennett:2020zkv}. We therefore refer the interested reader to these references for a more detailed discussion. Here, we want to show how to write the collision integrals in presence of sterile neutrinos. 
        
        Collision terms encode charged- and neutral-current interactions, to which sterile neutrinos do not take part. Concerning the electron-neutrino interactions, the couplings between the different neutrino flavors and the electrons in the plasma are encoded in 
        \begin{equation}
            G_L=\mathrm{diag}(g_L,\tilde g_L,\tilde g_L,0)
            \qquad\text{and}\qquad
            G_R=\mathrm{diag}(g_R, g_R, g_R,0) \, ,
        \end{equation}
        where the last zero corresponds to the coupling of the sterile neutrino. The couplings are related to the Weinberg angle, $\theta_W$, by $g_L=\sin^2\theta_W+1/2$, $\tilde g_L=\sin^2\theta_W - 1/2$ and $g_R=\sin^2\theta_W$. For what concerns neutrino-neutrino interactions, the collision term, \Inunu, can be written as shown in appendix~A of \cite{Bennett:2020zkv}. In presence of sterile neutrinos, which do not take part in weak interactions, the phase space functions from eqs.~(A11) of \cite{Bennett:2020zkv} must however be rewritten as
        \begin{align}
            F_{\nu\nu}
            &=
            \left(1-\varrho^{(1)}\right)G_S\varrho^{(3)}G_S
            \left[\left(1-\varrho^{(2)}\right)G_S\varrho^{(4)}G_S+\mathrm{Tr}(\cdots)\right]
            \notag\\
            & \quad \, -
            \varrho^{(1)}G_S\left(1-\varrho^{(3)}\right)G_S
            \left[\varrho^{(2)}G_S\left(1-\varrho^{(4)}\right)G_S+\mathrm{Tr}(\cdots)\right]
            +\mathrm{h.c.} \; , \label{eq:F_nunu}\\[5pt]
            F_{\nu\bar\nu}
            &=
            \left(1-\varrho^{(1)}\right)G_S\left(1-\varrho^{(2)}\right)G_S
            \left[\varrho^{(4)}G_S\varrho^{(3)}G_S+\mathrm{Tr}(\cdots)\right]
            \notag\\
            & \quad \, -
            \varrho^{(1)}G_S\varrho^{(2)}G_S
            \left[\left(1-\varrho^{(4)}\right)G_S\left(1-\varrho^{(3)}\right)G_S+\mathrm{Tr}(\cdots)\right]
            \notag\\
            & \quad \, +
            \left(1-\varrho^{(1)}\right)G_S\varrho^{(3)}G_S
            \left[\varrho^{(4)}G_S\left(1-\varrho^{(2)}\right)G_S+\mathrm{Tr}(\cdots)\right]
            \notag\\
            & \quad \, -
            \varrho^{(1)}G_S\left(1-\varrho^{(3)}\right)G_S
            \left[\left(1-\varrho^{(4)}\right)G_S\varrho^{(2)}G_S+\mathrm{Tr}(\cdots)\right]
            +\mathrm{h.c.} \label{eq:F_nunubar}
            \,,
        \end{align}
        where $G_S$ has already been defined in \cref{eq:enu}, $\varrho^{(i)}=\varrho(y_i)$ and $\mathrm{Tr}(\cdots)$ denotes the trace of the term immediately before it.
        \begin{figure}[t]
            \centering
            \includegraphics[scale=0.6]{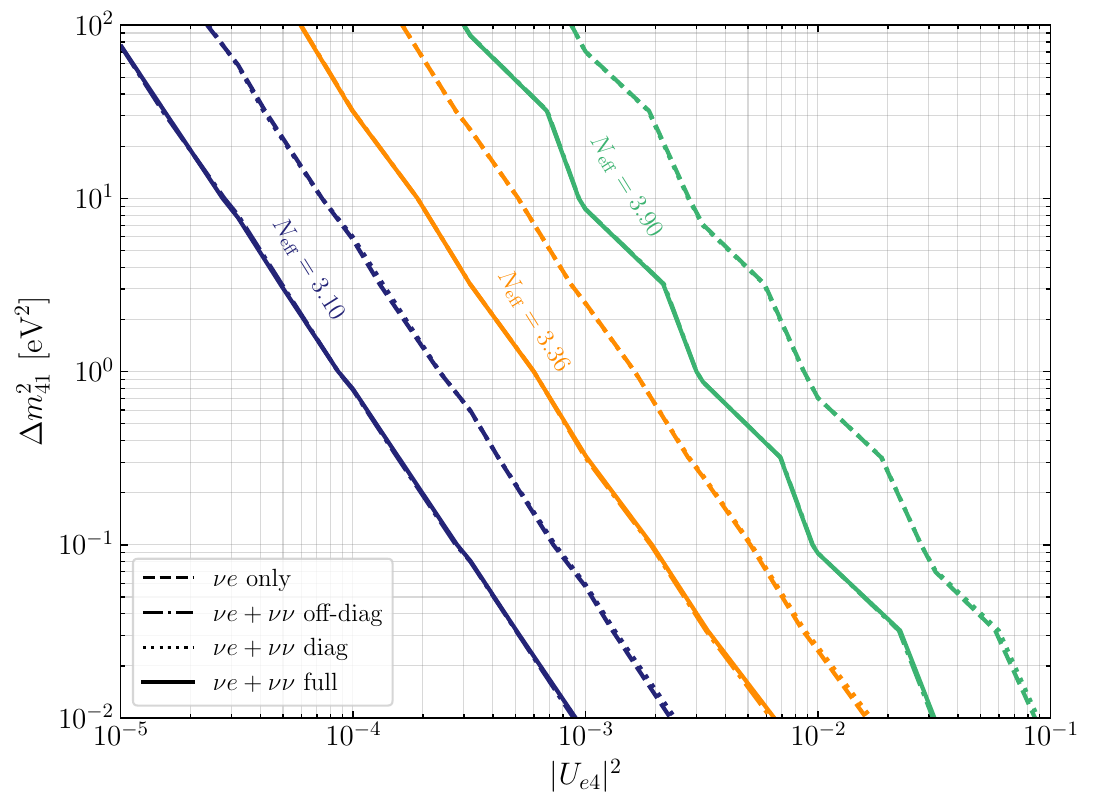}
            \caption{
                Comparison of the effect of different components of the neutrino-neutrino collision terms on the thermalization of the sterile neutrino (in absence of low-reheating), as a function of the mass splitting $\dm{41}$ and mixing matrix component $\Uai{e4}$. All curves include neutrino–electron collision terms. For neutrino–neutrino collisions, we compare four treatments: neglecting them entirely (dashed lines), including the full collision term (solid lines), and retaining only its diagonal (dotted lines) or off-diagonal (dot-dashed lines) contributions. The solid and dot-dashed curves nearly coincide, as do the dashed and dotted curves. Therefore, the inclusion of $\nu\nu$ collisions has a non-negligible impact on \Neff, almost entirely captured by the off-diagonal terms.
            }
            \label{fig:Neff_3p1_coll}
        \end{figure}
        
        To the best of our knowledge, the effect of neutrino-neutrino collision terms in the computation of the sterile neutrino decoupling has never been shown in previous literature. In \cref{fig:Neff_3p1_coll} we show how \Neff\ varies as a function of the active-sterile mixing parameters \dm{41} and \Uai{e4}, for different assumptions about the neutrino-neutrino collision terms.  We show iso-\Neff\ lines for $N_\mathrm{eff} = (3.10,\,3.36,\,3.9)$. The central value corresponds to the upper 95\% bound from Planck 2018 \cite{Aghanim:2018eyx}, while the two extreme values are representative of a non-thermalized and of a nearly fully-thermalized neutrino. As one can see from the figure, the contribution of the diagonal components of \Inunu\ (dotted lines) is almost negligible and the iso-\Neff\ lines are almost equal to those obtained considering the neutrino-electron contributions only (dashed lines). On the other hand, off-diagonal components of \Inunu\ (dashed-dotted lines) do generate a shift in the iso-\Neff\ lines towards smaller values of both the mass splitting and mixing. Equivalently, including off-diagonal components makes \Neff\ larger at fixed $\Delta m^2_{41}$ and $\left|U_{e4}\right|$.
        The explanation for this fact is that the diagonal components of \Inunu\ only redistribute energy among the active neutrinos\footnote{The component corresponding to the sterile state is identically zero because of the $G_S$ matrix inside the phase space functions, equations~\eqref{eq:F_nunu} and \eqref{eq:F_nunubar}.}, while the off-diagonal components damp the active-sterile coherences, $\varrho_{es}$, adding to the damping already provided by neutrino-electron interactions. This decoherence interrupts the $\nu_e\leftrightarrow\nu_s$ oscillations, which would otherwise periodically convert the produced sterile neutrinos back into the active sector, and allows the sterile population to accumulate, thus making active-sterile conversions more effective.
        Notice that including the full neutrino-neutrino terms (solid line) does not make any difference with respect to considering the off-diagonal terms only. We have also verified that considering a damping approximation \cite{Gariazzo:2019gyi,Bennett:2020zkv} instead of the full expression for the off-diagonal components does not introduce significant differences in the results, while allowing for a much shorter computation time (damping terms avoid computing several double integrals).

%
%
\section{Scenarios with very low reheating temperatures} \label{sec:lowreh}
    In the following of this paper, we will consider a simple scenario of reheating which occurs at very low temperatures, as in \cite{Barbieri:2025moq,deSalas:2015glj,PhysRevLett.82.4168,Kawasaki:2000en,Hannestad:2004px,Ichikawa:2005vw,Ichikawa:2006vm,Hasegawa:2020ctq}. In such scenarios, the Universe is initially in a matter domination stage, where almost the totality of the matter energy density is provided by a massive scalar field, $\phi$, which can be the inflaton or another long-lived scalar\footnote{Reheating is usually assumed to take place at very high temperatures, shortly after inflation. In non-standard cosmologies, however, long-lived massive scalars other than the inflaton may exist, and their decays can cause one or more later reheating episodes \cite{Acharya:2009zt,Allahverdi:2010im,Kane:2015jia,Kane:2019nes}.}.
    
    Once the scalar field starts decaying into electromagnetic particles, the radiation component is quickly populated. 
    We only consider radiative decays, i.e.\ we assume that the scalar field decays into photons and $e^\pm$, and not directly into neutrinos or hadrons. Hadronic decays would produce mesons that induce additional proton-neutron conversions before BBN, leading to tighter bounds on the reheating temperature~\cite{Kawasaki:2000en,Hasegawa:2019jsa}. Direct decays into neutrinos can instead relax the bounds down to $\Trh\simeq0.4$~MeV, for suitable branching ratios into the different flavours~\cite{Akita:2026sqe}, although the flavour equilibration induced by neutrino self-refraction restricts this possibility to a narrow region of the parameter space~\cite{Ovchynnikov:2026vlq}. We assume neutrinos are populated via weak interactions with charged leptons and may reach equilibrium with the rest of the thermal plasma if the decay of the scalar field occurs early enough. In our calculations the neutrino sector is initially not populated. This choice does not affect our results, provided that the scalar field dominates the energy density of the Universe at the initial time, as we assume. In this phase, the radiation produced by the decay approaches an attractor solution, $\rho_R\propto a^{-3/2}$, i.e.\ $T\propto a^{-3/8}$, which is independent of the initial conditions~\cite{Scherrer:1984fd,Chung:1998rq,Kawasaki:2000en,Giudice:2000ex}, whereas any pre-existing radiation, including a pre-existing neutrino population, redshifts as $a^{-4}$. The relative weight of the latter therefore decreases as $a^{-5/2}$, and its memory is erased by the entropy released in the decay~\cite{Allahverdi:2019jsc}. We have verified that including a thermal neutrino population at the initial time does not change our results, in agreement with ref.~\cite{Hasegawa:2019jsa}. In case the decay starts too late, the neutrino fluid cannot reach equilibrium with the rest of the relativistic particles, therefore the neutrino energy density is smaller than in the standard case and the final \Neff\ is smaller than the standard prediction.
 
    In order to compute the evolution of the Universe in a low-reheating scenario, the equations discussed in the previous section must be modified. First of all, one should define a quantity that describes the decay of the scalar field. One simple way is to define a reheating temperature, $\Trh$, which ultimately is just a different way of referring to the decay rate $\Gamma_\phi$ of the massive particle. In particular, one can define $\Trh$ through:
    \begin{equation} \label{eq:gamma_phi}
        \Gamma_\phi = 3H(\Trh) \, ,
    \end{equation}
    where $H(T)$ is the Hubble parameter as a function of temperature. As in previous works~\cite{PhysRevLett.82.4168,Kawasaki:2000en,Hannestad:2004px,deSalas:2015glj,Hasegawa:2019jsa,Barbieri:2025moq}, $H(\Trh)$ is evaluated as if the Universe were already radiation dominated at \Trh, i.e.\ neglecting the contribution of the scalar field to the total energy density. This approximation only enters the definition of \Trh: in our numerical calculations, the energy density of the scalar field is always included in the expansion rate, see \cref{eq:rho_tot_lr} below. We thus write
    \begin{equation} \label{eq:H_lr}
        H(\Trh) = \sqrt{ \frac{\rho_{\rm rad}(\Trh)}{3M_{\rm pl}^2}}
        =
        \sqrt{\frac{\pi^2}{90} g_*(\Trh)}
        \frac{\Trh^2}{M_{\rm pl}}
        \,,
    \end{equation}
    where $M_{\rm pl} \equiv 1/\sqrt{8\pi G} = 2.4 \times 10^{18}~\mathrm{GeV}$ is the reduced Planck mass and $g_*(T)$ represents the number of relativistic degrees of freedom at a temperature $T$. Setting $g_*=10.75$, as appropriate for photons, $e^\pm$ and three neutrino species, one obtains that the decay rate of the scalar field can be rewritten as
    \begin{equation} \label{eq:Trh_gammaphi}
        \Gamma_\phi \simeq \left(\frac{\Trh}{0.7\, \text{MeV}}\right)^2\text{s}^{-1} \,.
    \end{equation}
    
    The evolution of the energy density of the scalar field, in comoving coordinates, can be written as a function of its decay width as
    \begin{equation} \label{eq:rho_phi_comoving}
        \frac{d\rho_\phi}{d x} = -\frac{x\rho_\phi\Gamma_\phi}{m_e^2}\sqrt{\frac{3M_{\rm pl}^2}{\rho_{  \rm tot}}} \, .
    \end{equation}
    Since the scalar field is non-relativistic, its physical energy density scales as $a^{-3}$. When computing the comoving energy densities, however, we multiply the physical ones by $x^4$, so that our definition of the total comoving energy density of the plasma now reads
    \begin{equation} \label{eq:rho_tot_lr}
        \rho_{\rm tot} = \sum_{i=\gamma,{\nu_j},e,\mu}\rho_i + \delta\rho(x,z) + x\rho_\phi \, ,
    \end{equation}
    where the term $\delta\rho(x,z)$ arises from finite temperature QED corrections. Let us notice that in writing this equation, we have absorbed a factor $1/m_e$ in the normalization of the comoving $\rho_\phi$. The initial condition on the comoving $\rho_\phi$ is computed using 
    \begin{equation} \label{eq:rho_phi_initial}
        \rho_\phi^{\rm in} = 3 M_{\rm pl}^2\left(\frac{2}{3t_{\rm in}}\right)^2 \frac{x_{\rm in}^3}{m_e^4} \, ,
    \end{equation}
    where the initial time is
    \begin{equation} \label{eq:tin_xin}
        t_{\rm in} = t_0 \left(\frac{x_{\rm in}}{x_0}\right)^{3/2} \, ,
    \end{equation}
    being  $t_0=10^{-3} \, \text{s}$ at $x_0=10^{-2}$, which fixes the normalisation of the scale factor in the low-reheating case, where the plasma is initially almost empty. Notice that the initial condition $\rho_\phi^{\rm in}$ in equation \cref{eq:rho_phi_initial} is independent of $x_{\rm in}$ once $t_{\rm in}$ is substituted using \cref{eq:tin_xin}. The value of $x_{\rm in}$, however, must be carefully selected when performing the numerical calculation, because the energy density $\rho_\phi$ can rapidly decrease from $\rho_\phi^{\rm in}$: if $x_{\rm in}$ is larger than approximately $m_e/(10\,\Trh)$, the initial condition \cref{eq:rho_phi_initial} is not valid anymore because of the decay of the scalar field, and the final results can be incorrect. As a consequence, we always consider $x_{\rm in}\lesssim m_e/(10\,\Trh)$ for performing the calculations.

    The other equation we need to modify follows from the continuity equation of the total energy-momentum in the expanding Universe, from which \cref{eq:dzodx} is derived. In a low-reheating scenario, such equation must be modified to 
    \begin{equation} \label{eq:dz_dx_lr} 
        \frac{d z}{d x} = 
        \dfrac{ -\dfrac{x}{2z^3}\dfrac{d \rho_\phi}{d x} + {\displaystyle \sum_{\ell=e,\mu}} \left[ \dfrac{r_\ell^2}{r} J(r_\ell) \right] + G_1(r) - \dfrac{1}{2z^3} {\displaystyle \sum_{\alpha=e}^{s}\dfrac{d \rho_{\nu_\alpha}}{d x}} 
        }{ 
        {\displaystyle \sum_{\ell=e,\mu}} \left[ r^2_\ell J(r_\ell) + Y(r_\ell) \right] + G_2(r) + \dfrac{2\pi^2}{15} }\,,
    \end{equation}
    which is very similar to \cref{eq:dzodx}, apart from the term containing $d \rho_\phi/d x$. The evolution of the neutrino fluid, instead, is still the one given by \cref{eq:drho_dx}.
    When considering low-reheating scenarios, therefore, we need to solve
    the system of differential equations represented by
    eqs.~\eqref{eq:drho_dx}, \eqref{eq:rho_phi_comoving} and \eqref{eq:dz_dx_lr}.

    \subsection{Three neutrinos} \label{subsec:3nu}

\begin{figure}[t]
            \centering
            \includegraphics[scale=0.6]{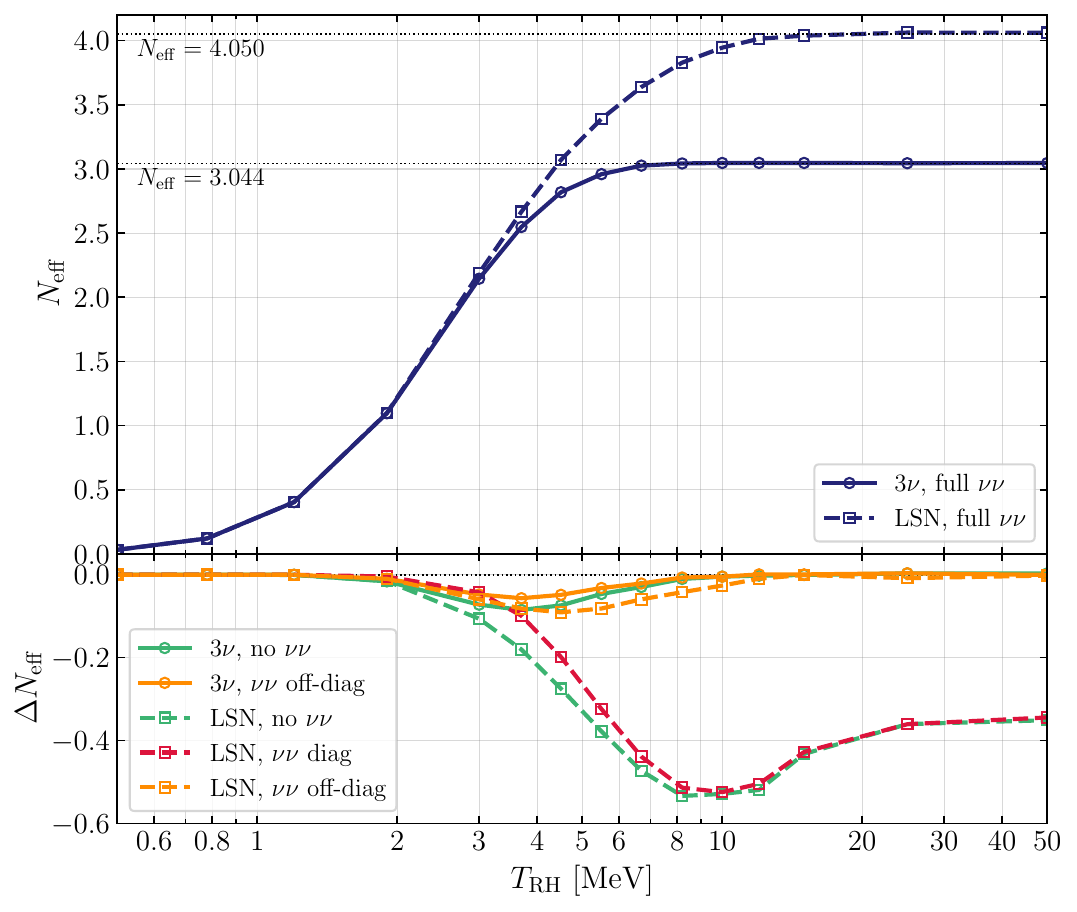}
            \caption{
            \textit{Upper panel:} \Neff\ as a function of \Trh\ in the three-neutrino (solid line, circles) and light sterile neutrino (LSN, dashed line, squares) scenarios, computed with the full neutrino-neutrino collision term \Inunu. Horizontal dotted lines show the asymptotic values $\Neff=3.044$ and $4.050$. \textit{Lower panel:} difference $\Delta\Neff$ with respect to the full calculation when \Inunu\ is neglected (green), when only its off-diagonal components are retained (orange) and, in the LSN case, when only its diagonal components are retained (red). All the LSN lines refer to a 3+1 neutrino scenario with $\Delta m_{41}^2 = 1\,\mathrm{eV}^2$, $|U_{\tau 4}|^2 = 0.01$ and $|U_{e4}|^2 = |U_{\mu 4}|^2 = 0$~\cite{Gariazzo:2018mwd}.
            \label{fig:Neff_nunu}}
        \end{figure}

        Before considering the effect of a sterile state, we recall the main features of very low reheating scenarios in the standard case of three active neutrinos, which we studied in detail in ref.~\cite{Barbieri:2025moq} (see also refs.~\cite{Kawasaki:2000en,Hannestad:2004px,Ichikawa:2005vw,deSalas:2015glj}). Since the scalar field decays only into electromagnetic particles, the neutrino background is not produced directly by reheating, but must be populated from the thermal plasma through weak processes, namely $e^+e^-\to\nu_\alpha\bar\nu_\alpha$ annihilations and $\nu_\alpha e^\pm$ scatterings. The rates of these processes fall below the expansion rate at temperatures of $\mathcal{O}(\mathrm{MeV})$. The efficiency of neutrino production is therefore determined by the time available between the decay of the scalar field, which is controlled by \Trh, and the freeze-out of weak interactions. The resulting value of \Neff\ is shown as a function of \Trh\ by the solid line in the upper panel of \cref{fig:Neff_nunu}. For $\Trh\gtrsim8$~MeV, neutrinos are fully thermalised before decoupling and the standard value $\Neff=3.044$ is recovered, while for lower reheating temperatures \Neff\ rapidly decreases.

        A low reheating temperature also modifies the shape of the neutrino spectra and the relative population of the different flavours. Since the weak rates grow with momentum, neutrinos with large momenta are brought closer to equilibrium than those with small momenta, and the final distributions are distorted with respect to a rescaled Fermi-Dirac spectrum~\cite{Kawasaki:2000en,Hannestad:2004px,deSalas:2015glj}. Moreover, electron neutrinos interact with the $e^\pm$ of the plasma through both charged and neutral currents, whereas $\nu_\mu$ and $\nu_\tau$ only interact through neutral currents, since the abundance of muons is negligible at the relevant temperatures. Electron neutrinos are thus populated more efficiently and remain closer to equilibrium than the other flavours (see \cref{fig:PSDs_3+1} for the analogous 3+1 case). Flavour oscillations, which are effective at the same temperatures, partially transfer the excess of $\nu_e$ to the other flavours. Since electron neutrinos are in turn repopulated more efficiently by the plasma, oscillations increase the overall efficiency of neutrino production, and hence the final value of \Neff~\cite{Ichikawa:2005vw,Barbieri:2025moq}.

        These features determine the cosmological signatures of very low reheating scenarios, which we discuss in \cref{sec:bounds}. The CMB is mostly sensitive to the reduced radiation density and, to a lesser extent, to the corresponding change in the primordial helium fraction, $Y_p$. BBN, instead, is also directly sensitive to the distortions of the $\nu_e$ spectrum, which reduce the rates of the weak processes that interconvert neutrons and protons and increase $Y_p$ (see \cref{subsec:bbn}). Updated bounds on \Trh\ in the three-neutrino case are presented in \cref{subsec:3nu_update}.

        We complement here the analysis of ref.~\cite{Barbieri:2025moq} by assessing the role of neutrino-neutrino interactions in the thermalisation of the neutrino background. The lower panel of \cref{fig:Neff_nunu} shows the difference in \Neff\ with respect to the calculation that includes the full collision term \Inunu, obtained either by retaining only its off-diagonal components or by neglecting \Inunu\ altogether. Neutrino self-interactions do not exchange energy with the electromagnetic plasma, but they redistribute it among the neutrino flavours: in particular, processes such as $\nu_e\bar\nu_e\to\nu_{\mu,\tau}\bar\nu_{\mu,\tau}$ transfer part of the energy from the more populated electron neutrinos to the other flavours. As in the case of flavour oscillations, this reduces the rate of the inverse processes $\nu_e\bar\nu_e\to e^+e^-$, and therefore increases the net transfer of energy from the plasma to the neutrino sector; neglecting \Inunu\ thus leads to underestimating \Neff. Retaining only the off-diagonal components, which damp the flavour coherence and therefore also contribute to flavour equilibration, reduces this bias. On the other hand, the treatment of \Inunu\ has no impact on \Neff\ when neutrinos are fully thermalised ($\Trh\gtrsim10$~MeV), nor at very low reheating temperatures ($\Trh\lesssim2$~MeV), where the neutrino occupation numbers remain small and the inverse processes are negligible. All the three-neutrino results presented in this work, as those of ref.~\cite{Barbieri:2025moq}, are obtained including only the off-diagonal components for \Inunu. In the absence of flavour mixing, no off-diagonal components of the density matrix are generated, and this prescription is equivalent to neglecting \Inunu\ altogether. This explains the difference of up to $0.2$ in \Neff, noted in ref.~\cite{Akita:2026xwu}, between the results obtained without oscillations in ref.~\cite{Barbieri:2025moq} and those of calculations including the full collision term: without oscillations, the diagonal components of \Inunu\ are the only process that redistributes energy among the neutrino flavours. When oscillations are included, the impact of the diagonal components is much smaller (orange solid line in \cref{fig:Neff_nunu}), and of the same order as the differences, $\lesssim0.03$, between our results and those of ref.~\cite{Akita:2026xwu}.. The impact of \Inunu\ in the 3+1 case (dashed lines in \cref{fig:Neff_nunu}) is discussed in \cref{subsec:4nu}.

    \subsection{Four neutrinos} \label{subsec:4nu}

        \subsubsection{A benchmark 3+1 case}

            \begin{figure}[t]
                \centering
                \includegraphics[scale=0.6]{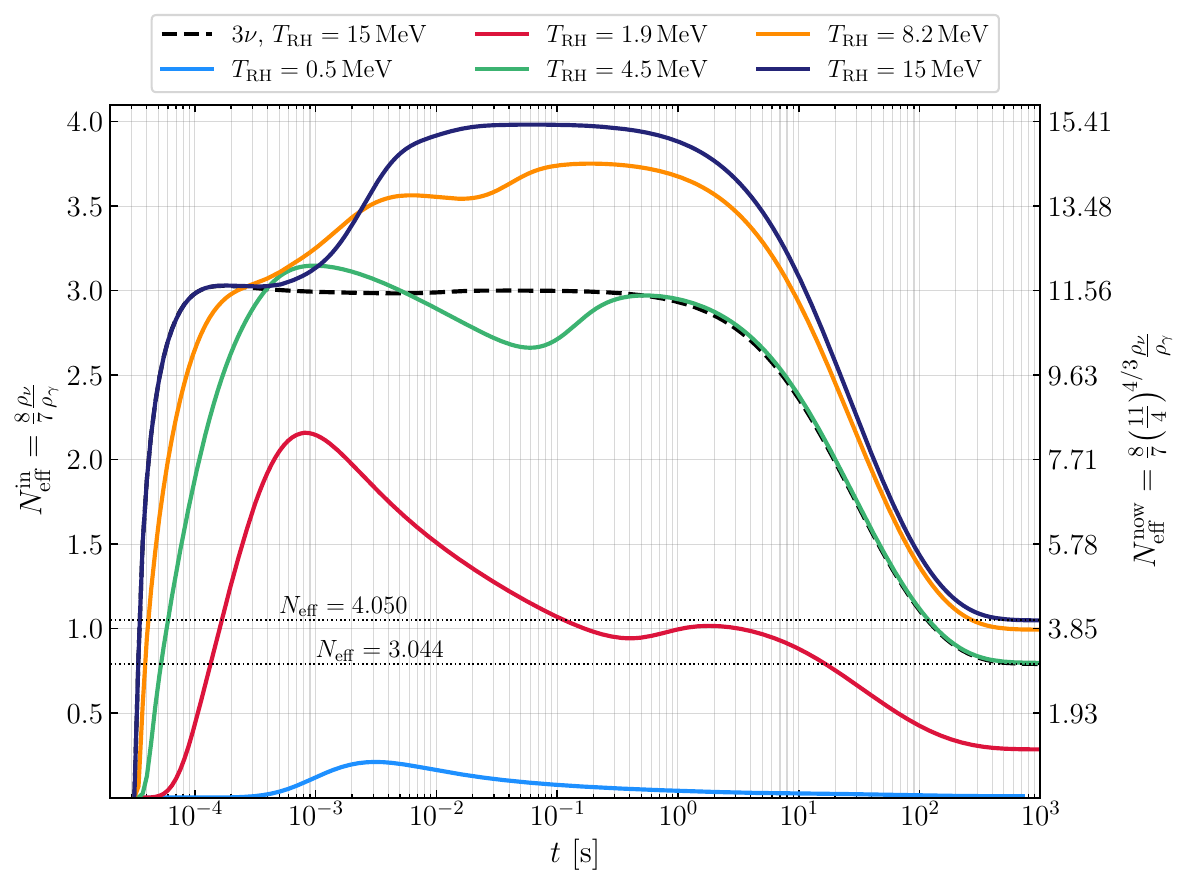}
                \caption{Time evolution of the neutrino-to-photon energy density ratio in a 3+1 neutrino scenario with $\Delta m_{41}^2 = 1\,\mathrm{eV}^2$, $|U_{\tau 4}|^2 = 0.01$ and $|U_{e4}|^2 = |U_{\mu 4}|^2 = 0$~\cite{Gariazzo:2018mwd}, for different reheating temperatures (solid lines). The left and right axes are normalized so that they correspond to $N_\mathrm{eff}$ before and after $e^\pm$ annihilation, respectively. For comparison, the black dashed line shows the standard $3\nu$ case with $T_{\rm RH} = 15\,\mathrm{MeV}$, for which neutrinos are fully thermalized. The horizontal dotted lines mark the final values of $N_\mathrm{eff}$ in the fully thermalized case for each model. For high reheating temperatures, the sterile state is brought into near-equilibrium, and the ratio rises above the three-neutrino plateau. For $T_{\rm RH} = 4.5\,\mathrm{MeV}$, the final value almost coincides with the standard one, $N_\mathrm{eff} \simeq 3.044$. For lower $T_{\rm RH}$, both active and sterile neutrinos remain underpopulated, and $N_\mathrm{eff}$ ends well below 3.}
                \label{fig:Neff_3+1}
            \end{figure}

            \begin{figure}[t]
                \centering
                \includegraphics[scale=0.6]{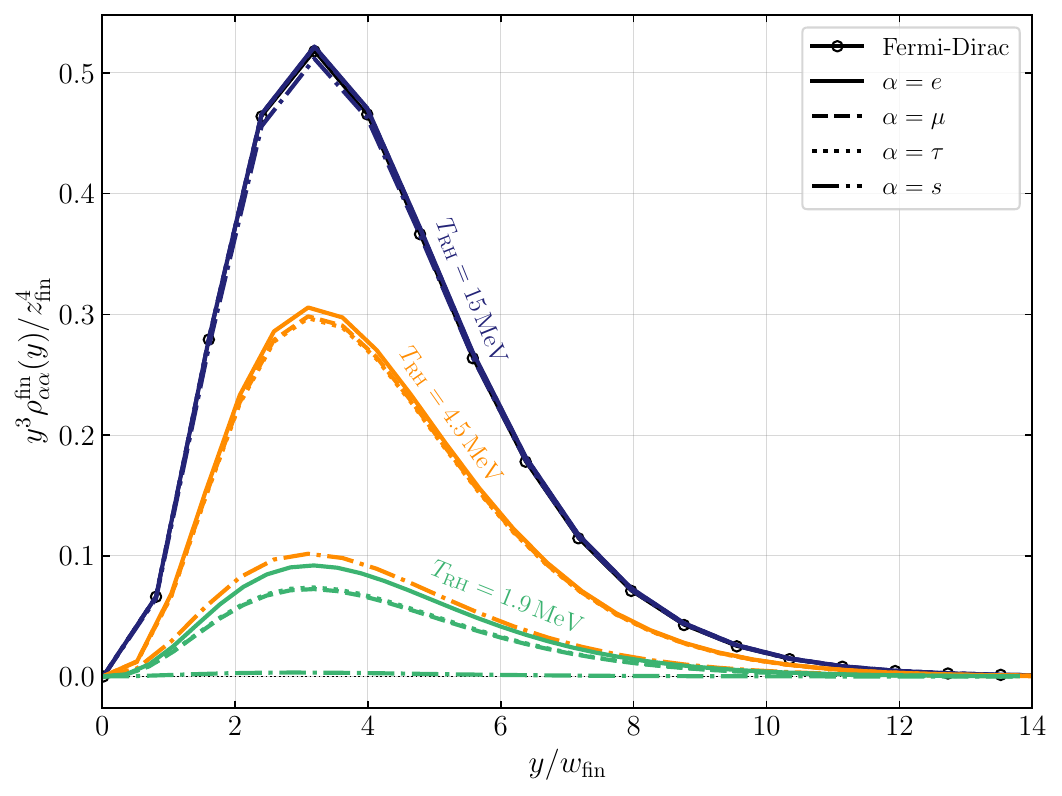}
                \caption{Final neutrino momentum distributions in the same 3+1 scenario as in \cref{fig:Neff_3+1}, for three representative reheating temperatures $T_{\rm RH} = 1.9$, $4.5$ and $15\,\mathrm{MeV}$ (colors). Plotted are the diagonal entries $\rho_{\alpha\alpha}^{\rm fin}$ of the density matrix, weighted by $y^3$ so that the area under each curve is proportional to the corresponding energy density. Line styles distinguish the three active flavors and the sterile state, as indicated in the legend. The black curve with circles is the Fermi-Dirac distribution, which a fully thermalized species would follow.}
                \label{fig:PSDs_3+1}
            \end{figure}

            The presence of a sterile neutrino changes this picture significantly, since the sterile state can only be populated through oscillations of the active neutrinos, whose production is itself limited by the low reheating temperature. In this section we consider a benchmark point, different from the one of \cref{subsec:3+1}, defined by the active-sterile mixing parameters $\dm{41}=1\,\mathrm{eV}^{2}$, $\Uai{\tau4}=0.01$, $\Uai{e4}=\Uai{\mu4}=0$. Such combination can be considered as a representative value and serves the purpose of showing the effect of low-reheating scenarios in presence of light sterile neutrinos. 
            This choice allows to evade all terrestrial bounds, since constraints on the mixing matrix element $\Uai{\tau4}$ are much weaker than those on $\Uai{e4}$ or $\Uai{\mu4}$, but later we will also explore the thermalisation of the sterile neutrino through mixing with different flavours. We want to remark the fact that, given the current available observations, a valid global solution of the short-baseline anomalies seems difficult to obtain, see e.g.~\cite{Archidiacono:2022ich}.

            In \cref{fig:Neff_3+1} we show the time evolution of \Neff\ when a 3+1 scenario is considered. 
            The figure shows very well what happens when we compare a high- (in blue) and several low-reheating scenarios. The blue line clearly shows the moment when active-sterile oscillations bring the new neutrino into equilibrium, well after the scalar field decayed. In such case, we can see that when the thermalization is complete ($\Trh\gtrsim8$~MeV) \Neff\ can reach a value of 4.05 \cite{Gariazzo:2019gyi}. If the temperature decreases, any value between 0 and such number can be produced. In particular, notice how $\Trh\simeq4.5$~MeV (green line) gives $\Neff\simeq3$, mimicking the three-neutrino case (black dashed line) but with a different sharing of the energy density among the four neutrino flavours, and distribution functions far from equilibrium.
  
            Finally, in \cref{fig:Neff_nunu}, we propose the evolution of \Neff\ as a function of \Trh, for different choices on the neutrino-neutrino collision terms. The results we obtain here are qualitatively similar to those already discussed in the previous section, with the difference that the lines without off-diagonal collision terms (green and red) correspond to lower values of \Neff. This was already shown in \cref{fig:Neff_3p1_coll}, obtained without considering low-reheating and therefore correspond to the asymptotic case $\Trh\rightarrow\infty$. The impact of diagonal \Inunu\ components is below numerical uncertainty.

        \subsubsection{Full scan of the parameter space}\label{subsec:4nu_scan}

            Given our findings from previous sections, let us now discuss the full dependency of \Neff\ on \Trh\ and the active-sterile mixing parameters, \dm{41} and $\Uai{\alpha4}$. All the following results are obtained considering a Gauss-Laguerre spacing for $N_y=40$ nodes, damping terms for the off-diagonal collision terms and no diagonal \Inunu\ components.

            \begin{figure}[t]
                \centering
                \includegraphics[scale=0.6]{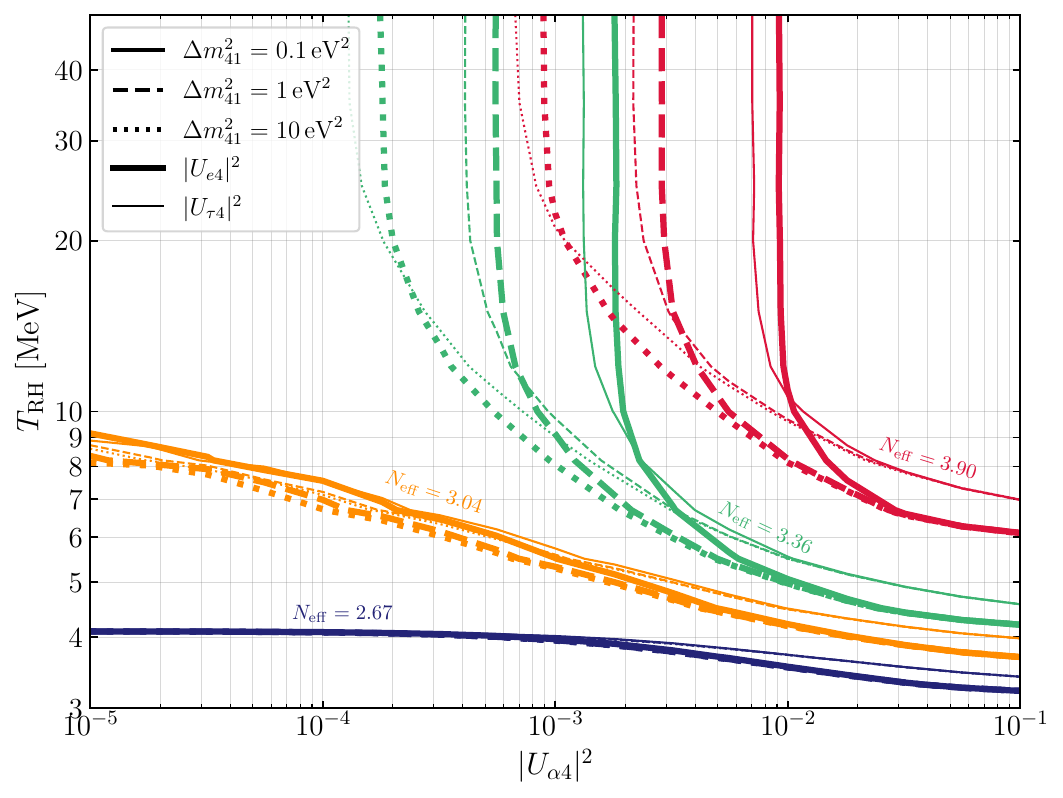}
                \caption{Variation of \Neff\ as a function of \Trh, \Uai{e4} (thick lines) or \Uai{\tau4} (thin lines) for three selected values of \dm{41} (0.1~eV$^2$ in solid, 1~eV$^2$ in dashed and 10~eV$^2$ in dotted style), in the 3+1 case with low reheating temperatures from 3 to 50 MeV. The colors indicate different values of \Neff.}
                \label{fig:Neff_3p1lr}
            \end{figure}
        
\begin{figure}[p]
                \centering
                \includegraphics[scale=0.6]{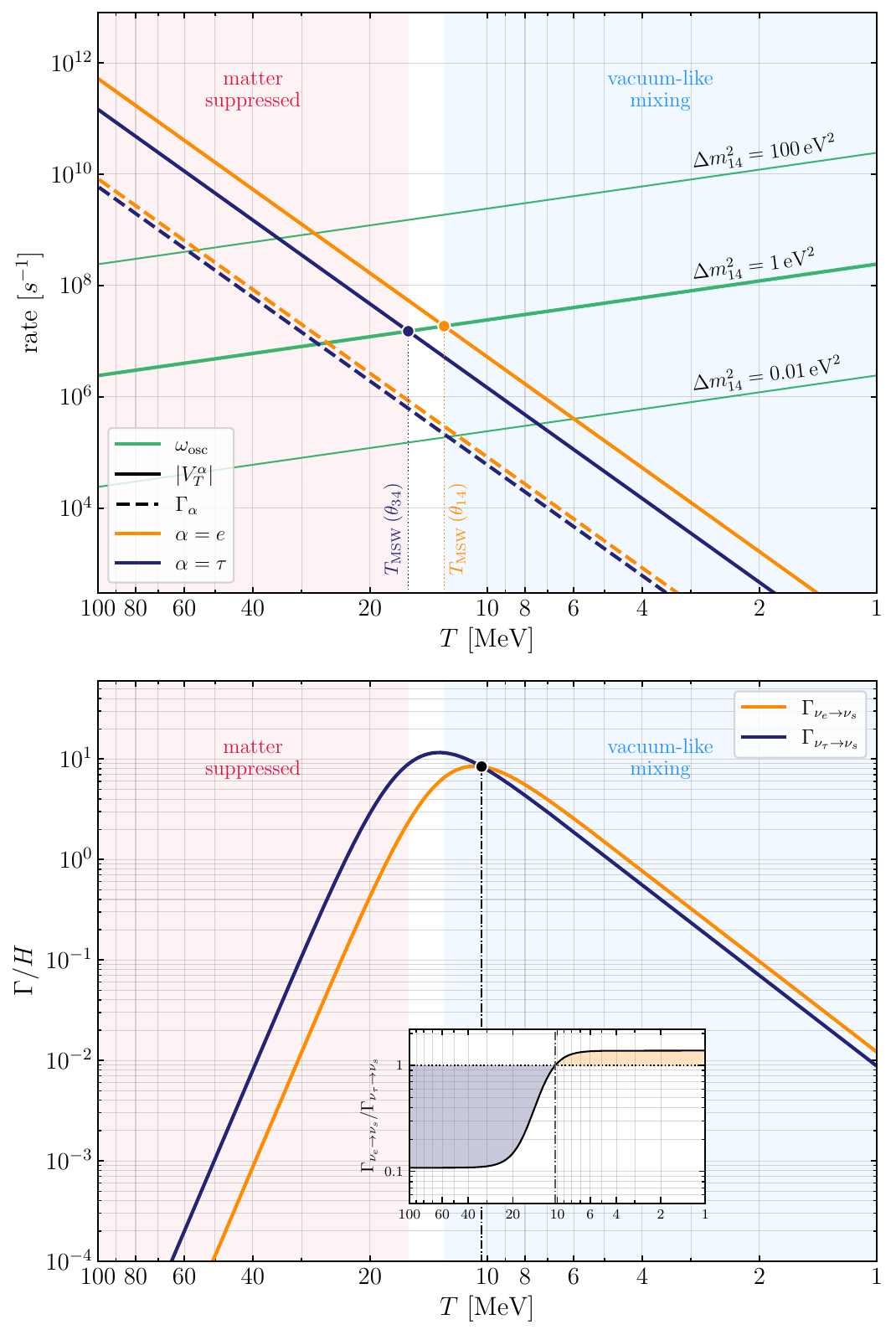}
                \caption{Rates controlling active--sterile neutrino conversion in the early Universe, as functions of the photon temperature. \emph{Upper panel:} vacuum oscillation frequency $\omega_{\rm osc}=\Delta m^2_{41}/2E$ (green); magnitude of the thermal matter potential $|V_T^\alpha|$ (solid); and the total weak interaction rate of the active neutrino, $\Gamma_\alpha(p)\simeq C_\alpha G_{\rm F}^2\,p\,T^4$ with $C_e=1.27$ and $C_{\mu,\tau}=0.92$ taken from~\cite{Abazajian:2001nj} (dashed); for $\alpha=e$ (orange) and $\alpha=\tau$ (dark blue). Circles mark an estimate of MSW temperatures, separating the region in which the in-medium mixing is suppressed as $\sin^2 2\theta_\mathrm{m} \simeq \omega_{\rm osc}^2 \sin^2 2\theta\,/ (V_T^\alpha)^2$ (red shading) from the region in which vacuum mixing is recovered (blue shading). Because $\nu_e$ couples to the $e^\pm$ background through both charged and neutral currents, $|V_T^e|\simeq3.57\,|V_T^\tau|$ while $\Gamma_e/\Gamma_\tau \simeq 1.38$, so that $T_{\rm MSW}(\theta_{14})<T_{\rm MSW}(\theta_{34})$. \emph{Lower panel:} the resulting production rate $\Gamma_{\nu_\alpha\to\nu_s}$, normalised to the Hubble rate, for $\Delta m^2_{41}=1\ {\rm eV}^2$ and $|U_{\alpha4}|^2=0.01$. 
                The dot-dashed line marks the temperature at which the two rates are equal, i.e.\ where the flavour ordering reverses. The inset shows their ratio, which interpolates between $(\Gamma_e/\Gamma_\tau)(V_T^\tau/V_T^e)^2\simeq0.1$ in the matter-suppressed regime, where the $\nu_\tau$ channel is the more efficient one, and $\Gamma_e/\Gamma_\tau\simeq1.4$ at low temperature, where the ordering is set by the collision rates alone and the $\nu_e$ channel wins. All rates are evaluated at the mean neutrino energy $\langle E\rangle\simeq3.15\,T$.}
                \label{fig:MSW_and_rate}
            \end{figure}

            In \cref{fig:Neff_3p1lr} we show the iso-\Neff\ contours as a function of the reheating temperature and the mixing matrix element \Uai{e4} (thick lines) or $\Uai{\tau4}$ (thin lines), for three different values of the mass splitting \dm{41}. From this figure we learn several important points. First of all, when the reheating temperature is very small, the active-sterile mixing angle has almost no impact on the final value of \Neff, and it does not matter if there are three or four neutrinos: in this cases, there is no time to produce sterile neutrinos through oscillations because active neutrinos are populated very late, when active-sterile oscillations generated by the \dm{41} are not effective anymore (see upper panel of \cref{fig:MSW_and_rate}). Secondly, when \Trh\ is above 10~MeV, its impact is significantly reduced, but it can still have an impact when large mass splittings \dm{41} are considered. This is a consequence of the fact that oscillations corresponding to higher \dm{41} take place earlier in time, and therefore they could be not effective when \Trh\ is in the intermediate range. 

            \begin{figure}[h]
                \centering
                \includegraphics[scale=0.6]{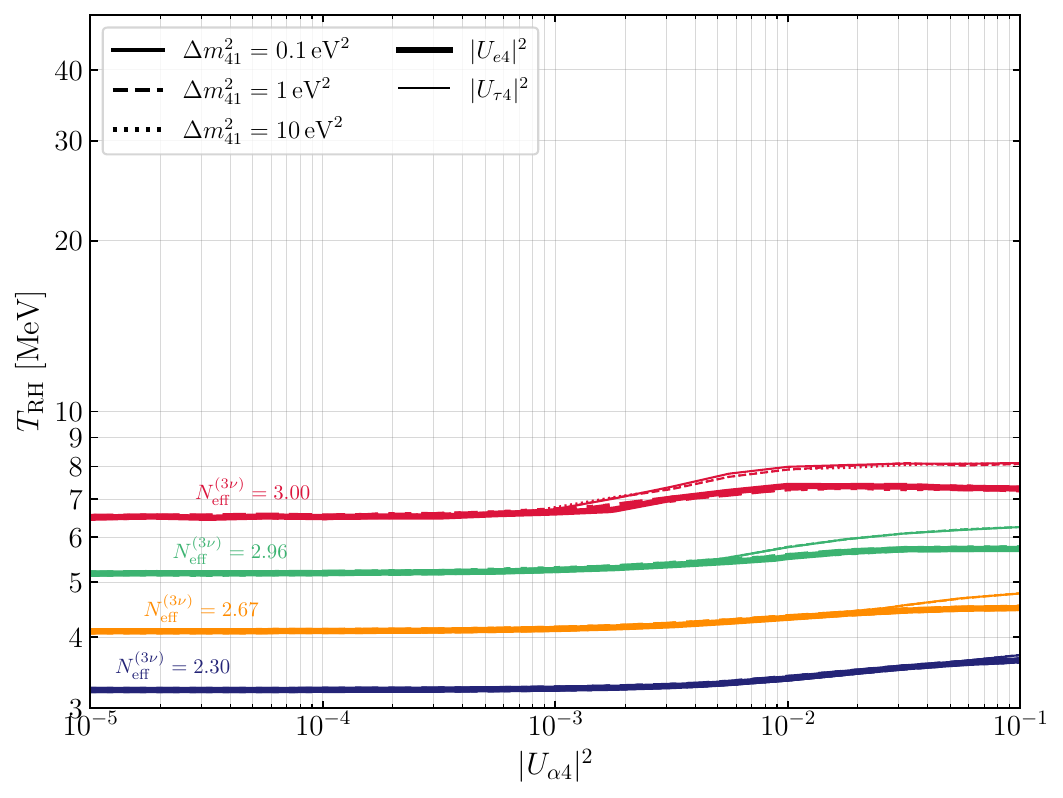}
                \includegraphics[scale=0.6]{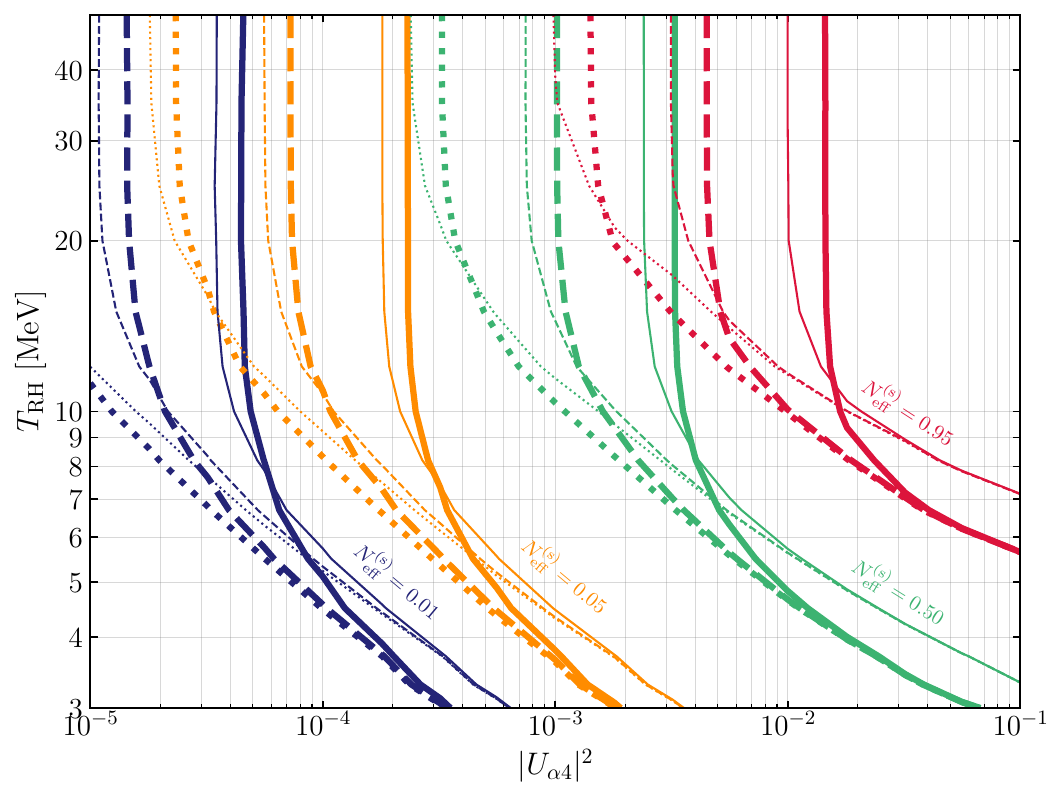}
                \caption{Variation of the fraction of \Neff\ corresponding to active (upper panel) and sterile (lower panel) neutrinos as a function of \Trh, \Uai{e4} (thick lines) or \Uai{\tau4} (thin lines) for three selected values of \dm{41} (0.1~eV$^2$ in solid, 1~eV$^2$ in dashed and 10~eV$^2$ in dotted style), in the 3+1 case with low reheating temperatures from 3 to 50 MeV. The colors indicate different values of \Neff.}
                \label{fig:Neff_3p1lr_sep}
            \end{figure}
        
            Finally, we also see that by opening the electron rather than the tau mixing channel has a modest but systematic effect on \Neff, whose sign reverses with \Trh.
            Both differences originate from the fact that $e^\pm$ are present in the plasma while $\tau^\pm$ are not, but they act through two distinct mechanisms, illustrated in \cref{fig:MSW_and_rate}.
            The first is the thermal matter potential. Since $\nu_e$ couples to $e^\pm$ through charged as well as neutral currents, whereas $\nu_\tau$ couples only through neutral currents, the matter potential felt by $\nu_e$ is larger than the one felt by $\nu_\tau$. In the matter-dominated regime, the in-medium mixing is damped by the matter potential, so sterile production through the electron channel is suppressed more than through the tau channel. The second is the collision rate, $\Gamma_\alpha$.
            In the absence of quantum damping, the sterile production rate can be written as $\Gamma_s\simeq\frac{1}{4}\,\Gamma_\alpha\sin^22\theta_\mathrm{m}$~\cite{Dodelson:1993je,Abazajian:2001nj}, where $\Gamma_\alpha\simeq C_\alpha G_\mathrm{F}^2\,p\,T^4$ is the total weak interaction rate of $\nu_\alpha$ and $\theta_\mathrm{m}$ is the in-medium active-sterile mixing angle. At lower temperatures matter effects are negligible, $\theta_\mathrm{m}$ reduces to the vacuum mixing angle, and the production rate is governed by $\Gamma_\alpha$ alone.
            The same charged currents that enhance the $\nu_e$ matter potential also give a larger interaction rate to that flavour, making the electron channel the more efficient one. Moreover, although both flavours are repopulated by $e^+e^-$ annihilation, for $\nu_e$ this proceeds through both charged and neutral currents making it faster than for $\nu_\tau$. At low \Trh, where the active states are themselves incompletely thermalised, this further delays the thermalisation of $\nu_\tau$. The two effects compete, and \Trh\ selects which dominates, since it sets the highest temperature at which sterile production can occur.
            For high \Trh, the matter-suppressed regime is sampled, the tau channel is more efficient, and the iso-\Neff\ contours of \cref{fig:Neff_3p1lr} for $|U_{\tau4}|^2$ lie at smaller mixing than those for $|U_{e4}|^2$, so the region at higher \Neff\ is wider, in agreement with \cite{Gariazzo:2019gyi}. For low \Trh, production occurs entirely in the unsuppressed regime, the ordering is set by $\Gamma_\alpha$, and the electron channel wins (see the lower panel and the inset of \cref{fig:MSW_and_rate}), displacing the $|U_{\tau4}|^2$ contours towards higher \Trh.
            Subtracting energy from the tau neutrino also delays the thermalization of active states. Notice that the presence of muons at very large temperatures mildly affects the oscillations associated to $\Uai{\mu4}$, not shown here, for which the iso-\Neff\ contours would lie, therefore, in between the ones for \Uai{e4} and $\Uai{\tau4}$.

            In order to better understand the different effect of neutrino oscillation parameters and of the reheating temperature, we propose in \cref{fig:Neff_3p1lr_sep} the separate contribution of active neutrinos (upper panel) and of the sterile neutrino (lower panel) to the total \Neff. It is easy to notice that the production of active neutrinos depends almost exclusively on the reheating temperature. For $\Trh\simeq 7-8$~MeV, we reach the full equilibrium of active neutrinos, with $\Neffa\simeq3.04$. For very large active-sterile mixing angles, a small fraction of energy density is subtracted from active neutrinos and $\Neffa\simeq3.04$ is reached at slightly larger \Trh. Notice the almost complete independence of the results on the mass splitting \dm{41} and type of oscillation channel (\Uai{e4} or $\Uai{\tau4}$), apart from the large $\Uai{\alpha4}$ region. Concerning the sterile neutrino, instead, we can see that its production is different when we consider small or large \Trh. The difference is visible in the fact that at small \Trh, for which a maximum $\Neffs\simeq0.5$ is reached, there is almost no dependence on \dm{41}, because active-sterile oscillations take place too late for it to have an impact, while at large \Trh\ the production is more efficient for larger \dm{41} and the iso-\Neff\ contours become almost independent of \Trh, because active-sterile oscillations take place after the scalar field decays into standard model particles. Again, these results are in full agreement with those from \cite{Gariazzo:2019gyi}, for the standard thermal history.

%
%
\section{Cosmological observables} \label{sec:bounds}

    In this section we employ our results on the dependence of \Neff\ from section~\ref{subsec:4nu_scan} to constrain the reheating temperature and active-sterile mixing parameters by means of cosmological observations such as BBN and CMB.

    \subsection{Big Bang nucleosynthesis} \label{subsec:bbn}

        In order to use BBN to put constraints on low reheating scenarios in presence of sterile neutrino states, we have modified the latest version of {\tt PArthENoPE} code \cite{Gariazzo:2021iiu}. In particular, in the following we have employed the value of neutron lifetime, $\tau_n = (878.3 \pm 0.4)$ s \cite{ParticleDataGroup:2026mpi}.

        We can summarize the effect of neutrino distributions on the production of primordial yields of light elements during BBN as follows:
        \begin{itemize}
            \item the comoving energy density of all neutrino flavors, $\rho_\nu$, appears in {\tt PArthENoPE} through the quantity
            \begin{equation} \label{eq:rhonuh}
                \hat{\rho}\equiv \frac{\rho_\nu}{z^4} = \frac{7\pi^2}{120}\, \left(\frac{4}{11}\right)^{4/3}\, N_{\mathrm{eff}}^{\mathrm{now}},
            \end{equation}
            and contributes in two ways in the code evolution: first of all, it is one of the components in the radiation energy density, $\rho_{\rm R}$, that enters the Hubble expansion rate; secondly, it also appears in the continuity equation (\ref{eq:drhodt}), which in {\tt PArthENoPE} is handled by defining the function \cite{Serpico:2004gx} 
            \begin{equation} \label{naux}
                \mathcal{N}=\frac{1}{z^4}\left(x \frac{d\rho_\nu}{dx}\right).
            \end{equation}
            A non-zero value of $\mathcal{N}$ is an indication of not complete decoupling of the neutrino sector from the electromagnetic plasma, so that in the standard scenario $\mathcal{N}$ is not zero only during the $e^\pm$ annihilation stage, due to the small entropy transfer (order percent) to neutrinos.  Note that, strictly speaking, these two contributions are not additive and then their cumulative effect on the abundances will be shown in the plots, labeled as $\hat{\rho}+\mathcal{N}$;

            \item the distribution of electron neutrinos, $f_{\nu_e}$, directly enters the charged current weak rates, which govern the neutron-proton chemical equilibrium (in the following we will refer to this contribution as $\Gamma_\mathrm{weak}$).
        \end{itemize}

        \begin{figure}[t!]
            \centering
            \includegraphics[scale=0.41]{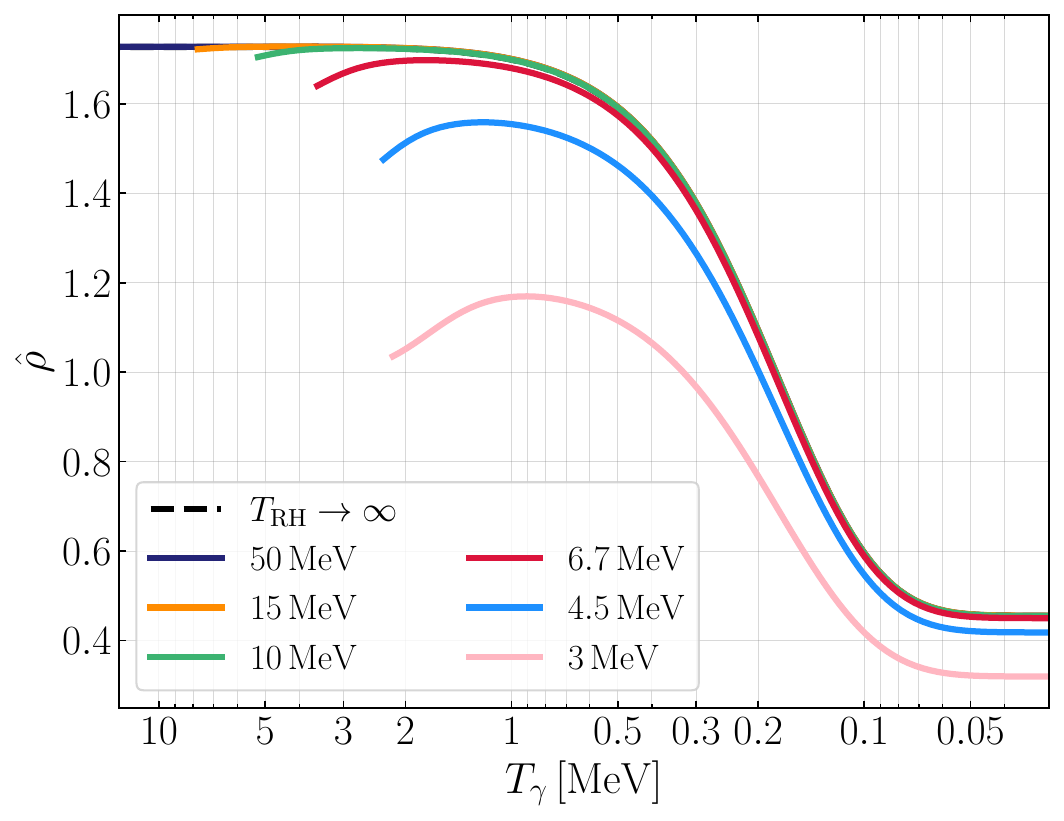}
            \includegraphics[scale=0.41]{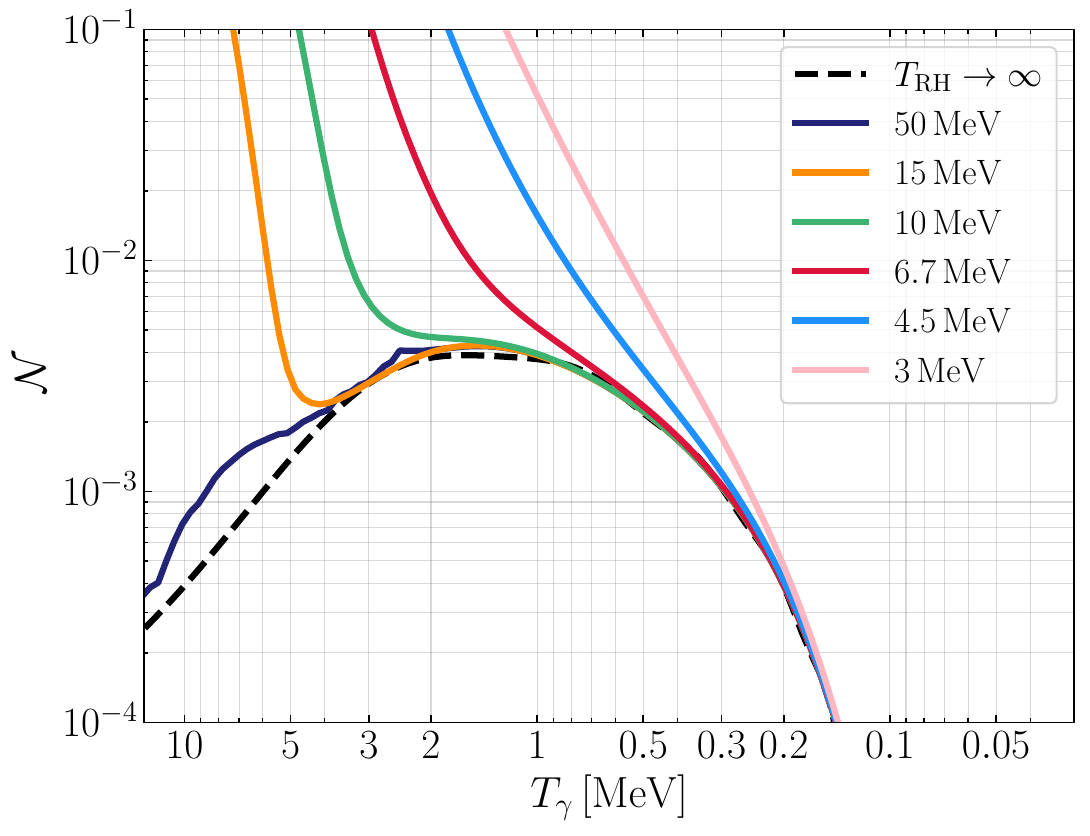}
            \includegraphics[scale=0.41]{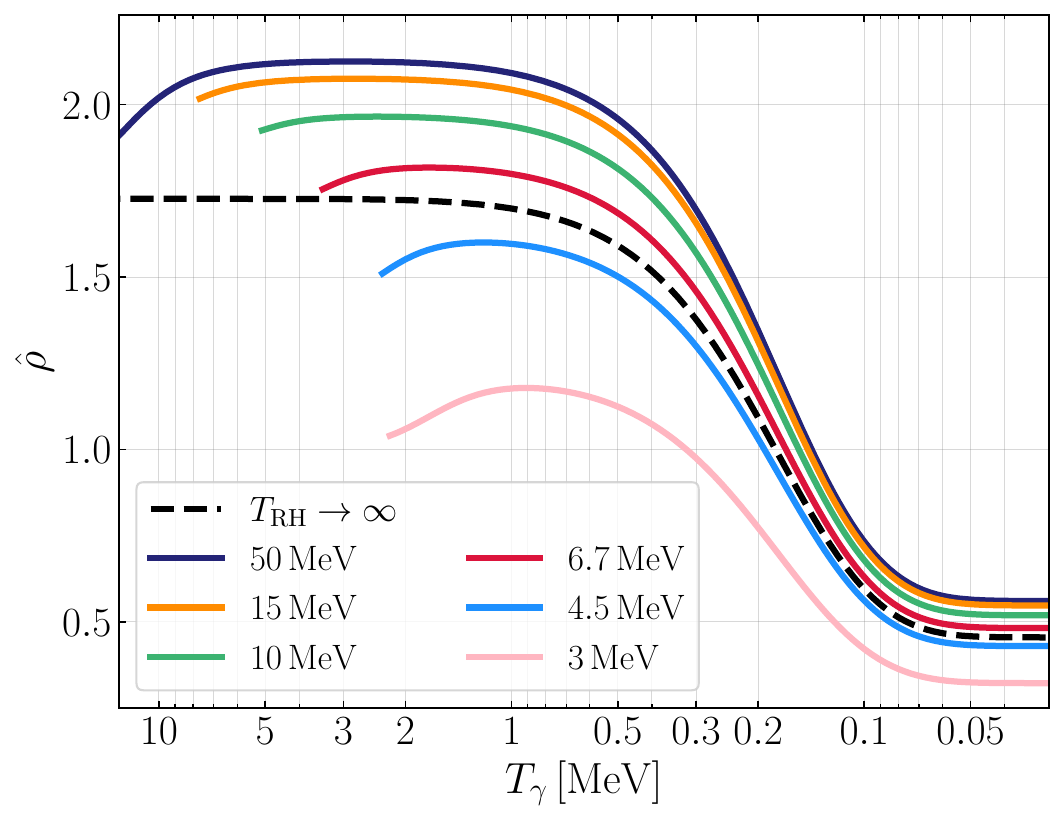}
            \includegraphics[scale=0.41]{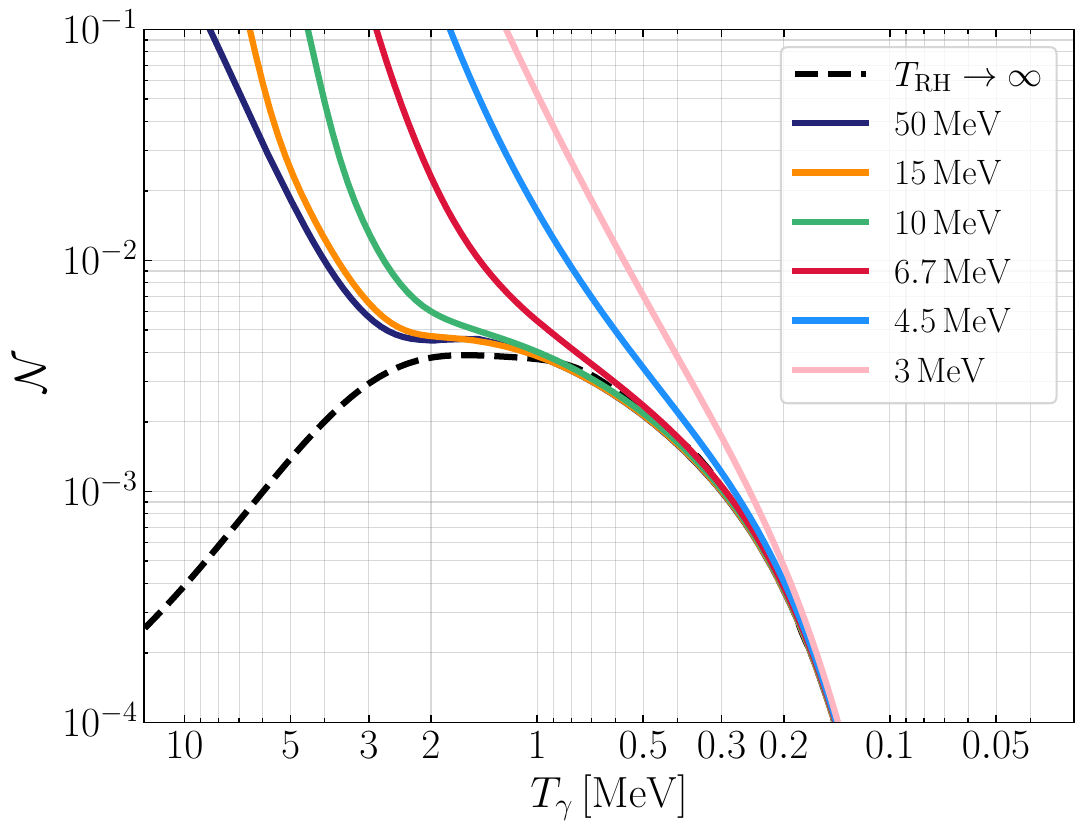}
            \caption{The functions $\hat{\rho}$ (left) and $\mathcal{N}$ (right) for different values of $\Trh$ (50, 15, 10, 6.7, 4.5, 3 MeV) for two example values of the sterile parameters in the 3+1 scheme, $\dm{41}=0.1$ eV$^2$ and $\Uai{e4}=10^{-5}$ (top) and $\dm{41}=3.2$ eV$^2$ and $\Uai{e4}=0.001$ (bottom), compared to their standard values (black dashed line).}
            \label{fig:rhoNexamples}
        \end{figure}

        We then calculate light element yields by using in {\tt PArthENoPE} the grid values of $\hat{\rho}$, $\mathcal{N}$ and $f_{\nu_e}$ resulting from the evolution of the {\tt FortEPiaNO} code. In particular, as in our previous paper \cite{Barbieri:2025moq}, for the weak rates we have calculated the Born integrals, but implemented the radiative corrections to these modified Born rates all over during the BBN evolution. This represents an improvement with respect to our previous analysis of low reheating scenarios without sterile contribution \cite{deSalas:2015glj}, where a global correction to the weak rates was applied at the end for taking into account the effect of radiative corrections.

        We report in \cref{fig:rhoNexamples} an example of the evolution with photon temperature of $\hat{\rho}$ (left column) and $\mathcal{N}$ (right column) in the 3+1 scheme for different decreasing values of $\Trh$ (corresponding to different colours), compared to their standard value (black dashed lines). In particular, the upper row corresponds to $\dm{41}=0.1$ eV$^2$ and $\Uai{e4}=10^{-5}$ (small mass and angle), while the lower one to $\dm{41}=3.2$ eV$^2$ and $\Uai{e4}=0.001$ (larger mass and angle). The upper plots are very similar to what obtained in the standard $3\nu$ scheme. This is true in general for small values of the angle, say $\Uai{e4}=10^{-5}-10^{-4}$, independently from the value of the mass difference, since small mixing angle suppresses oscillations and the number of neutrinos is very close to 3. In particular, the decrease of the values of $\hat{\rho}$ with $\Trh$ corresponds to the decrease of $\Neff$, due to the later and later production of neutrinos. On the other side, the lower left plot shows, for high $\Trh$, values of $\hat{\rho}$ larger than the standard one, corresponding to the increase of $\Neff$ with respect to 3 when the oscillation are efficient during the entire time range of BBN. As for $\mathcal{N}$, in the right plots, the initial (large temperature) decreasing branch of each curve is due to neutrino heating from electromagnetic plasma, which smoothly tends toward the standard behavior due to $e^\pm$ annihilation stage. As expected, the lower $\Trh$ is, the larger the distortion of this function is with respect to its standard value, in particular the smaller is the value of $T_\gamma$ at which the standard expression is recovered. 
        
        \begin{figure}[t]
            \centering
            \includegraphics[scale=0.41]{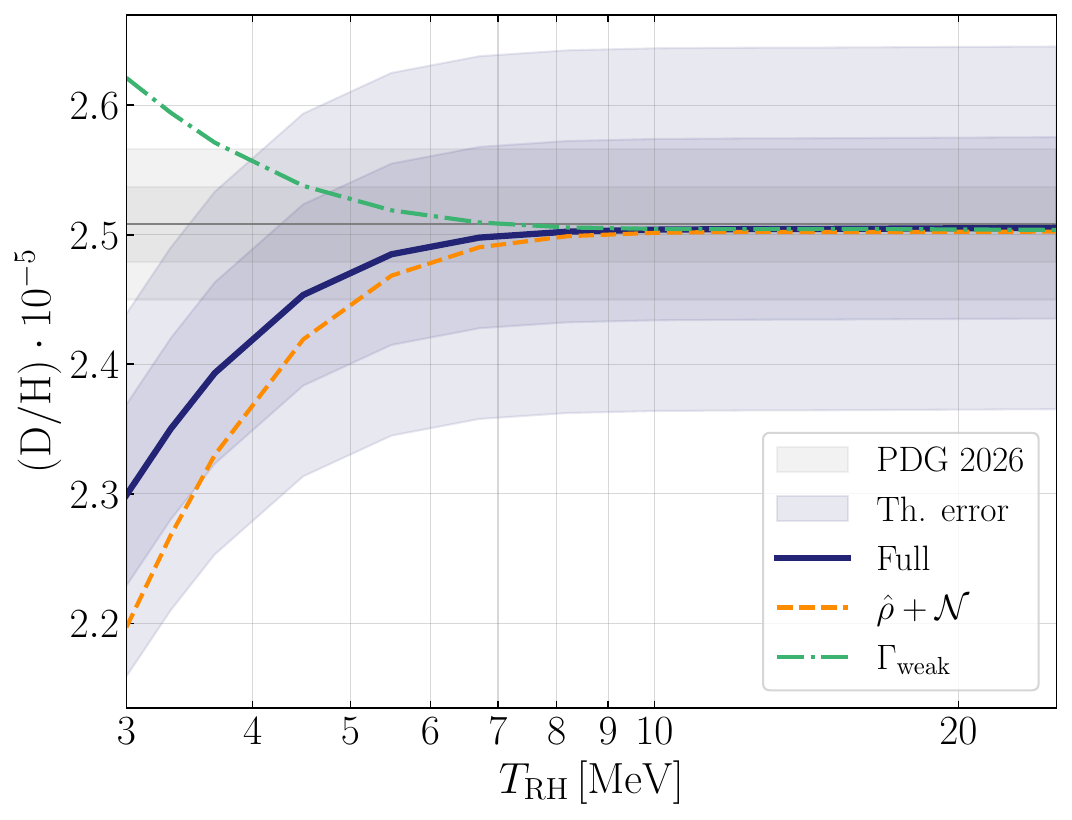}
            \includegraphics[scale=0.41]{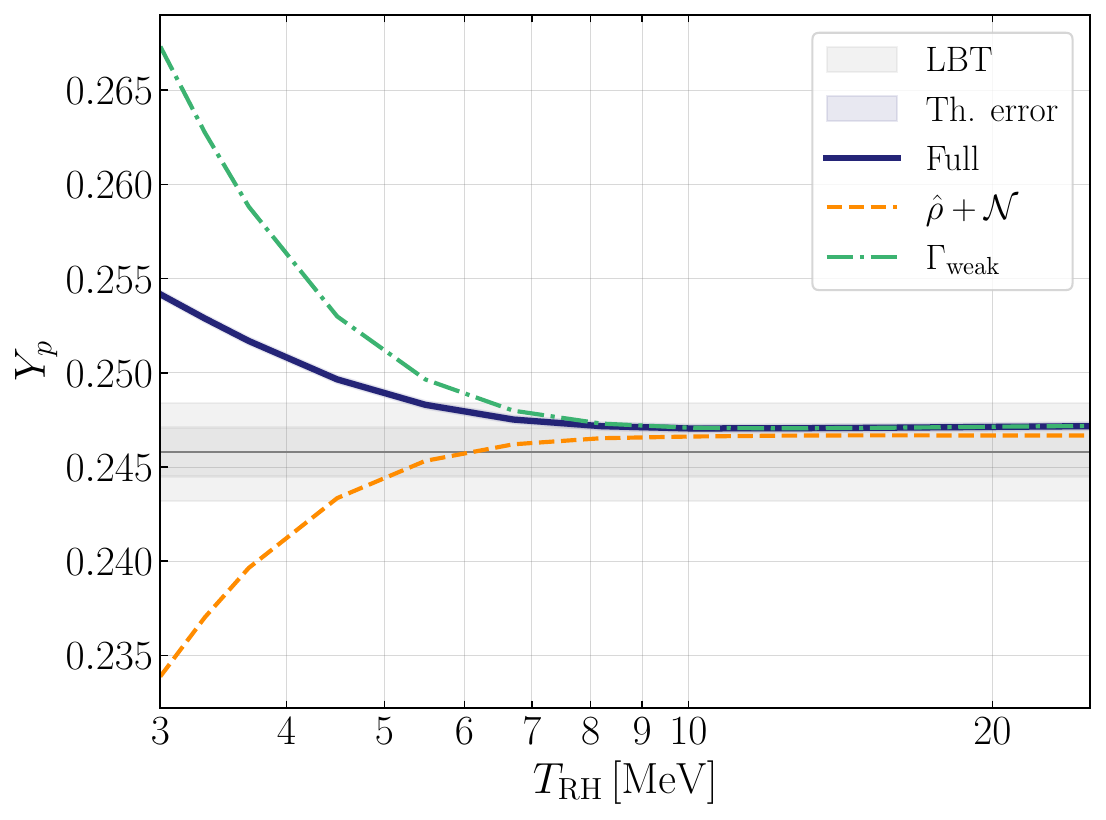}
            \caption{Deuterium (left) and helium-4 (right) abundances as a function of the reheating temperature in the standard $3\nu$ scheme for $\omega_b=0.02242$. The different lines represent the total value (blue, solid) and the single contributions from neutrino energy density (orange, dashed) and weak rates (green, dot-dashed).}
            \label{fig:3nu}
        \end{figure}

        In order to describe the differences induced by the presence of the sterile state, we start from the final values of the abundances in the standard $3\nu$ scheme, reported in \cref{fig:3nu} as a function of the reheating temperature. In the plots, we report the single effect on each abundance of each contribution ($\hat{\rho}+\mathcal{N}$, orange, dashed lines and $\Gamma_\mathrm{weak}$, green, dot-dashed lines) together with the resulting value (Full, blue, solid line). As expected, the $\hat{\rho}+\mathcal{N}$ contribution, both in deuterium and helium yields, is an increasing function of $\Trh$, due to the fact that at low reheating temperatures the production of neutrinos is less efficient (lower values of $\Neff$ with respect to the standard case), the expansion rate is lower (longer time scales) and less neutrons remain for the production of light abundances. On the other side, at low reheating temperatures the variation in the electron neutrino distribution produces a decrease in the weak rates and then an early decoupling of the processes responsible for the interconversion between protons and neutrons. This increases the freeze-out value of the $n/p$ abundance ratio and the final value of $Y_p$, and to a lesser extent the Deuterium abundance. The result of these two competing contributions on the abundances is represented by the blue, solid lines and is opposite for deuterium and helium. We stress that only by taking into account the distortions in $f_{\nu_e}$ that produce the weak rate contribution to $Y_p$, one can obtain the right behavior of the helium abundance at low $\Trh$. With respect to the analysis in \cite{Barbieri:2025moq} (fig.\ S1 in the Supplemental Material) we fixed a bug in the code producing an overestimation of the decrease of the deuterium yield at low reheating temperatures (cfr. green solid line in the left plot of fig.\ S1).
        This correction affects the bounds on \Trh\ obtained in \cite{Barbieri:2025moq}, as shown in \cref{tab:3nu_cmb_lims}.

        \begin{figure}[t]
            \centering
            \includegraphics[scale=0.41]{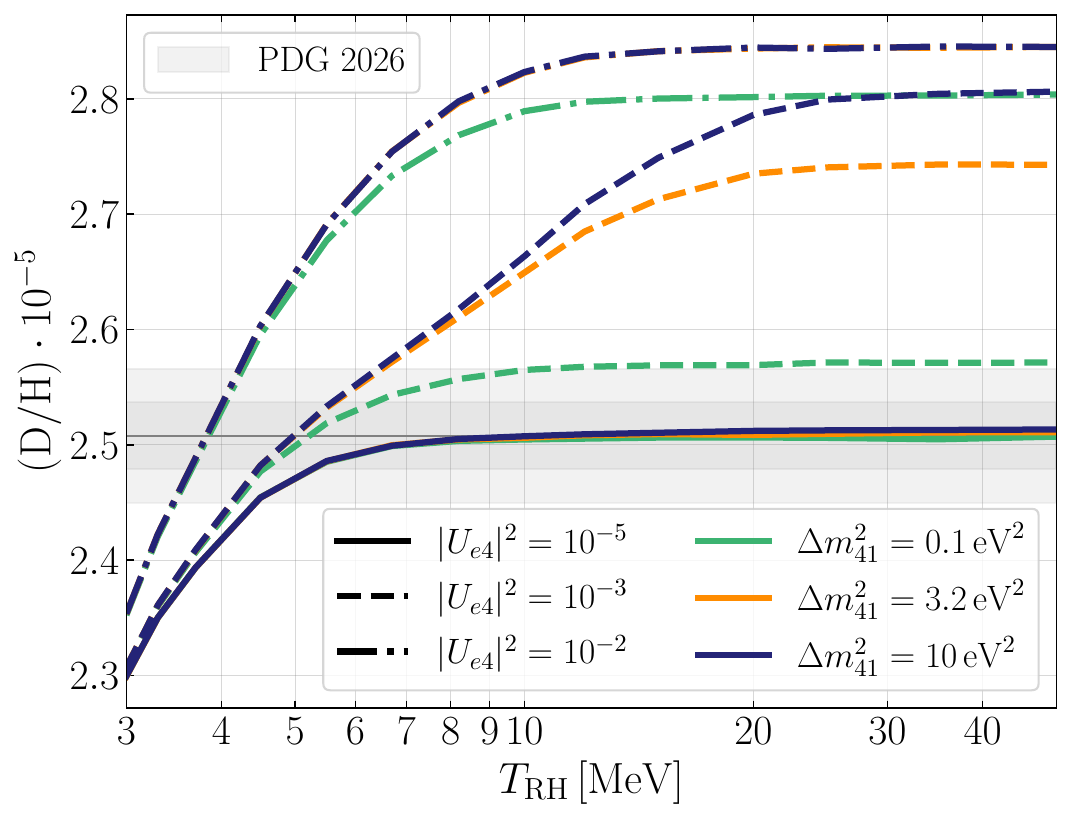}
            \includegraphics[scale=0.41]{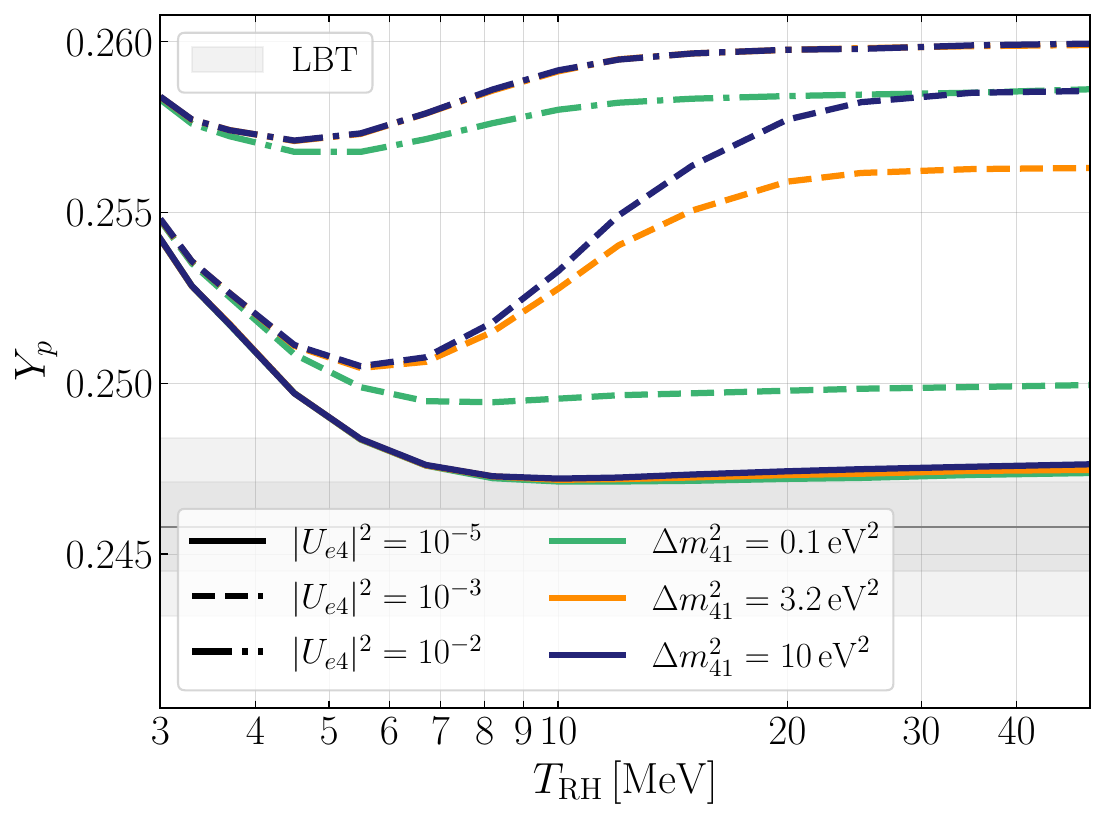}
            \caption{Deuterium (left) and helium-4 (right) abundances as a function of the reheating temperature for the 3+1 scheme and for $\omega_b=0.02242$. The different lines represent the abundances for the angles $10^{-5}$ (solid lines), $10^{-3}$ (dashed lines), $10^{-2}$ (dot-dashed lines) and the masses 0.1 (green lower lines), 3.2 (orange intermediate lines), 10 (blue upper lines) eV$^2$.}
            \label{fig:3p1DHe}
        \end{figure}
        
        In the sterile scenario, this opposite behaviour in the low  range of temperatures, for deuterium (increasing with $\Trh$) and helium (decreasing with $\Trh$) holds true in general, with some different feature in the helium abundance depending on the value of the sterile parameters. We illustrate these features in \cref{fig:3p1DHe}, by plotting this time only the total values (labelled by Full in \cref{fig:3nu}), for three illustrative values of the angle: $10^{-5}$ (solid lines), $10^{-3}$ (dashed lines), $10^{-2}$ (dot-dashed lines), and of the mass: 0.1 (green lower lines), 3.2 (orange intermediate lines), 10 (blue upper lines) eV$^2$. First of all we note again that, independently of the values of the mass, the abundances for the smallest mixing angle are all very similar to the standard ones, since the solid lines are almost overlaid and very close to the black dashed lines. When the angle increases the asymptotic values of both the abundances at high $\Trh$ are larger than the standard ones (dominated by the $\hat{\rho}+\mathcal{N}$ contribution, corresponding to the increase of $\Neff\sim4$). In particular, at intermediate angle we observe larger plateau for larger mass, since oscillations corresponding to higher $\dm{41}$ take place earlier in time and are more efficient in thermalizing neutrinos, so producing a larger $\Neff$. However, these plateau tend to overlap for the highest angle, where the orange and blue lines cannot be distinguished. This happens because, aside from the smallest value of $\dm{41}$, for which oscillations have less time to thermalize the neutrino system, the onset time for the other values is less relevant, given their high efficiency.
        Finally, in the low $\Trh$ range we observe for intermediate and large angles a different behaviour in the $Y_p$ plot from the simple decreasing trend of the $3\nu$ scenario. This is due to the competing effect of the two contributions: $\hat{\rho}+\mathcal{N}$ (dominant at large $\Trh$ and dependent on $\dm{41}$) and $\Gamma_\mathrm{weak}$ (dominant at low $\Trh$ and independent of $\dm{41}$). Their combined effect is to produce a minimum of varying depth in the intermediate $\Trh$ region, more and more evident as the mass increases. This minimum tends to disappear at the highest angle when the $\hat{\rho}+\mathcal{N}$ and $\Gamma_\mathrm{weak}$ contributions becomes almost opposite in all the region of reheating temperatures.

        \begin{figure}[t]
            \centering
            \includegraphics[width=\textwidth]{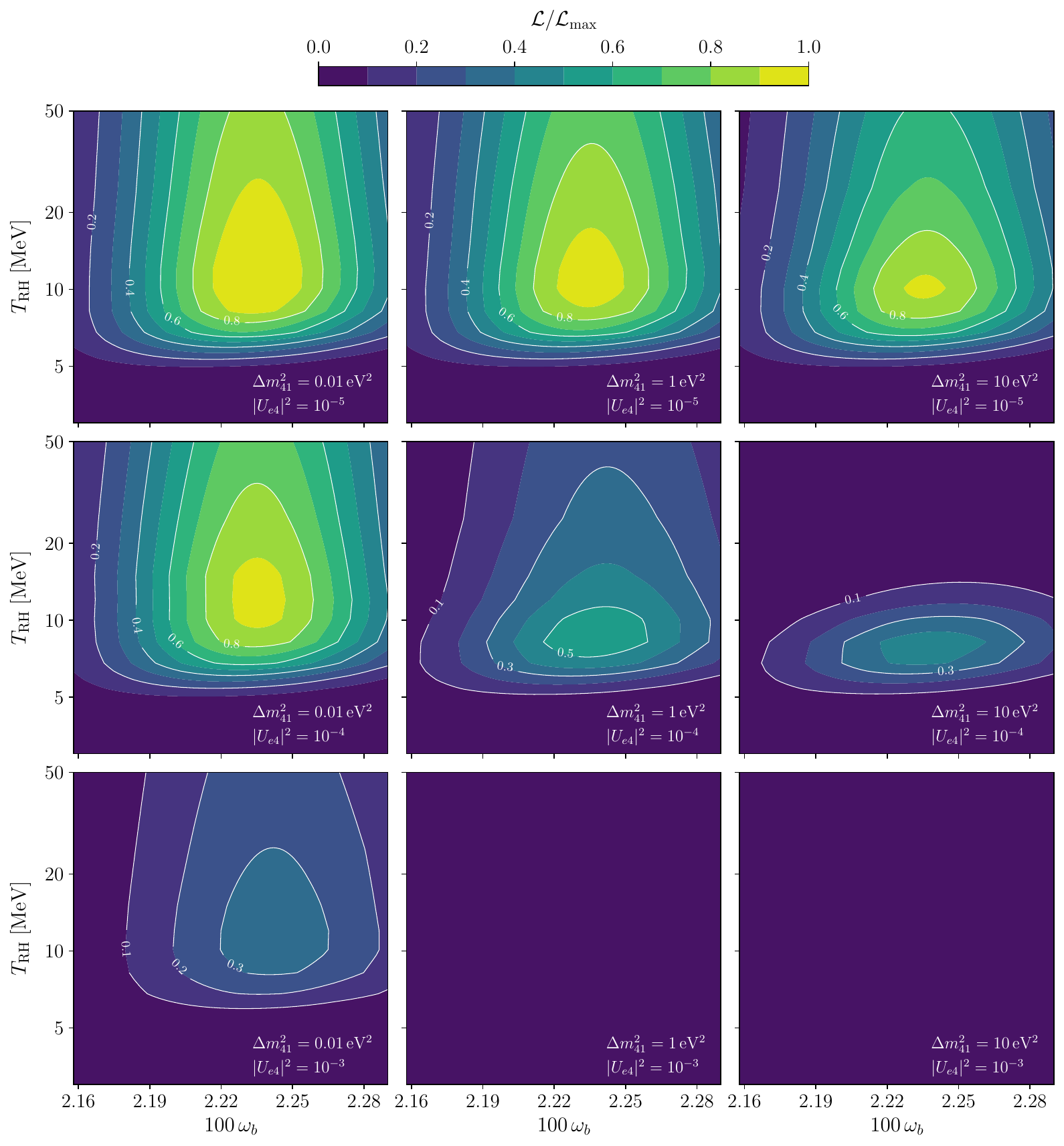}
            \caption{Contour plots for the pure BBN likelihood function (arbitrary units) in the plane $\Trh-\omega_b$ for the case with $\Uai{\tau4}=\Uai{\mu4}=0$. From upper to lower plots $\Uai{e4}=10^{-5}$, $10^{-4}$, and $0.001$, while from left to right plots $\dm{41}=0.01$, $1$ and $10$ eV$^2$. The likelihood is computed with the PDG values of the primordial abundances.}
            \label{fig:liketh14}
        \end{figure}
        
        In the sterile 3+1 scenario we construct the BBN likelihood function with input parameters $(\dm{41}, |U_{i4}|^2, \Trh, \omega_b)$ for $|U_{j4}|^2=0$, and the most recent astrophysical measurements of the primordial abundances. For deuterium, we use the value recommended by the Particle Data Group~\cite{ParticleDataGroup:2026mpi},
        \begin{equation}
            ^2\text{H/H}=(2.508 \pm 0.029)\times 10^{-5}\,,
        \end{equation}
        while for helium-4 we consider two determinations, the one recommended by the Particle Data Group~\cite{ParticleDataGroup:2026mpi} and the more precise one recently obtained by the LBT $Y_p$ Project~\cite{Aver:2026dxv},
        \begin{equation}
            Y_p=0.245 \pm 0.003 \quad \text{(PDG)}\,, \qquad Y_p=0.2458 \pm 0.0013 \quad \text{(LBT)}\,.
        \end{equation}
        We show here the result for the case $\Uai{\tau4}=\Uai{\mu4}=0$, where the sterile state mixes only with electron neutrinos. \Cref{fig:liketh14} shows contour lines of the likelihood function (arbitrary units) in the plane $\Trh-\omega_b$; from upper to lower plots $\Uai{e4}=10^{-5}$, $10^{-4}$, $0.001$, while from left to right plots $\dm{41}=0.01$, $1$, $10$ eV$^2$. For small $\Uai{e4}$ the likelihood tends to almost a constant for large values of $\Trh$, which are all equivalent from the BBN point of view, while it rapidly decreases to 0 for increasing $\Uai{e4}$, since for large angles oscillations are efficient and imply large difference from the standard values of the abundances. While at small mixing angles the values of $\dm{41}$ are almost all equivalent, the plots show a clear preference for low values of $\dm{41}$ at larger mixing angles. As noted before, this happens since oscillations corresponding to higher $\dm{41}$, because they take place from the beginning of BBN, are very efficient at large mixing angles in thermalizing neutrinos, so producing a too large $\Neff$. On the other side, when $\dm{41}$ is small, even for intermediate values of the mixing angle relatively high values of the likelihood are obtained at low values (10-15 MeV) of $\Trh$, since in this case neutrino production following the decay of the scalar field is less efficient. Note, finally, that the addition of a prior on the value of $\omega_b$ from the Planck result has only the effect of cutting the left and right tails of the likelihood.

    \subsection{CMB and BAO} \label{subsec:cmb_pheno}

        From the point of view of the CMB and of the large-scale structure (LSS) of the Universe, the sterile state produced in our scenario is a \textit{non-cold relic}: a species that does not interact after its production, that is ultra-relativistic when it is produced, and that becomes non-relativistic at late times because of its mass, $m_s\simeq\sqrt{\dm{41}}$\footnote{Here and in the following we neglect the mass of the lightest active neutrino, $m_1\ll m_4$.}. Within the prior range adopted in our analysis, $10^{-2}\leq\dm{41}/\mathrm{eV}^2\leq10$, the sterile mass spans $0.1\lesssim m_s/\mathrm{eV}\lesssim3.2$. For these masses, the free-streaming scale of the sterile neutrino is much larger than galactic scales (see \cref{eq:knr}), so that, once non-relativistic, it behaves as hot, rather than warm, dark matter. As we show below, this is precisely the range in which the transition to the non-relativistic regime takes place during the epochs probed by the CMB, which makes the phenomenology of the sterile state rich and, in part, difficult to predict with simple arguments. In all our numerical computations, the sterile neutrino is included in the Boltzmann solver {\tt CLASS}~\cite{Lesgourgues:2011re,Blas:2011rf} as an additional non-cold relic~\cite{Lesgourgues:2011rh}, with mass $m_s$ and with the momentum distribution $\varrho_{ss}(y)$ computed by {\tt FortEPiaNO} for each combination of $(\Trh,\dm{41},\Uai{e4})$, so that no assumption on the shape of its spectrum is made.

        Given a generic $\varrho_{ss}(y)$, as long as $am_s\ll \langle y \rangle_s$, with $\langle y\rangle_s$ being the mean comoving momentum of the sterile neutrinos (see \cref{subsec:nuevol}), the sterile neutrino behaves as radiation, and its contribution to the effective number of relativistic species is
        \begin{equation} \label{eq:Neff_s}
            \Neffs = \frac{8}{7}\left(\frac{11}{4}\right)^{4/3}\frac{\rho_s}{\rho_\gamma} = \frac{8}{7}\left(\frac{11}{4}\right)^{4/3}\frac{15}{\pi^4\,z^4}\int_0^\infty \rmd y\, y^3\varrho_{ss}(y)\,,
        \end{equation}
        consistently with the definition of \Neff\ given in \cref{subsec:nuevol}, $z$ being the comoving photon temperature after $e^\pm$ annihilation. When $am_s \gg \langle y\rangle_s$, instead, $\rho_s \simeq m_s n_s$, with 
        \begin{equation}
            n_s=(\pi^2a^3)^{-1}\int\rmd y\,y^2\varrho_{ss}(y) \,    
        \end{equation}
        and the sterile neutrino contributes to the present matter density with $\omega_s\equiv\Omega_sh^2$. Following the conventions introduced by the Planck collaboration~\cite{Aghanim:2018eyx}, it is convenient to express it through the effective mass $m_{\rm eff}\equiv(94.1\,\mathrm{eV})\,\omega_s$, which, by construction, coincides with $m_s$ for a fully thermalised sterile neutrino sharing the temperature of the standard active neutrinos. For a generic momentum distribution, one finds
        \begin{equation} \label{eq:meff}
            m_{\rm eff} \simeq \frac{\langle y\rangle_{\rm FD}}{\langle y\rangle_s}\,\Neffs\, m_s\,,
        \end{equation}  
        where $\langle y\rangle_{\rm FD}\simeq3.15\,w$ is the average comoving momentum of a Fermi-Dirac distribution with comoving temperature $w=(4/11)^{1/3}z$. In other words, for a given amount of radiation, \Neffs, the amount of matter that the relic provides at late times is proportional to its mass and inversely proportional to its mean momentum. For instance, a Dodelson-Widrow-like spectrum, i.e.\ a Fermi-Dirac distribution rescaled by a constant factor~\cite{Dodelson:1993je}, gives $m_{\rm eff}=\Neffs m_s$~\cite{Acero:2008rh,Aghanim:2018eyx}, while a thermal spectrum with a temperature $T_s\neq T_\nu$ gives $m_{\rm eff}=(\Neffs)^{3/4}m_s$.

        We can now quantify the statement made at the beginning of this section. The transition between the relativistic and non-relativistic regimes takes place when the mean momentum becomes comparable to the mass, i.e.\ at a redshift~\cite{Lesgourgues:2006nd}
        \begin{equation} \label{eq:znr}
            1+z_{\rm nr} \simeq 1.9\times10^3 \left(\frac{m_s}{1\,\mathrm{eV}}\right)\frac{\langle y\rangle_{\rm FD}}{\langle y\rangle_s}\,.
        \end{equation}
        For a Dodelson-Widrow-like spectrum, our prior range corresponds to $2\times 10^{2}\lesssim 1+z_{\rm nr}\lesssim 6\times10^{3}$, to be compared with the redshifts of recombination, $z_{\rm rec}\simeq1090$, and of matter-radiation equality, $z_{\rm eq}\simeq3400$~\cite{Aghanim:2018eyx}. Depending on its mass, the sterile neutrino can therefore be still relativistic at recombination, or already non-relativistic before equality. We discuss these two limits, and the intermediate regime between them, in the following.

        \subsubsection{Light relic limit: extra (or missing) radiation}
            If $z_{\rm nr}\lesssim z_{\rm rec}$, which in our case means $m_s\lesssim0.5\,$eV, the sterile neutrino is indistinguishable from any other free-streaming relativistic species at the time of recombination, and it affects the primary CMB anisotropies only through the total radiation density. Thus, in the light limit, the CMB is blind to the way in which the radiation density is shared between the active and sterile states, and to their flavour content. In the following we briefly summarise the impact of \Neff\ on the CMB. The topic has been extensively studied in the literature; we refer the interested reader to~\cite{Hu:1995en,Bashinsky:2003tk,Hou:2011ec,Follin:2015hya,Baumann:2015rya,Lesgourgues:2018ncw} for further details. A brief summary is provided below.
        
            At fixed matter density, $\omega_m$, increasing \Neff\ delays the matter-radiation equality, $z_{\rm eq}$, defined by 
            \begin{equation} \label{eq:zeq}
                1+z_{\rm eq}=\frac{\omega_m}{\omega_\gamma\left[1+0.2271\,\Neff\right]}\,,
            \end{equation}
            where $\omega_\gamma\simeq2.47\times10^{-5}$. A later equality enhances the early integrated Sachs-Wolfe (ISW) effect, which increases the height of the first acoustic peak, and the radiation driving of the acoustic oscillations, which boosts the amplitude of the first peaks~\cite{Hu:1995en}. This effect can be almost completely compensated by rescaling the cold dark matter density $\omega_c$, so that $z_{\rm eq}$ is kept fixed.
            Once $z_{\rm eq}$ and the angular size of the sound horizon, $\theta_s=r_s/D_A$, are fixed, a change of \Neff\ still modifies the expansion rate at recombination, $H$. The sound horizon scales as $r_s\propto H^{-1}$, while the photon diffusion length,
            \begin{equation} \label{eq:rdamp}
                r_D^2 = \pi^2\int_0^{a_\star}\frac{\rmd a}{a^3\sigma_T n_e H}\,\frac{R^2+\frac{16}{15}(1+R)}{6(1+R)^2}\,,
                \qquad R\equiv\frac{3\rho_b}{4\rho_\gamma}\,,
            \end{equation}
            scales as $r_D\propto H^{-1/2}$. The angular damping scale relative to the acoustic one, $\theta_D/\theta_s\propto H^{1/2}$, thus increases with \Neff: more radiation implies more Silk damping and less power in the tail of the spectrum~\cite{Hou:2011ec}. From \cref{eq:rdamp} it is easy to notice that $r_D$ also depends on the density of free electrons, $n_e \propto x_e(1-Y_p)\,\omega_b$, so that an increase of the primordial helium fraction, $Y_p$, enhances the damping in the same way as an increase of \Neff\ does. The two parameters are therefore partially degenerate in the damping tail~\cite{Hou:2011ec}.
            Moreover, free-streaming species propagate faster than the sound speed of the photon-baryon plasma and drag the gravitational potentials, shifting the acoustic peaks towards larger angular scales and slightly suppressing their amplitude~\cite{Bashinsky:2003tk}. The positions of the peaks are approximately $\ell_n\simeq(n\pi-\delta\phi)/\theta_s$, with $\delta\phi\simeq0.191\,\pi\,\epsilon_\nu$ at first order in the fraction of free-streaming radiation, $\epsilon_\nu\equiv\rho_{\rm fs}/\rho_r$~\cite{Bashinsky:2003tk,Baumann:2015rya}. Contrary to the previous effects, the phase shift cannot be reproduced by a change of the standard cosmological parameters, apart from a partial compensation through $\theta_s$.

        \subsubsection{Heavy relic limit: cold dark matter}
            In the opposite limit, $z_{\rm nr}\gg z_{\rm eq}$ (which would correspond to $m_s\gtrsim10\,$eV, outside our prior range), the sterile neutrino is already non-relativistic when the CMB anisotropies are generated. Its free-streaming length is then too short to affect the scales probed by the CMB and by current LSS observations, and the only effect of the relic is an increase of the physical density of dark matter by $\omega_s=m_{\rm eff}/(94.1\,{\rm eV})$, exactly as cold dark matter would do. In this limit, \Neffs\ does not contribute to the radiation density at recombination, and the sterile neutrino is perfectly degenerate with $\omega_c$, so that cosmology cannot constrain it separately.

            Increasing the cold dark matter density $\omega_c$ (at fixed $\omega_b$) raises $\omega_m$ and moves matter--radiation equality to earlier times (see \cref{eq:zeq}). As we discussed in the previous section, in the CMB temperature and polarization spectra this reduces the early ISW effect and the radiation driving of the acoustic oscillations, so the first acoustic peak is lower. The CMB lensing potential power $C_\ell^{\phi\phi}$ increases, since the lensing kernel scales with $\omega_m$ and structure grows more strongly. This gives more smoothing of the acoustic peaks and more power transferred to the damping tail. 

        \subsubsection{The intermediate regime: hot dark matter}
            For masses between $\simeq0.5\,$eV and a few eV, which cover a large part of our prior range, the sterile neutrino becomes non-relativistic between matter-radiation equality and recombination, or shortly after recombination. In this regime, which is the most difficult to model, the relic is neither radiation nor matter while the acoustic oscillations are imprinted, and its equation of state, $w_s(z)$, evolves while the CMB photons decouple. As a consequence, the amount of radiation actually present at recombination is smaller than what \Neffs\ would suggest, while part of the energy density of the relic already behaves as matter: the sterile neutrino contributes partly to the numerator and partly to the denominator of \cref{eq:zeq}, and it modifies the rate at which the gravitational potentials decay after recombination, and hence the early ISW effect.

            After its non-relativistic transition, the sterile neutrino keeps free-streaming with a velocity $\sim\langle p\rangle/m_s$, which erases its own perturbations on scales smaller than its free-streaming length. The growth of matter perturbations is then suppressed for wavenumbers larger than~\cite{Lesgourgues:2006nd}
            \begin{equation} \label{eq:knr}
                k_{\rm nr}\simeq0.018\,\Omega_m^{1/2}\left(\frac{m_s}{1\,\rm eV}\right)^{1/2}h\,{\rm Mpc}^{-1}\,,
            \end{equation}
            where the numerical coefficient refers to a Fermi-Dirac-like spectrum. For a small fraction, the relative suppression of the matter power spectrum at $k\gg k_{\rm nr}$ is approximately $\Delta P/P\simeq-8 \omega_s/\omega_m$~\cite{Hu:1997mj}.
            
            At late times, the relic contributes to the total matter density and to the expansion history, altering the angular diameter distance to the last scattering surface (an effect that, at fixed $\theta_s$, is compensated by a change of $H_0$) and the BAO distance ratios, and it reduces the lensing potential, which makes the acoustic peaks of the lensed spectra sharper and decreases the power spectrum of the reconstructed lensing potential~\cite{Lewis:2006fu}.

            \begin{figure}[p]
                \centering
                \includegraphics[width=\textwidth]{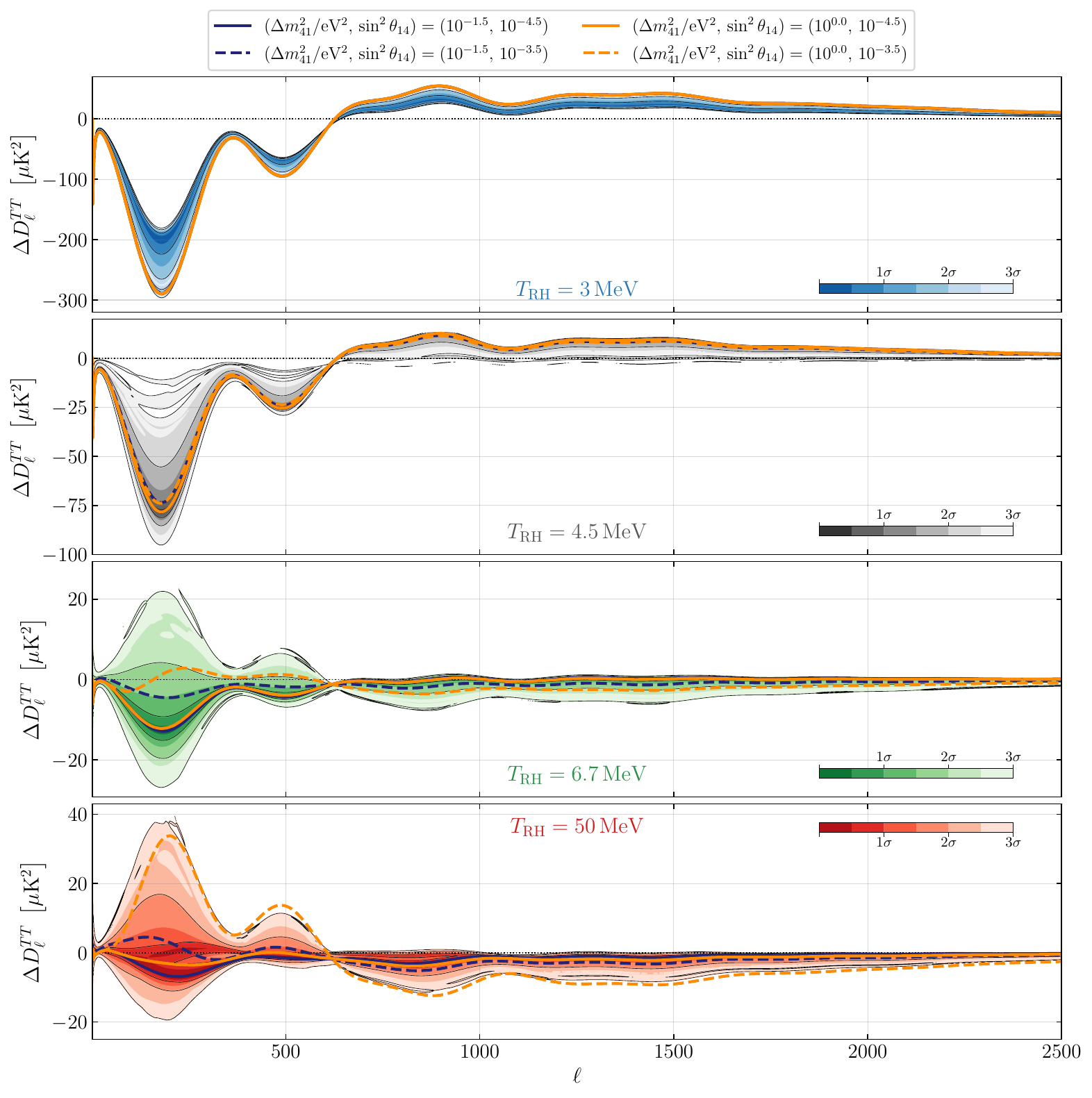}
                \caption{Residuals of the CMB temperature power spectrum, $\Delta D_\ell^{TT}\equiv D_\ell^{TT}-D_\ell^{TT,\Lambda{\rm CDM}}$, with respect to the best-fit $\Lambda$CDM model to SPA-B data (three thermalised neutrinos, $\Neff=3.044$, no sterile neutrino), for four values of the reheating temperature: from top to bottom, $\Trh=3$, $4.5$, $6.7$ and $50\,$MeV. Lines show the spectra obtained by fixing the $\Lambda$CDM parameters to the reference best fit and varying only \Trh\ and the sterile parameters, $(\dm{41}/{\rm eV}^2,\sin^2\theta_{14})=(10^{-1.5},10^{-4.5})$ (blue solid), $(10^{-1.5},10^{-3.5})$ (blue dashed), $(1,10^{-4.5})$ (orange solid) and $(1,10^{-3.5})$ (orange dashed). Shaded bands show the residuals obtained by varying the sterile neutrino parameters according to their marginalized posterior from the SPA-B analysis, while  keeping the six $\Lambda$CDM parameters fixed at their best-fit values for each reheating temperature. Darker to lighter shades enclose increasing fractions of the samples, up to $3\sigma$, as indicated by the colour bars. The bands should not be interpreted as posterior credible regions for the spectra. Note the different vertical scales of the panels.}
                \label{fig:TT_sterile_panels}
            \end{figure}

        \subsubsection{The role of the reheating temperature.}
            In the standard scenario, i.e.\ for $\Trh\to\infty$, the sterile abundance only depends on the mixing parameters (see \cref{fig:Neff_3p1_coll}): \Neffs\ grows with both \Uai{e4} and \dm{41} before saturating at full thermalisation, where the spectrum is close to a rescaled Fermi-Dirac distribution. 
        
            A low reheating temperature reduces the active contribution: for $\Trh\lesssim8\,$MeV, the active neutrinos do not reach equilibrium and $\Neffa<3.044$ (upper panel of \cref{fig:Neff_3p1lr_sep}), leading to a radiation deficit. In an analogous way, it suppresses the sterile abundance and makes it almost independent of the mass (lower panel of \cref{fig:Neff_3p1lr_sep}). 
            When the mixing is large enough to bring the sterile neutrino close to equilibrium with the active ones, its spectrum rather follows the (distorted) active distributions (see \cref{fig:PSDs_3+1}). Finally, as discussed in \cref{subsec:bbn}, at low \Trh\ the depletion of the $\nu_e$ distribution reduces the weak rates and increases $Y_p$ (\cref{fig:3nu,fig:3p1DHe}). In our CMB analysis, $Y_p$ is computed consistently from our {\tt PArthENoPE} grid as a function of $(\Trh,\dm{41},\Uai{e4},\omega_b)$. The resulting shifts are comparable to the current CMB sensitivity to the helium fraction, and, through \cref{eq:rdamp}, they enhance the Silk damping, partially compensating the reduced damping caused by the radiation deficit.

            Combining these effects, three regimes can be identified. For $\Trh\gtrsim15$--$20\,$MeV, the active sector is standard and the sterile production is not suppressed for any mass in our range: the sterile neutrino behaves as in the standard 3+1 scenario, providing both an excess of radiation, $\Neff>3.044$, and a hot dark matter component with $m_{\rm eff}\simeq\Neffs m_s$. For $5\lesssim\Trh/{\rm MeV}\lesssim8$, a moderate radiation deficit in the active sector, $\Neffa\simeq2.9$--$3.0$, coexists with a suppressed and mass-independent sterile production. Here the two effects can compensate each other, and a sterile population with $\Neffs\simeq0.05$--$0.15$ can bring the total \Neff\ back to the standard value (see the benchmark case of \cref{fig:Neff_3+1}). Since in the light limit the CMB is only sensitive to the total \Neff, such a configuration would be indistinguishable from the standard one, unless the sterile neutrino is heavy enough to fall in the intermediate regime discussed above, or observables sensitive to the flavour content of the neutrino sector, such as BBN, are included. Finally, for $\Trh\lesssim4\,$MeV the radiation deficit is large, $\Neffa\lesssim2.6$, and it can be filled only with large mixings; below $\Trh\simeq3.6\,$MeV, not even the largest mixing allowed by our priors, $\sin^2\theta_{14}=0.1$, can bring \Neff\ back to $3.044$ (\cref{fig:Neff_3p1lr}).

            \Cref{fig:TT_sterile_panels} illustrates these regimes in the CMB temperature power spectrum. Each panel corresponds to a value of \Trh, and shows the residuals of the CMB temperature power spectrum with respect to the best-fit $\Lambda$CDM model with three thermalised neutrinos. The lines are obtained by fixing all the $\Lambda$CDM parameters to their reference values and varying only the sterile parameters (at a given value of \Trh). The shaded bands show the residuals obtained by varying the sterile neutrino parameters according to their marginalized posterior from the SPA-B analysis (see next section), while  keeping the six $\Lambda$CDM parameters fixed at their best-fit values for each reheating temperature. This allows to isolate the effect of the neutrino sector, illustrating how much the presence of a sterile degree of freedom alone can compensate for the low reheating temperature and bring the spectra closer to the $\Lambda$CDM best-fit. These bands should not be interpreted as posterior credible regions for the spectra.

            At $\Trh=3\,$MeV (top panel), the four lines are indistinguishable: for $\sin^2\theta_{14}\leq10^{-3.5}$ the sterile neutrino is not produced, and the residuals are entirely due to the radiation deficit of the active sector ($\Neff\simeq2.2$). At fixed $\omega_c$, matter-radiation equality occurs earlier, so that the early ISW effect and the radiation driving are reduced, lowering the first acoustic peaks, while the reduced Silk damping enhances the power at $\ell\gtrsim650$. The same pattern, with a smaller amplitude, is visible at $\Trh=4.5\,$MeV, where $\Neffa\simeq2.8$ and the sterile parameters start playing a (minor) role. At $\Trh=6.7\,$MeV, the deficit in the active sector is small and comparable to the sterile contribution, and the residuals are reduced: a mixing $\sin^2\theta_{14}\simeq10^{-3.5}$ is enough to compensate the deficit (dashed lines), and the specific imprint of a $1\,$eV relic (orange dashed line) becomes visible in the temperature spectrum. Finally, at $\Trh=50\,$MeV (bottom panel) the active sector is standard, and the sign of the residuals is reversed for the larger mixing: for $(\dm{41},\sin^2\theta_{14})=(1\,{\rm eV}^2,10^{-3.5})$ the sterile neutrino is efficiently produced, $\Neffs\simeq0.3$, and the excess radiation enhances the first peaks and the damping of the tail. For the same mixing and $\dm{41}=10^{-1.5}\,$eV$^2$, both the abundance (because of the Dodelson-Widrow scaling) and the mass ($m_s\simeq0.18\,$eV) are smaller, and the residuals are much weaker. The same models also modify the matter power spectrum (not shown): the earlier (later) matter-radiation equality shifts its turnover to larger (smaller) wavenumbers, and the free-streaming of a $1\,$eV relic suppresses the power on small scales, see \cref{eq:knr}. In our analysis, these effects are only probed through CMB lensing. 
            
            The bands show to what extent the sterile neutrino alone can compensate the effect of a low reheating temperature. At the lowest \Trh, no value of the sterile parameters allowed by the data brings the spectrum back to the $\Lambda$CDM one, consistently with \cref{fig:Neff_3p1lr}: in the full analysis, the deficit is also absorbed by shifts of the other cosmological parameters, as discussed in \cref{subsubsec:cmb_4nu}.

%
%
\section{Results and discussion} \label{sec:results}
    
    \subsection{Methodology and datasets} \label{subsec:methods}

        In this section we describe the datasets, the theoretical modelling and the statistical procedure that we use to test very low reheating scenarios against the most recent cosmological observations. The same framework is applied to the three-neutrino case, whose updated constraints are presented in \cref{subsec:3nu_update}, and to the 3+1 scheme, discussed in \cref{subsubsec:cmb_4nu}. In \cref{subsubsec:forecasts} we also describe the setup adopted for our forecasts for next-generation CMB experiments. Our analyses of current data are based on the following datasets:
        \begin{itemize}
            \item {\it Planck}+ACT+SPT (\textsf{SPA}): at large angular scales ($2\le\ell\le29$), we use the {\it Planck} temperature data through the \texttt{Commander} likelihood~\cite{Planck:2018vyg,Planck:2019nip} and the $E$-mode polarisation data through the \texttt{SRoll2} likelihood~\cite{Pagano:2019tci,Delouis:2019bub}. At higher multipoles, we employ \texttt{Plik\_lite}, a compressed version of the high-$\ell$ {\it Planck} temperature and polarisation likelihood in which foregrounds have been analytically marginalised~\cite{Planck:2018vyg}. These data are combined with those of ACT DR6, through the \texttt{ACT-lite} likelihood\footnote{\url{https://github.com/ACTCollaboration/DR6-ACT-lite}}~\cite{AtacamaCosmologyTelescope:2025blo}, and of SPT-3G D1, through the \texttt{SPT-lite} likelihood\footnote{\url{https://github.com/SouthPoleTelescope/spt_candl_data}}~\cite{SPT-3G:2025bzu,Balkenhol:2024sbv}. Following ref.~\cite{AtacamaCosmologyTelescope:2025blo}, the high-$\ell$ {\it Planck} data are restricted to $\ell\le1000$ in temperature and $\ell\le600$ in polarisation, to reduce overlap with ACT DR6. We neglect correlations between the {\it Planck} and ACT datasets in the range where they overlap \cite{AtacamaCosmologyTelescope:2025blo}. We assume no correlations between SPT and the other datasets, given the small overlap in their
            observed regions~\cite{SPT-3G:2025bzu}. We also include information from CMB lensing reconstruction, through the joint {\it Planck} and ACT DR6 lensing likelihood\footnote{\url{https://github.com/ACTCollaboration/act_dr6_lenslike}}~\cite{ACT:2023kun,ACT:2023dou,ACT:2023ubw,Carron:2022eyg} and the SPT-3G D1 lensing likelihood based on the MUSE estimator\footnote{\url{https://github.com/qujia7/spt_act_likelihood}}~\cite{SPT-3G:2024atg}.
            \item DESI DR2 BAO (\textsf{-B}): the BAO measurements from the second data release of the Dark Energy Spectroscopic Instrument~\cite{DESI:2025zpo,DESI:2025zgx}, obtained from the clustering of bright galaxies, luminous red galaxies, emission line galaxies and quasars, and from the Lyman-$\alpha$ forest. They consist of the transverse comoving distance and of the Hubble distance relative to the sound horizon at the baryon drag epoch, $D_M/r_d$ and $D_H/r_d$, or of their isotropic combination, $D_V/r_d$, in the redshift range $0.1<z<4.2$.
            \item BBN (\textsf{-D-He}): the primordial deuterium abundance, D/H, inferred from absorption lines in high-redshift, metal-poor quasar absorption systems, and the primordial helium mass fraction, $Y_p$, determined from He and H recombination lines in metal-poor extragalactic HII regions.
            We adopt the values discussed in \cref{subsec:bbn}, and consider two combinations, which differ in the helium abundance: the one recommended by the Particle Data Group~\cite{ParticleDataGroup:2026mpi}, labelled (PDG), which gives the most conservative constraints, and the more precise determination of the LBT $Y_p$ Project~\cite{Aver:2026dxv}, labelled (LBT), which gives the most constraining ones. In both cases, the measurements are compared with the predictions of our {\tt PArthENoPE} grid through a Gaussian likelihood. Unless otherwise stated the discussion refer to the (PDG) combination, and we comment on the (LBT) one when it leads to significantly different results. Since there is no reason to disfavour the LBT measurement, however, the final bounds that we quote are obtained with the (LBT) combination.
        \end{itemize}
        Dataset combinations are labelled by appending the corresponding suffixes to \textsf{SPA}, e.g.\ \textsf{SPA-B} or \textsf{SPA-D-He-B}.

        Throughout our analysis, we assume a spatially flat Universe with adiabatic initial conditions and a power-law spectrum of primordial scalar perturbations. The standard cosmological model is described by the six parameters $\{\omega_b,\,\omega_c,\,100\,\theta_s,\,\ln(10^{10}A_s),\,n_s,\,\tau_{\rm reio}\}$, where $\omega_b\equiv\Omega_bh^2$ and $\omega_c\equiv\Omega_ch^2$ are the physical densities of baryons and cold dark matter, $\theta_s$ is the angular size of the sound horizon at recombination, $A_s$ and $n_s$ are the amplitude and the spectral index of the primordial power spectrum at the pivot scale $k_*=0.05\,{\rm Mpc}^{-1}$, and $\tau_{\rm reio}$ is the optical depth to reionisation. All of them are sampled with flat, uninformative priors. Contrary to the standard case, the radiation content is not fixed to $\Neff=3.044$, but it is determined by \Trh\ and, in the 3+1 scheme, by the active-sterile mixing parameters. For each point in parameter space, the momentum distributions of the active neutrinos and, when present, of the sterile neutrino are obtained from precomputed grids of {\tt FortEPiaNO} runs (see \cref{sec:lowreh}), and are passed to the Boltzmann solver {\tt CLASS}~\cite{Lesgourgues:2011re,Blas:2011rf} following ref.~\cite{Barbieri:2025moq}. The sterile neutrino is described as an additional non-cold relic with mass $m_s\simeq\sqrt{\dm{41}}$, as discussed in \cref{subsec:cmb_pheno}, while active neutrinos are assumed to be massive with degenerate masses, with the sum of their masses set to the minimum allowed in the normal ordering, $\sum m_\nu=0.06\,{\rm eV}$~\cite{deSalas:2020pgw}. Finally, the helium fraction that enters the computation of the recombination history is obtained from our {\tt PArthENoPE} grid as a function of $\omega_b$ and of the parameters of the neutrino sector, so that it consistently accounts for both the modified expansion rate and the distortions of the $\nu_e$ spectrum (see \cref{subsec:bbn}). The same grid provides the theoretical predictions for the \textsf{-D-He} likelihood.

        In addition to the six $\Lambda$CDM parameters, the three-neutrino scenario has a single free parameter, \Trh. As in ref.~\cite{Barbieri:2025moq}, we sample it through a flat prior on the corresponding value of $\Neff\in[2.139,3.044]$, i.e.\ $\Trh\geq3$~MeV, which makes the posterior independent of an arbitrary upper cut on \Trh, where the likelihood becomes flat. In the 3+1 scheme, instead, we perform separate analyses at fixed values of \Trh, in each of which the mass splitting \dm{41} and the mixing angle $\theta_{14}$ are varied with flat priors on their logarithms (see \cref{subsubsec:cmb_4nu} for details).

        The posterior distributions are sampled with the Markov chain Monte Carlo sampler implemented in the publicly available code \texttt{cobaya}~\cite{2019ascl.soft10019T,Torrado:2020dgo},\footnote{\url{https://github.com/CobayaSampler/cobaya}} and the chains are considered converged when the Gelman-Rubin statistic satisfies $R-1<0.01$~\cite{Gelman:1992zz}. The chains are analysed with the \texttt{GetDist} package~\cite{Lewis:2019xzd}. Unless otherwise stated, we report 95\% credible intervals derived from the one-dimensional marginalised posteriors.

        \subsubsection{Forecasts} \label{subsubsec:forecasts}  
        
            To assess the sensitivity of next-generation experiments, we also perform forecasts based on mock datasets, including anisotropies of the CMB temperature ($T$), $E$-mode polarisation and lensing deflection field ($B$-mode polarisation is not relevant for the present analysis), and BAO measurements. For CMB temperature and polarisation, we use a Wishart likelihood in harmonic space:
            \begin{equation}
                -2\ln\mathcal{L}=
                \sum_{\ell=2}^{\ell_\mathrm{max}} (2\ell+1) f_\mathrm{sky}
                \left[\mathrm{Tr}\left(\hat{\bm C}_\ell \bm{C}_\ell^{-1}\right) + \ln\left|\bm{C}_\ell\right|\right] + \mathrm{const}\,,
            \end{equation}
            where ${\bm C}_\ell$ is the matrix of theoretical $C_\ell$'s
            \begin{equation}
            {\bm C}_\ell \equiv \left(
                \begin{array}{cc}
                C_\ell^{TT} & C_\ell^{TE} \\
                C_\ell^{TE} & C_\ell^{EE}
                \end{array}
            \right)\, ,
            \end{equation}
            and $\hat{\bm C}_\ell$ is the corresponding matrix of observed spectra. Note that the spectra are the sum of a signal and a noise contribution, $C^{XY}_\ell = S^{XY}_\ell + N^{XY}_\ell$ with $X, Y \in \{T,\, E\}$. The noise contribution vanishes however in the cross-spectrum $C_\ell^{TE}$ because the noise in temperature and polarisation is uncorrelated. The factor $f_\mathrm{sky}$ is the fraction of observed sky, and approximately accounts for the effects of masking.

            For the likelihood of the lensing deflection field $d$ \cite{Lewis:2006fu,Hirata:2003ka} we use the one-dimensional version of the above expression, in terms of the corresponding signal+noise spectra $C_\ell^{dd}$ and $\hat{C}_\ell^{dd}$.
            We neglect the cross-spectra between the deflection field and
            temperature or $E$-mode polarisation, as well as the covariance
            between the reconstructed lensing spectrum and the temperature
            and polarisation spectra. The total log likelihood is therefore
            the sum of the joint $\{TT,TE,EE\}$ log likelihood and the
            deflection-field log likelihood.

            The mock observed CMB spectra are taken to be equal to the theoretical spectra of a fiducial model, plus the corresponding noise spectra: $\hat C_\ell^{XY} = S_{\ell}^{XY,\mathrm{fid}} + N_\ell^{XY}$ (with $XY \in \{TT,TE,EE,dd\}$. For the signal spectra, we choose the best-fit $\Lambda$CDM model to SPA data, with three fully thermalised neutrinos ($\Neff=3.044$) and no sterile neutrino.

            We consider the combination of the LiteBIRD satellite and of the large-aperture telescope (LAT) of the Simons Observatory (SO). For LiteBIRD, 
            the noise in temperature and polarisation is modelled as spatially uniform white noise modulated by a Gaussian beam
            \begin{equation} \label{eq:noise}
                N_\ell^{XX} = \theta^2_\text{fwhm} \sigma_X^2 \exp \left[ \ell \left( \ell + 1 \right) \frac{\theta^2_\text{fwhm}}{8 \ln 2} \right] \; ,
            \end{equation}
            where $\theta_\text{fwhm}$ is the full width at half maximum of the beam, and $\sigma_X$ is the root-mean-square noise level in temperature ($\sigma_T$) or polarisation ($\sigma_P$). We use the sensitivities and beam sizes of the individual frequency channels reported in ref.~\cite{LiteBIRD:2022cnt}. Since the low- ($40$--$68\,$GHz) and high-frequency ($235$--$402\,$GHz) channels are mainly devoted to foreground monitoring, we only include the seven channels in the $78$--$195\,$GHz range, and we do not include any lensing reconstruction from LiteBIRD.
            Note that the LiteBIRD forecasts are based on the pre-reformation configuration described in ref.~\cite{LiteBIRD:2022cnt} and simplified assumptions, and do not represent the official sensitivity of the current LiteBIRD mission. A description of the new concept, after mission reformation, can be found in ref.~\cite{LiteBIRD_reformation}. The technical details of the new configuration have however yet to be frozen. We therefore retain the earlier configuration as a well-defined reference for our forecasts. For SO, we use the publicly available noise curves for temperature, polarisation and lensing released by the collaboration for the LAT at goal sensitivity~\cite{SimonsObservatory:2018koc}.\footnote{\url{https://github.com/simonsobs/so_noise_models}} The lensing noise is derived from the LAT temperature and polarisation sensitivities (the small-aperture telescopes have too low a resolution to contribute significantly), assuming a reconstruction through the minimum-variance quadratic estimator~\cite{Hu:2007bt,SimonsObservatory:2018koc}, which is close to optimal at these noise levels.

            The two experiments are combined as follows. On large angular scales ($2\le\ell\le600$), temperature and $E$-mode polarisation are taken from LiteBIRD, with a sky fraction $f_{\rm sky}=0.7$. On intermediate and small scales ($601\le\ell\le3000$), we use the SO noise curves over the sky region observed by both experiments ($f_{\rm sky}=0.4$), while the remaining LiteBIRD-only region ($f_{\rm sky}=0.3$) is retained up to $\ell=1000$. The lensing reconstruction is entirely provided by SO, over $30\le\ell\le3000$ with $f_{\rm sky}=0.4$. We refer to this configuration as LSO.

            We also combine our CMB mock dataset with a mock BAO likelihood that reproduces the expected sensitivity of DESI and Euclid (LSO-B). This likelihood is based on the \texttt{fake\_desi\_euclid\_bao} likelihood of \texttt{MontePython}~\cite{Audren:2012wb,Brinckmann:2018cvx},\footnote{\url{https://github.com/brinckmann/montepython_public/tree/3.6/montepython/likelihoods/fake_desi_euclid_bao}} which we have ported to \texttt{cobaya}. The mock data consist of measurements of $H(z)\,r_d$ and $D_A(z)/r_d$, where $D_A$ is the angular diameter distance, at 20 redshifts equally spaced by $\Delta z=0.1$ between $z=0.15$ and $z=2.05$, with central values given by the fiducial model. At each redshift, the expected uncertainties are those of DESI or Euclid, whichever is smaller, so that DESI dominates at low and Euclid at high redshift, and they are very close to the forecasts of ref.~\cite{Font-Ribera:2013rwa}. The two observables are assumed to be correlated, with a correlation coefficient of $0.4$, while different redshifts are treated as independent. The generation of the fiducial spectra and the mock CMB likelihood are implemented in \texttt{cobaya} following ref.~\cite{Rashkovetskyi:2021rwg},\footnote{\url{https://github.com/misharash/cobaya_mock_cmb}} and the forecasts are then obtained with the same sampling and analysis procedure used for current data.

    \subsection{The three neutrino case: an update} \label{subsec:3nu_update}

        We first update the constraints on very low reheating scenarios with three active neutrinos derived in ref.~\cite{Barbieri:2025moq}. The neutrino spectra are the same as in that work (see \cref{subsec:3nu}), whereas the cosmological data are those described in \cref{subsec:methods}: with respect to ref.~\cite{Barbieri:2025moq}, the {\it Planck} 2018 likelihoods are replaced by the SPA combination, DESI DR1 BAO data by the DR2 ones, and the measurements of the primordial abundances are updated, also including the more precise determination of the helium abundance from the LBT $Y_p$ Project~\cite{Aver:2026dxv}.
        Moreover, the BBN predictions are computed as described in \cref{subsec:bbn}, after fixing a bug in the implementation with the {\tt PArthENoPE} code. 
        The results are summarised in \cref{tab:3nu_cmb_lims}, and the posteriors are shown in the left panel of \cref{fig:sterile_corr}.

        With SPA data alone, the posterior of \Neff\ peaks below the standard value, and we obtain the two-sided interval $\Neff=2.75^{+0.28}_{-0.25}$, whose upper edge lies just below $\Neff=3.044$. A mild preference for a reduced radiation density has also been found in $\Lambda$CDM+\Neff\ fits to the latest CMB data~\cite{AtacamaCosmologyTelescope:2025nti,SPT-3G:2025bzu}, e.g.\ $\Neff=2.82\pm0.12$ (68\%) for the combination of {\it Planck}, ACT and SPT data considered in ref.~\cite{SPT-3G:2025bzu}, and it is naturally accommodated by low reheating scenarios, which predict $\Neff\leq3.044$ by construction. This preference, however, has a low statistical significance, of about $2\sigma$, and is not robust: as shown below, the standard value is recovered within the 95\% credible interval as soon as BAO or BBN data are included, in agreement with $\Lambda$CDM+\Neff\ fits combining CMB, BAO and primordial abundances~\cite{Goldstein:2026iuu}. Moreover, it is not specific to low reheating scenarios, since it reflects the general preference of current CMB data for $\Neff<3.044$, which could be accommodated by any mechanism that reduces the radiation density (see ref.~\cite{EscuderoAbenza:2026dqx} for a recent review). For this reason, also for SPA data we only quote a lower bound on the reheating temperature.

        The inclusion of DESI DR2 BAO data shifts the posteriors towards the standard scenario (orange contours in the left panel of \cref{fig:sterile_corr}), and the 95\% interval on \Neff\ becomes a lower bound, $\Neff>2.74$, corresponding to $\Trh>4.27$~MeV. The same trend is observed in $\Lambda$CDM+\Neff\ fits, where adding DESI data to the CMB shifts \Neff\ towards larger values~\cite{SPT-3G:2025bzu}, and it can be traced back to the mild discrepancy between the values of $\Omega_m$ and $h\,r_d$ preferred by CMB and by DESI data within $\Lambda$CDM~\cite{DESI:2025zgx,SPT-3G:2025bzu}, which is partially alleviated for larger values of \Neff\ and worsened by a radiation deficit~\cite{SPT-3G:2025bzu}. This bound is stronger than the one obtained in ref.~\cite{Barbieri:2025moq} from the analogous combination of {\it Planck} and DESI DR1 data, $\Trh>3.79$~MeV ($\Neff>2.58$), reflecting the higher sensitivity of current CMB and BAO data.

        The measured primordial abundances of deuterium and helium further strengthen the constraints. BBN is sensitive not only to the reduced expansion rate, but also to the distortions of the $\nu_e$ spectrum, which increase $Y_p$ at low \Trh\ (\cref{fig:3nu}). For the values of \Trh\ allowed by CMB data, most of the constraining power comes from helium, since the corresponding shift of the predicted D/H is comparable to its theoretical uncertainty.
        With SPA-D-He data, the interval on \Neff\ becomes one-sided, $\Neff>2.62$ and $\Trh>3.89$~MeV with the (PDG) combination, and $\Neff>2.82$ and $\Trh>4.60$~MeV with the (LBT) one. Our most constraining combination, SPA-D-He-B (LBT), gives
        \begin{equation} \label{eq:trh_3nu}
            \Trh>5.13~\mathrm{MeV}\,, \qquad \Neff>2.90 \qquad (95\%,~\text{SPA-D-He-B}~\text{(LBT)})\,.
        \end{equation}
        With respect to the corresponding combinations without BBN, SPA and SPA-B, the inclusion of the primordial abundances raises the lower bound on \Trh\ by about $0.3$~MeV with the (PDG) combination and by about $1$~MeV with the (LBT) one, showing that the constraining power of BBN is mainly driven by the precision of the helium measurement. The result of \cref{eq:trh_3nu} supersedes the bound derived in ref.~\cite{Barbieri:2025moq} from the combination of BBN, {\it Planck} and DESI DR1 data, $\Trh>5.96$~MeV. A direct comparison between the two results, however, is not straightforward, since the two analyses differ in several respects: the CMB and BAO datasets, the measured abundances and the BBN predictions.
        To disentangle the two effects, in \cref{tab:3nu_cmb_lims} we also report the results of the Planck-D-He-B analyses of ref.~\cite{Barbieri:2025moq}, with either BOSS/eBOSS or DESI DR1 BAO data, repeated with the corrected BBN predictions. In principle, the analyses without measured abundances could also be affected, since the helium fraction used in the CMB computation is obtained from the same {\tt PArthENoPE} grid. However, the bug mainly affected the predicted deuterium abundance, which has no impact on the CMB, and we therefore repeated only the analyses that explicitly include the measured primordial abundances.

        The left panel of \cref{fig:sterile_corr} also shows how the radiation deficit is compensated by the other cosmological parameters, along the degeneracy directions discussed in \cref{subsec:cmb_pheno}. \Neff\ is positively correlated with $\omega_c$, which decreases together with \Neff\ to keep the redshift of matter-radiation equality approximately fixed, and with $n_s$ and $\omega_b$, whose smaller values partially compensate the reduced damping of the high-$\ell$ tail, a role also played by the larger $Y_p$ predicted at low \Trh~\cite{Barbieri:2025moq}. \Neff\ is instead anti-correlated with $\theta_s$, which increases to compensate the smaller phase shift induced by a reduced amount of free-streaming radiation, while $\tau_{\rm reio}$ is unaffected. As a consequence, the posteriors of these parameters are shifted and broadened with respect to the $\Lambda$CDM case (dotted lines), especially for SPA data alone, whereas the shifts are largely reduced when BAO and BBN data restrict the allowed range of \Trh. Finally, we note that the peaks of the marginalised \Trh\ posteriors at $\Trh\simeq4$--$6$~MeV should not be interpreted as a detection. Except for the SPA-only case, they arise from the combination of a likelihood that becomes flat at large \Trh\ with the prior on \Trh\ induced by the flat prior on \Neff, which decreases for increasing \Trh~\cite{Barbieri:2025moq}.

        \begin{table}[t]
            \small
            \centering
            \renewcommand{\arraystretch}{1.4}
            \begin{tabular}{ccc}
                \hline\hline
                & $N_\mathrm{eff}$ & $T_\mathrm{RH} \; [\text{MeV}]$ \\
                \hline
                \rowcolor{gray!15}
                \textbf{Planck-D-He-B} (BOSS/eBOSS) & $> 2.95$ & $> 5.57$ \\
                \rowcolor{gray!15}
                \textbf{Planck-D-He-B} (DESI)  & $> 2.98$ & $> 5.96$ \\
                \textbf{Planck-D-He-B} (BOSS/eBOSS)            & $> 2.69$ & $> 4.10$ \\
                \textbf{Planck-D-He-B} (DESI)            & $> 2.76$ & $> 4.34$ \\
                \hline\hline
            \end{tabular} 
                
            \vspace{0.5cm}
                
            \begin{tabular}{ccc}
                \hline\hline
                & $N_\mathrm{eff}$ & $T_\mathrm{RH} \; [\text{MeV}]$ \\
                \hline
                \textbf{SPA}            & $2.75^{+0.28}_{-0.25}$ & $> 3.63$\tablefootnote{For SPA data alone, the posterior of \Neff\ is two-tailed, and the standard value lies just outside the 95\% credible interval. As discussed in the text, this mild ($\sim2\sigma$) preference for a reduced radiation density is not robust and is not specific to low reheating scenarios. For consistency with the other datasets, we therefore quote a one-sided lower bound on \Trh, i.e.\ the value above which 95\% of the posterior probability lies.} \\
                \textbf{SPA-D-He} (PDG)   & $> 2.62$ & $> 3.89$ \\
                \textbf{SPA-D-He} (LBT)   & $> 2.82$ & $> 4.60$ \\
                \textbf{SPA-B}            & $> 2.74$ & $> 4.27$ \\
                \textbf{SPA-D-He-B} (PDG) & $> 2.81$ & $> 4.57$ \\
                \textbf{SPA-D-He-B} (LBT) & $> 2.90 $ & $> 5.13$ \\
                \hline\hline
            \end{tabular}
            \caption{Comparison between $95\%$ Bayesian credible intervals for $N_\mathrm{eff}$ and the reheating temperature, $T_\mathrm{RH}$, in very low reheating scenarios with an underlying 3 neutrinos framework. 
            Shaded rows are taken from ref.~\cite{Barbieri:2025moq}, while the following two rows are obtained with the same datasets after correcting the BBN predictions (see \cref{subsec:bbn}). Labels (PDG) and (LBT) refer to the helium abundance used in the \textsf{-D-He} likelihood (see \cref{subsec:methods}).}
            \label{tab:3nu_cmb_lims}
        \end{table}

    \subsection{Four neutrinos} \label{subsubsec:cmb_4nu}

        \begin{figure}[p]
            \centering
            \includegraphics[width=\textwidth, trim={1cm 4.5cm 1cm 2.15cm}, clip]{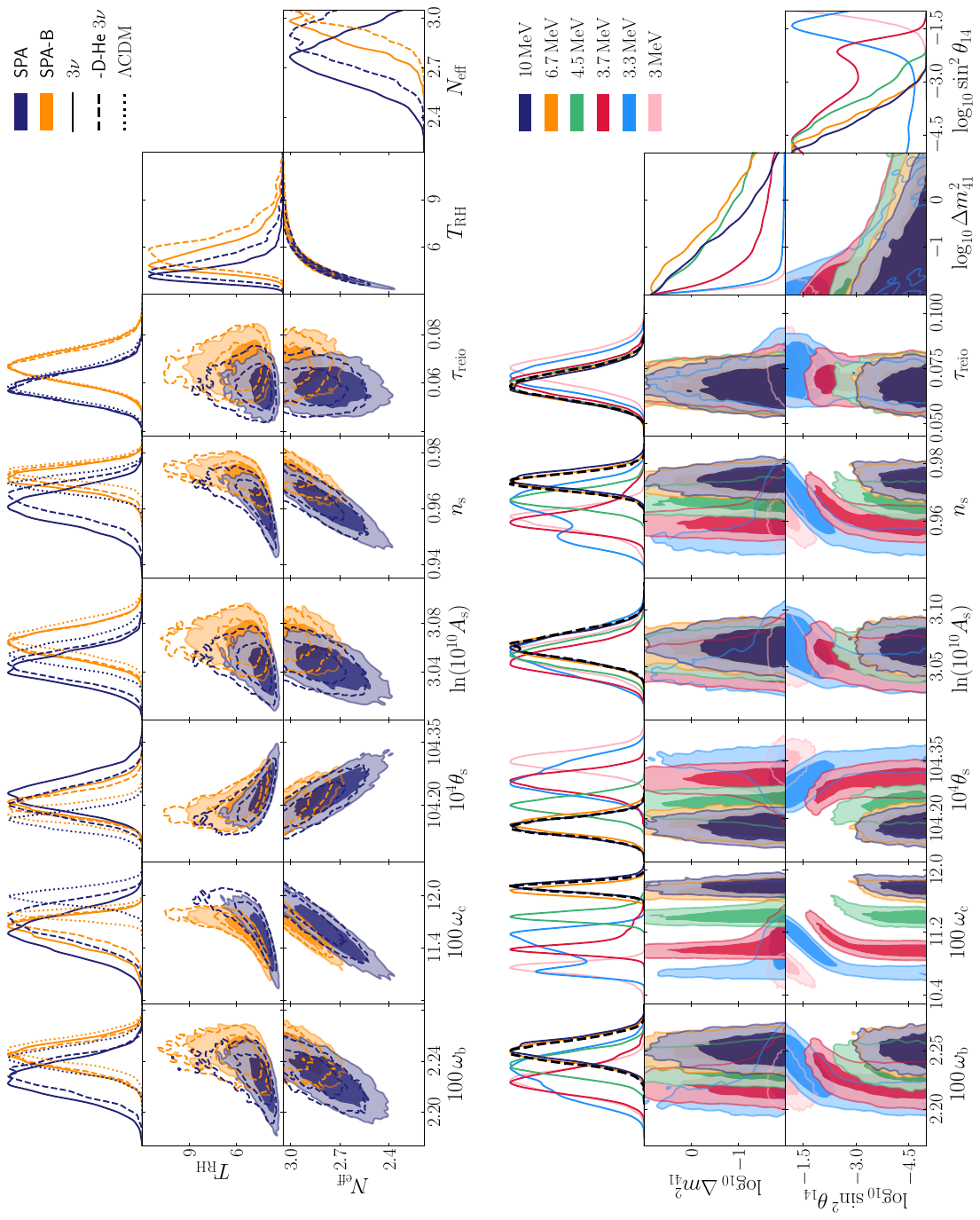}
            \caption{\textit{Left}: One-dimensional marginalised posteriors and two-dimensional credible regions for the $\Lambda$CDM parameters and for $T_\mathrm{RH}$ and $N_\mathrm{eff}$, obtained from runs on different datasets and models within a three neutrino framework in scenarios with varying low reheating temperature (the \textsf{-D-He} runs use the (PDG) combination). Filled contours (solid lines in the one-dimensional panels) refer to the runs without the measured primordial abundances, dashed lines to those including them (\textsf{-D-He}), and dotted lines to the standard $\Lambda$CDM case, in the colour of the corresponding dataset. \textit{Right}: One-dimensional marginalised posteriors and two-dimensional credible regions for the $\Lambda$CDM parameters and for $\log_{10}(\dm{41}/{\rm eV}^2)$ and $\log_{10}\sin^2\theta_{14}$, obtained from runs on the SPA-B dataset at fixed reheating temperatures $\Trh=3$, $3.3$, $3.7$, $4.5$, $6.7$ and $10\,$MeV (colours). Here, the black dashed lines in the one-dimensional panels correspond to the standard $\Lambda$CDM case (with three thermalised neutrinos).}
            \label{fig:sterile_corr}
        \end{figure}

\begin{figure}[t]
            \centering
            \includegraphics[width=\textwidth]{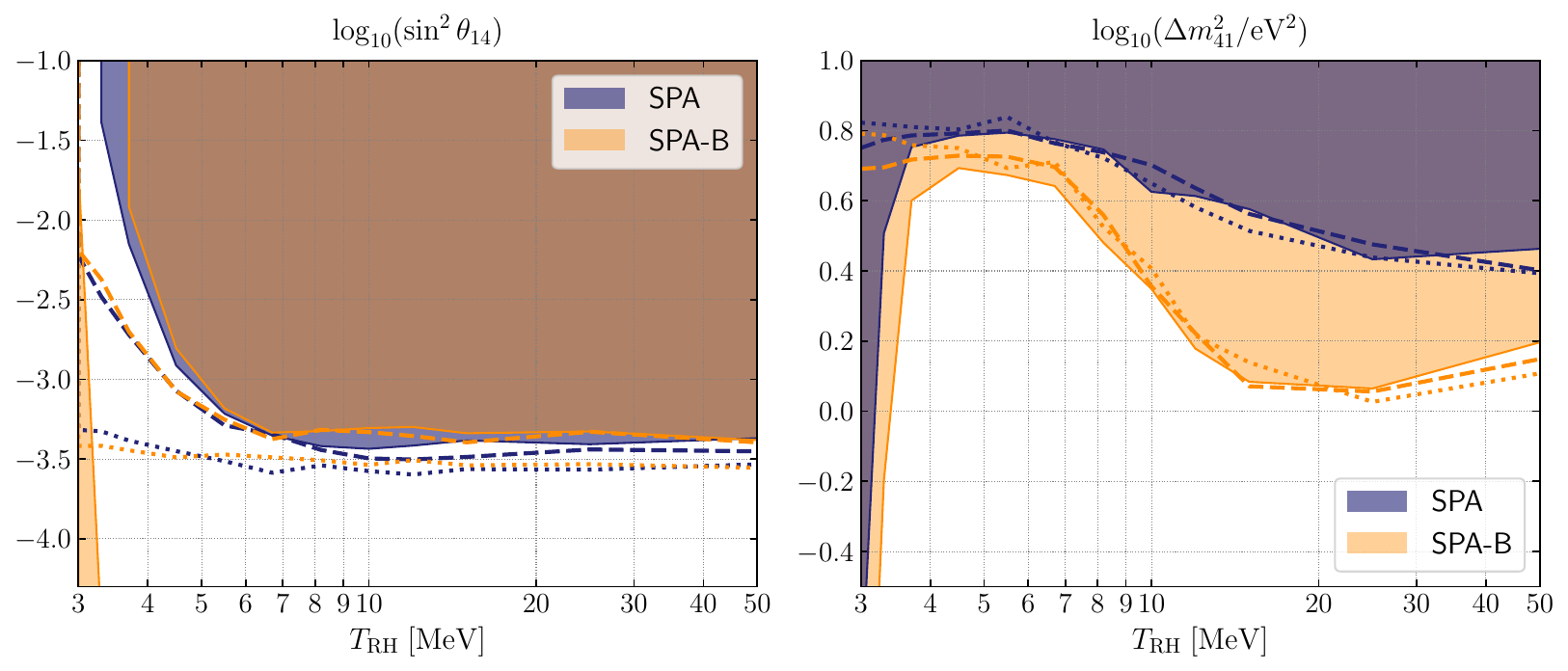}
            \caption{95\% credible bounds on $\log_{10}\sin^2\theta_{14}$ (left) and $\log_{10}(\dm{41}/{\rm eV}^2)$ (right) as a function of the (fixed) reheating temperature, derived from the one-dimensional marginalised posteriors obtained with SPA (blue) and SPA-B (orange) data; shaded regions are excluded. Dashed and dotted lines show the corresponding bounds when the measured primordial abundances of deuterium and helium are included through a Gaussian likelihood (SPA-D-He in blue, SPA-D-He-B in orange), with the helium abundance recommended by the PDG (dashed) or determined by the LBT $Y_p$ Project (dotted).}
            \label{fig:SPA_bounds}
        \end{figure}

\begin{figure}[t]
                \centering
                \includegraphics[width=\textwidth]{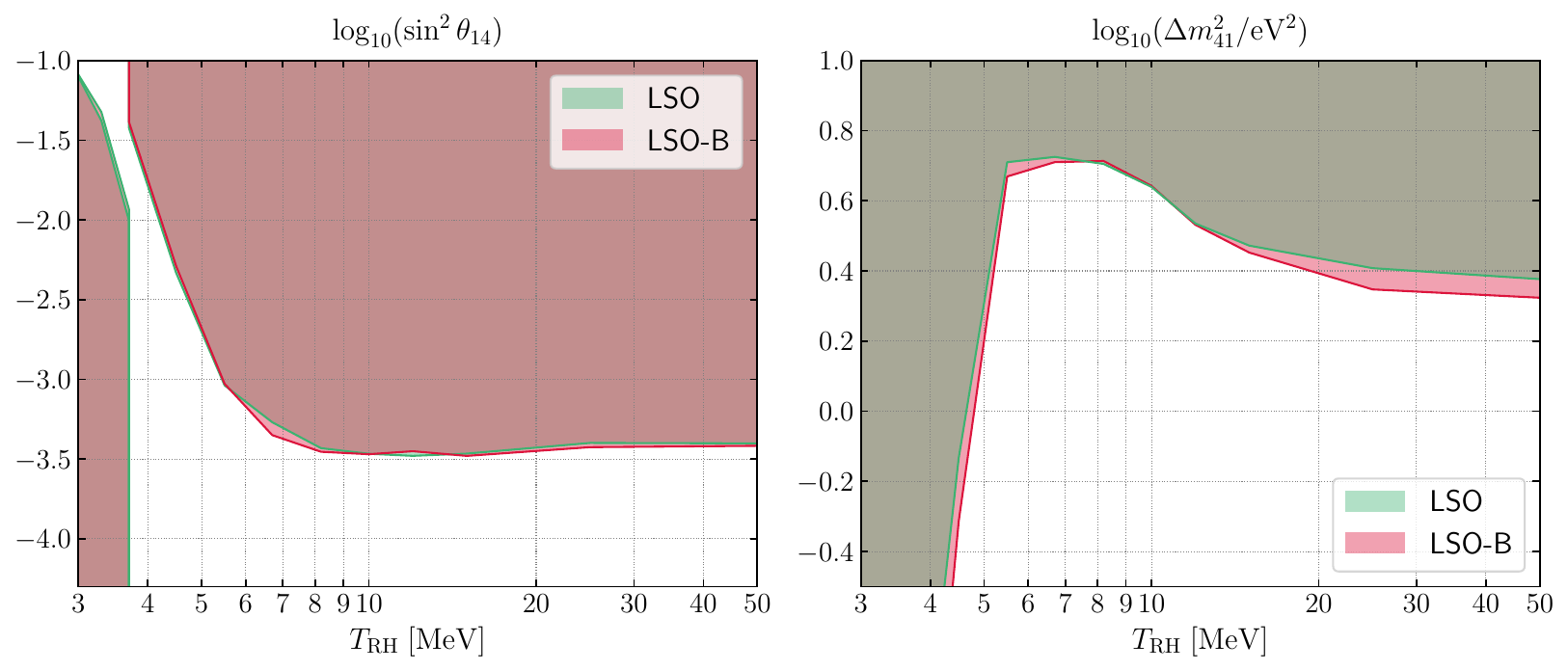}
                \caption{Same as \cref{fig:SPA_bounds}, for the forecast LiteBIRD+SO configuration (LSO, green) and for its combination with a mock DESI+Euclid BAO likelihood (LSO-B, red). The fiducial model is the best-fit $\Lambda$CDM model to SPA data, with three thermalised neutrinos ($\Neff=3.044$) and no sterile neutrino.}
                \label{fig:LSO_bounds}
            \end{figure}

        As discussed in \cref{subsec:bbn}, the data cannot bound the reheating temperature from above, since all values $\Trh\gtrsim15\,$MeV are observationally equivalent. We perform separate analyses at the fixed values $\Trh\in\{3,\,3.3,\,3.7,\,4.5,\,5.5,\,6.7,\,8.2,\,10,\,12,\,15,\,25,\,50\}\,$MeV. For each of them, we sample the six $\Lambda$CDM parameters together with $\log_{10}(\dm{41}/{\rm eV}^2)\in[-2,1]$ and $\log_{10}\sin^2\theta_{14}\in[-5,-1]$ with flat priors, keeping $\theta_{24}=\theta_{34}=0$. The resulting constraints on the sterile parameters are conditional on \Trh, i.e.\ they hold for the assumed value of the reheating temperature, and their dependence on \Trh\ can be understood in terms of the active and sterile abundances computed in \cref{subsec:4nu} and of the CMB phenomenology discussed in \cref{subsec:cmb_pheno}. We summarise them in \cref{fig:SPA_bounds} (current data) and \cref{fig:LSO_bounds} (forecasts), which show the 95\% credible bounds derived from the one-dimensional marginalised posteriors, while \cref{fig:sterile_corr} shows the full posteriors for a selection of reheating temperatures. 

        \Cref{fig:sterile_corr} shows how the posteriors evolve as \Trh\ decreases. For $\Trh\gtrsim6.7\,$MeV, the posteriors of the $\Lambda$CDM parameters are indistinguishable from those obtained in the standard case (black dashed lines): the region of the sterile parameter space allowed by the data is the one in which the sterile neutrino has no visible effect, and no correlation with the standard parameters develops. For lower values of \Trh, the radiation deficit of the active sector is compensated by moving along the degeneracy directions discussed in \cref{subsec:cmb_pheno}. The physical density of cold dark matter decreases for decreasing reheating temperature. Indeed, according to \cref{eq:zeq}, a reduction of \Neff\ requires a decrease of $\omega_m$ to keep $z_{\rm eq}$ fixed at fixed $\omega_b$, in good agreement with the observed shift. The reduced damping is compensated by a redder spectrum of primordial perturbations, and by a lower $\omega_b$, which reduces the density of free electrons, while the larger $\theta_s$ compensates the smaller phase shift induced by a smaller amount of free-streaming radiation~\cite{Follin:2015hya,Baumann:2015rya}. The optical depth to reionisation, determined by the large-scale polarisation, is essentially unaffected, apart from a small shift towards larger values at the lowest \Trh. For $\Trh\leq3.7\,$MeV the sterile parameters also develop correlations with the standard parameters. The strongest effect is shown by $\sin^2\theta_{14}$ (bottom row of the right panel of \cref{fig:sterile_corr}): larger values of the mixing angle increase \Neffs\ and bring the $\Lambda$CDM parameters back towards their standard values.

        The posteriors of the sterile parameters at low \Trh\ reveal two distinct ways in which the data can accommodate the radiation deficit. In the first one, the sterile population is negligible and the deficit is absorbed by the shifts of the standard parameters described above, while in the second one a sterile neutrino with large mixing partially fills the deficit, a solution that is only allowed for small values of \dm{41}. The relative weight of the two solutions changes with \Trh: at $\Trh=3.7\,$MeV they appear as two separate peaks in the posterior of $\sin^2\theta_{14}$, the second one at $\sin^2\theta_{14}\simeq10^{-2}$, while at $\Trh=3.3\,$MeV the second solution dominates, with $\sin^2\theta_{14}\simeq10^{-1.5}$. At $\Trh\simeq3\,$MeV, where $\Neffa\simeq2.2$, only the second solution survives: the posterior of $\sin^2\theta_{14}$ is pushed against the upper edge of the prior, and the one of \dm{41} is confined to $\dm{41}\lesssim10^{-1.7}\,$eV$^2$. In the $(\dm{41},\sin^2\theta_{14})$ plane, the allowed regions always show an anti-correlation between the two parameters, since at fixed mixing a larger \dm{41} increases $m_{\rm eff}$ and, at large \Trh, also \Neffs.

        The left panel of \cref{fig:SPA_bounds} shows the bounds on $\sin^2\theta_{14}$ from current data, as a function of the reheating temperature. We first discuss the bounds obtained from CMB data alone (SPA, blue shaded regions), and then the impact of BAO and BBN data. For $\Trh\gtrsim7\,$MeV, the bound is essentially independent of the reheating temperature, and reproduces the known result of the standard scenario: larger mixings would lead to a substantial thermalisation of the sterile state, in conflict with CMB data~\cite{Aghanim:2018eyx,Hagstotz:2020ukm}. Below $\Trh\simeq7\,$MeV the bound relaxes rapidly, as a consequence of two distinct effects. Between $\simeq7$ and $\simeq4.5\,$MeV, the dominant effect is the suppression of sterile production making the bound weaker. In this range, the bound simply follows the iso-\Neffs\ contours of \cref{fig:Neff_3p1lr_sep}. For lower \Trh, the relaxation becomes much faster because the data not only tolerate but actively favour some additional radiation that compensates the growing deficit in the active sector. This is in line with the mild preference of current CMB data for $\Neff<3.044$ (see \cref{tab:3nu_cmb_lims}). Relatively large mixing angles that are strongly excluded in the standard scenario are therefore allowed. At $\Trh=3\,$MeV, finally, the posterior is pushed against the upper edge of the prior (see \cref{fig:sterile_corr} for the analogous SPA-B case): the active deficit is so large that only a sizeable sterile population can reduce the tension with the data, and small mixings become disfavoured. As discussed below, this preference for large mixing disappears when the measured primordial abundances are included.

        The right panel of \cref{fig:SPA_bounds} shows a rather different behaviour for \dm{41}. For $\Trh\gtrsim8\,$MeV, the bound tightens with increasing \Trh up to $\Trh\simeq25\,$MeV. In the standard regime, large mass splittings are constrained for two reasons: the production efficiency increases with \dm{41} (see \cref{fig:Neff_3p1_coll}), so that larger mass splittings require smaller mixings to keep \Neffs\ small, and, for a given \Neffs, a larger mass implies a larger $m_{\rm eff}$, \cref{eq:meff}. The dependence on \Trh\ arises because sterile neutrinos are produced most efficiently at a temperature that increases with their mass, while production at $T\gtrsim\Trh$, when the scalar field still dominates, is inefficient~\cite{Gelmini:2004ah,Yaguna:2007wi,Gelmini:2019wfp}. As \Trh\ increases, the abundance of heavier sterile neutrinos therefore grows, and so does the bound on their mass, until, for $\Trh\gtrsim25\,$MeV, all the masses in our prior are produced as in the standard scenario and the bound no longer depends on \Trh. As \Trh\ decreases below $\simeq10\,$MeV, the bound relaxes and, for $3.7\lesssim\Trh/{\rm MeV}\lesssim8$, it approaches $\log_{10}(\dm{41}/{\rm eV}^2)\simeq0.8$, close to the value, $0.85$, that would be obtained for a flat posterior over the whole prior range $[-2,1]$: in this range of reheating temperatures the mass of the sterile neutrino is only weakly constrained. The reason is twofold. First, production is now in the regime where the sterile abundance is almost independent of the mass, so that a larger \dm{41} is no longer penalised through \Neffs. Second, the sterile abundance allowed by the bound on the mixing is small, and the corresponding effective mass is below the sensitivity of the data for most of the allowed range. For instance, at $\Trh=5\,$MeV, a mixing $\sin^2\theta_{14}\simeq 10^{-3}$, at the edge of the allowed region, gives $\Neffs\simeq0.1$ (\cref{fig:Neff_3p1lr_sep}) and, according to \cref{eq:meff}, $m_{\rm eff}\simeq0.2\,$eV (the current observational limit) only for the heaviest masses in our prior; for smaller mixings, $m_{\rm eff}$ is proportionally smaller. For $\Trh\lesssim3.5\,$MeV the bound collapses, and at $\Trh=3\,$MeV it falls below the range shown in the figure. This is the mirror image of what happens to the mixing angle. Since the data require a sizeable sterile population to fill the radiation deficit, the mixing is pushed towards large values, \Neffs\ approaches its maximal value at that \Trh\ ($\simeq0.3$--$0.5$), and the corresponding effective mass would be too large unless the sterile neutrino is light, $m_s\lesssim0.4\,$eV, so that it behaves as dark radiation at recombination and contributes little to the matter density at late times. Large masses are not excluded \emph{per se}: they are excluded because they are incompatible with the large mixings required at these reheating temperatures. As discussed below, this strong bound at low \Trh\ disappears when the measured primordial abundances are included, since they force the mixing angle to be small.

        This comparison clarifies the different behaviour of the two parameters. The mixing angle controls the abundance of the sterile neutrino, i.e.\ how much radiation it provides. The data never require a vanishing abundance: at large \Trh\ a negligible sterile population is perfectly consistent with the standard cosmology, while at very low \Trh\ a sizeable population is welcome, since it compensates the deficit of the active neutrinos. For this reason, an allowed window of mixing angles always exists. The mass, instead, controls how much of this abundance turns into matter, which the data never favour. The bound on \dm{41} is therefore weak whenever the abundance can be small (intermediate \Trh), and tight whenever the abundance is either large because production is efficient (large \Trh) or forced to be large by the need for extra radiation (very low \Trh).

        \paragraph{Impact of BAO data}
            Adding DESI BAO measurements (SPA-B, orange regions in \cref{fig:SPA_bounds}) affects the two parameters in opposite directions. The bound on the mixing angle is almost unchanged and, if anything, slightly weaker. BAO data are not directly sensitive to the radiation density but, in combination with CMB data, they tend to favour slightly larger values of \Neff\ than the CMB alone~\cite{Elbers:2025vlz}, as can also be seen in the three-neutrino case (\cref{tab:3nu_cmb_lims}), where adding BAO data raises the lower bound on \Trh. For the same reason, at $\Trh=3\,$MeV the need for additional radiation is reinforced, and small mixings, which were only disfavoured by CMB data alone, are now excluded. The bound on the mass splitting, instead, becomes significantly tighter wherever the sterile neutrino can be abundant. BAO data constrain the late-time expansion history and therefore the total matter density, to which the sterile neutrino contributes through $m_{\rm eff}$. Moreover, the combination of DESI DR2 and CMB data shows a well-known preference for a vanishing contribution of massive neutrinos to the matter density~\cite{DESI:2025zgx,Elbers:2025vlz,Craig:2024tky,Green:2024xbb,Elbers:2024sha,Loverde:2024nfi,Lynch:2025ine}, which makes the bound on any additional hot dark matter component particularly strong. 

        \paragraph{Impact of BBN data }

            The dashed (PDG) and dotted (LBT) lines in \cref{fig:SPA_bounds} show the effect of including the measured primordial abundances of deuterium and helium through a Gaussian likelihood encoding the theoretical predictions of our {\tt PArthENoPE} grid. BBN probes the neutrino sector in a way that is complementary to the CMB in two respects. First, it is sensitive to the neutrino populations at $T\sim0.1$--$1\,$MeV, when the sterile neutrino is still ultra-relativistic. Second, it is sensitive not only to the total energy density of neutrinos, through the expansion rate (the $\hat{\rho}+\mathcal{N}$ contribution of \cref{subsec:bbn}), but also, separately, to the distribution of electron neutrinos, through the weak rates that control the neutron-to-proton ratio (the $\Gamma_\mathrm{weak}$ contribution). In other words, unlike the CMB, BBN is sensitive to the flavour content of the neutrino sector.

            At large \Trh, the sterile neutrino is produced before BBN and its only effect is an increase of the expansion rate, which raises both D/H and $Y_p$ (\cref{fig:3p1DHe}). The BBN likelihood then acts as an additional constraint on \Neff, and slightly tightens the bound on the mixing. At low \Trh, the situation is different. In the three-neutrino case, a low reheating temperature already leads to a too low deuterium abundance, because of the smaller expansion rate, and to a too large helium abundance, because of the reduced weak rates (\cref{fig:3nu}). Opening the $\nu_e\to\nu_s$ channel with a large $\theta_{14}$ slightly raises D/H, but at the same time it drains the $\nu_e$ population even further (see the upper panel of \cref{fig:Neff_3p1lr_sep}) and adds radiation, so that both the $\Gamma_\mathrm{weak}$ and the $\hat{\rho}+\mathcal{N}$ contributions increase $Y_p$ even more (\cref{fig:3p1DHe}). The net result is a strong penalty for large mixing angles at low \Trh. As a consequence, the large-mixing window opened by the CMB at $\Trh\lesssim3.5\,$MeV is closed: with BBN, the bound on the mixing angle remains an upper bound at all reheating temperatures, much tighter than with CMB data alone for all $\Trh\lesssim4\,$MeV.
            With the more precise (LBT) helium abundance, the bound is even stronger and almost independent of the reheating temperature, $\log_{10}\sin^2\theta_{14}\lesssim-3.3$ at all \Trh. This illustrates the complementarity of the two probes: at low \Trh\ the CMB, which only sees the total radiation density, rewards a large mixing that fills the active deficit, while BBN, which sees that this radiation is obtained at the expense of the electron neutrinos, penalises it.

            The effect of BBN on the mass bound is only indirect. Since BBN does not constrain the mass, it can only affect \dm{41} through the sterile abundance, i.e.\ through the mixing. By removing the large-mixing solution at low \Trh, BBN removes the very reason why the mass bound collapsed: the sterile population is now small at all low reheating temperatures, its mass becomes irrelevant, and the posterior of \dm{41} is nearly flat for all $\Trh\lesssim7\,$MeV, with or without BAO data. At large \Trh, where the abundance is mainly limited by the CMB, the BBN likelihood has almost no impact on the mass bound. Thus, BBN tightens the bound on the parameter that controls the abundance of the sterile neutrino and, as a by-product, relaxes the bound on the parameter that controls its matter-like behaviour.

        \paragraph{Forecasts}

            \Cref{fig:LSO_bounds} shows the bounds expected from the combination of LiteBIRD and of the Simons Observatory (LSO), alone and combined with a mock BAO likelihood that reproduces the expected sensitivity of DESI and Euclid (LSO-B). As described in \cref{subsubsec:forecasts}, the fiducial model has three thermalised neutrinos ($\Neff=3.044$) and no sterile neutrino. Besides reducing the error bars, the forecasts therefore move the central value of \Neff\ from the slightly low value preferred by current data to the standard one, with visible consequences on the bounds.

            At large reheating temperatures, the expected bound on the mixing is very close to the current one. This might reflect the fact that current data favour \Neff\ slightly below $3.044$~\cite{AtacamaCosmologyTelescope:2025nti}, while our forecasts assume the standard value of \Neff. Therefore, a positive \Neffs\ is penalised by current data more than it would be by a measurement centered on the standard value with the same precision. This downward shift could partly offset the increased precision of our forecasts centered on the standard value.
            Similarly, the expected bound on the mass is comparable to the current SPA one and is only marginally improved by the addition of mock BAO data, whereas current SPA-B data give a much tighter bound. We argue that this could partly reflect a downward pull on the inferred neutrino mass density from the combination of current CMB and DESI BAO data, which is absent in the mock data generated according to our fiducial model.

            At low reheating temperatures, the features found with current data appear at larger values of \Trh. With a precise measurement of \Neff\ centered on $3.044$, a radiation deficit is no longer tolerated already at $\Trh\simeq4$--$5\,$MeV, where current data still accept it. As a consequence: (i) the bound on the mixing at $\Trh=4.5$--$5.5\,$MeV is weaker than the current one, since a sterile contribution is needed to fill the deficit; (ii) for $\Trh\lesssim3.7\,$MeV the mixing angle is bounded from below, and at $\Trh=3.7\,$MeV it would even be measured, $\log_{10}\sin^2\theta_{14}=-1.70^{+0.28}_{-0.30}$ (95\% CL), since only combinations with $\Neffa+\Neffs\simeq3.044$ are allowed; (iii) by the same mechanism discussed above, the mass bound collapses for $\Trh\lesssim4.5\,$MeV, i.e.\ over a wider range than with current data, because only light sterile neutrinos can provide the required radiation without spoiling the late-time evolution. In other words, if future CMB data confirm $\Neff\simeq3.044$ with the expected precision, a low-reheating 3+1 scenario with $\Trh\lesssim4\,$MeV could only survive with a light sterile neutrino with large mixing, a region that is in turn strongly disfavoured by BBN.

            \paragraph{Model comparison}

                In this section we assess the preference for low-reheating cosmological scenarios with a sterile neutrino with respect to standard $\Lambda$CDM. To this purpose, we employ the Akaike information criterion, computing the metric
                \begin{equation}
                    \mathrm{AIC} = 2k -2\log(\mathcal{L}_\mathrm{max}),
                \end{equation}
                where $k$ is the number of parameters of each model, and $\mathcal{L}_\mathrm{max}$ is the likelihood evaluated at its maximum. 
    
                We compute the AIC for $\Lambda$CDM and for the scenarios with a sterile neutrino, for the SPA and SPA-B datasets. For each model, the maximum likelihood is computed using the minimization algorithm provided by Cobaya. Within each dataset, we compute the AIC relative to $\Lambda$CDM:
                \begin{equation}
                    \Delta\mathrm{AIC} \equiv \mathrm{AIC} - \mathrm{AIC}_{\Lambda\mathrm{CDM}} =
                    4 -2 \left(\log(\mathcal{L}_\mathrm{max}) - \log(\mathcal{L}_\mathrm{max,\Lambda CDM})\right),
                \end{equation}
                where we have taken into account that models with four neutrinos have two additional parameters with respect to $\Lambda$CDM. A positive value of $\Delta\mathrm{AIC}$ signals a preference for $\Lambda$CDM, and viceversa for a negative value. Differences in AIC below 2 are usually regarded as inconclusive (no reason to prefer one model over the other), while differences above 10 are regarded as being very strong.
                In \cref{tab:delta_aic} we report the $\Delta\mathrm{AIC}$ for SPA and SPA-B. In the case of SPA, we find that only the lowest value of the reheating temperature is mildly disfavoured with respect to $\Lambda$CDM ($\Delta\mathrm{AIC} = 3.6$). For all other models, the AIC provides no evidence neither against nor in favour, when compared to $\Lambda$CDM. The situation changes when BAO data are included. In this case, the lowest reheating temperatures (below 4.5 MeV) are strongly disfavoured with respect to $\Lambda$CDM, with $\Delta\mathrm{AIC} = \{23.0,\,12.6,\,7.2\}$ for $\Trh = \{3,\,3.3,\,3.7\}$~MeV. We argue that this is a reflection for the preference for slightly larger values of \Neff\ and for a vanishing fraction of hot dark matter arising when SPA and DESI data are combined.

        \begin{table}[t]
            \small
            \centering
            \renewcommand{\arraystretch}{1.4}
            \begin{tabular}{ccc}
                \hline\hline
                $T_\mathrm{RH} \; [\text{MeV}]$ & $\Delta\mathrm{AIC}$ (\textbf{SPA}) & $\Delta\mathrm{AIC}$ (\textbf{SPA-B}) \\
                \hline
                $3.0$  & $3.6$  & $23.0$ \\
                $3.3$  & $0.5$  & $12.6$ \\
                $3.7$  & $-0.9$ & $7.2$  \\
                $4.5$  & $-1.9$ & $1.5$  \\
                $5.5$  & $-0.5$ & $-0.3$ \\
                $6.7$  & $0.5$  & $-0.3$ \\
                $8.2$  & $0.9$  & $-0.6$ \\
                $10.0$ & $1.1$  & $-0.1$ \\
                $12.0$ & $1.1$  & $-0.3$ \\
                $15.0$ & $1.1$  & $-0.2$ \\
                $25.0$ & $1.2$  & $-0.4$ \\
                $50.0$ & $0.9$  & $-0.3$ \\
                \hline\hline
            \end{tabular}
            \caption{AIC differences relative to $\Lambda$CDM, $\Delta\mathrm{AIC}=\mathrm{AIC}_{\rm model}-\mathrm{AIC}_{\Lambda{\rm CDM}}$, for the SPA and SPA-B datasets, as a function of the (fixed) reheating temperature in the 3+1 scenario. Negative values favour the extension.}
            \label{tab:delta_aic}
        \end{table}
%
%
\section{Conclusions} \label{sec:conc}
    
    Cosmological observations are compatible with the standard contribution to radiation provided by the three standard neutrino species, known as $N_{\mathrm{eff}}$. Instead, the presence of a fourth sterile neutrino state with mass $m_s\sim \mathcal{O}(\mathrm{eV})$, previously motivated by anomalies in neutrino oscillation experiments, tends to add too much extra radiation in the early Universe. A very low reheating scenario has the opposite effect: three standard neutrinos are unable to thermalise and cannot reproduce the observed $N_{\mathrm{eff}}$.
    
    Therefore, the effects of a fourth sterile neutrino state and a very low reheating scenario can mutually compensate: the low reheating can suppress the thermalisation of the active states, and the sterile state can provide the extra radiation needed to reconcile a very low reheating temperature with the observed $N_{\mathrm{eff}}$. However, as we show in this paper, agreement with the $N_{\mathrm{eff}}$ of the standard scenario does not necessarily guarantee that the sterile + low-reheating hypothesis is reconciled with all cosmological observations. 
    
    To analyse this, we have evolved the four-neutrino ensemble in a low reheating scenario through thermalisation and neutrino decoupling using the {\tt FortEPiaNO} code, explored the implications of the resulting radiation spectra and neutrino distributions for BBN using {\tt PArthENoPE}, and provided both {\tt FortEPiaNO} and {\tt PArthENoPE} outputs to {\tt CLASS} in order to perform a global CMB and BAO analysis.  The result is a consistent treatment of the modified cosmological history, taking into account both early- and late-time cosmological observables,  going further beyond an isolated $N_{\rm eff}$ analysis. Our dedicated analysis reveals that an agreement of $N_{\mathrm{eff}}$ with the standard scenario does not generally reconcile the sterile + low-reheating hypothesis with other cosmological observations.

    The CMB and BAO analysis shows that the sterile+low-reheating scenario must be tuned precisely to retain the standard radiation contribution. Too small $T_{\mathrm{RH}}$ cannot be rescued by the extra sterile radiation, too large or small mixing angles miss the required contribution, and too large $T_{\mathrm{RH}}$ leads to the standard scenario with excessive $N_{\mathrm{eff}}$. Heavier sterile neutrino populations that initially contribute as radiation but later behave as hot dark matter are also constrained. Therefore, only a narrow window with large mixing angle, small $T_{\mathrm{RH}}$ and small sterile mass survives the CMB analysis, becoming even narrower at future projections for CMB (LiteBIRD and Simons Observatory) and BAO (Euclid and DESI), assuming those do not show significant deviations from the standard scenario.
    
    BBN then closes this window through direct sensitivity to the depleted electron neutrino distribution. The low reheating scenario may recover a standard $N_{\mathrm{eff}}$ through the sterile neutrino contribution, but this leaves active neutrino distributions away from equilibrium. The helium and deuterium abundances are directly sensitive to the $\nu_e$ distribution, and severely restrict scenarios where $\nu_e$ thermalisation is far from complete. The effect is stronger when the sterile state mixes directly with electron neutrinos, leading to very severe constraints. In conclusion, one finds that only scenarios with very suppressed sterile neutrino mixing and large reheating temperatures are compatible with our global analysis, effectively recovering the standard three neutrino scenario.

    As a by-product of our analysis, we have updated the bounds over $T_{\mathrm{RH}}$ in the standard three neutrino scenario with new data and corrected BBN predictions,
    \begin{equation}
        \Trh>5.13~\mathrm{MeV}\,, \qquad \Neff>2.90 \qquad (95\%,~\text{SPA-D-He-B}~\text{(LBT)})\,. \label{eq:TRH_3nu_conclusions}
    \end{equation}
    This corresponds to the state-of-the-art constraints from cosmological data on very low reheating scenarios, and disfavors a very late matter-domination epoch and the subsequent decays of string moduli, radions, dilatons, axions and other classes of weakly-coupled scalars. Our extended 3+1 analysis shows that avoiding the bound in \cref{eq:TRH_3nu_conclusions} would not only require the injection of extra radiation from exotic sources, but also a delicate recovery of the standard $\nu_e$ distribution while avoiding a sizeable hot dark matter component at late times.

\acknowledgments
    NB and ML thank Francesco D'Eramo for useful discussions.
    The authors gratefully acknowledge the computer resources at GLUON and the technical support provided by the Instituto de Física Corpuscular, IFIC (CSIC-UV). GLUON was funded by the Ministry of Science, Innovation and Universities of Spain, reference: EQC2019-006074-P (Update of the IFIC Computing Center).
    NB, SG and SP are supported by the Spanish grants PID2023-147306NB-I00 and CEX2023-001292-S (MCIU/AEI/10.13039/501100011033). 
    SG is also supported by the Research grant TAsP (Theoretical Astroparticle Physics) funded by Istituto Nazionale di Fisica Nucleare (INFN) and through the Ram\'on y Cajal contract RYC2023-044611-I funded by MICIU/AEI/10.13039/501100011033 and FSE+.
    MFN is supported by the Swiss National Science Foundation, project No.~2000-1-240011.
    ML acknowledge funding by the European Union (ERC, RELiCS, project number 101116027). Views and opinions expressed are however those of the authors only and do not necessarily reflect those of the European Union or the European Research Council Executive Agency. Neither the European Union nor the granting authority can be held responsible for them. ML and NB acknowledge support by Commissione Scientifica Nazionale 4 (CSN4) and the Research Network InDark funded by Istituto Nazionale di Fisica Nucleare (INFN), and by the ASI (Italian Space Agency) Grant 2020-9-HH.0 (participation in LiteBIRD, phase A).

\bibliographystyle{JHEP}
\bibliography{main}

\end{document}